\documentclass[aps,prl,reprint,floatfix,nofootinbib,superscriptaddress,longbibliography]{revtex4-2}

\usepackage{amssymb,bm,dsfont,mathrsfs}
\usepackage{amsthm,mathtools,mleftright}
\mleftright
\usepackage{graphicx,booktabs}
\usepackage[colorlinks=true,allcolors=blue,breaklinks=true]{hyperref}

\newtheorem{theorem}{Theorem}
\newtheorem{proposition}{Proposition}
\newtheorem{lemma}{Lemma}
\newtheorem{corollary}{Corollary}
\theoremstyle{remark}

\DeclareMathOperator{\tr}{tr}
\DeclareMathOperator{\Tr}{Tr}
\DeclareMathOperator{\E}{\mathbb{E}}
\DeclareMathOperator{\Var}{Var}
\DeclareMathOperator{\wt}{wt}
\DeclareMathOperator{\Rea}{Re}
\DeclareMathOperator{\diag}{diag}
\DeclareMathOperator{\lcm}{lcm}
\newcommand{\ceil}[1]{\left\lceil #1\right\rceil}
\newcommand{\floor}[1]{\left\lfloor #1\right\rfloor}

\newcommand{\lsp}{\mkern 2mu}
\DeclarePairedDelimiter{\ket}{\lvert}{\rangle}
\DeclarePairedDelimiter{\bra}{\langle}{\rvert}
\newcommand{\ketbra}[2]{\ket{#1}\mkern-2mu\bra{#2}}
\newcommand{\proj}[1]{\ketbra{#1}{#1}}
\newcommand{\bbC}{\mathbb{C}}
\newcommand{\bbF}{\mathbb{F}}
\newcommand{\bbK}{\mathbb{K}}
\newcommand{\bbZ}{\mathbb{Z}}
\newcommand{\bbone}{\mathds{1}}
\newcommand{\bfone}{\mathbf{1}}
\newcommand{\caA}{\mathcal{A}}
\newcommand{\caB}{\mathcal{B}}
\newcommand{\caC}{\mathcal{C}}
\newcommand{\caD}{\mathcal{D}}
\newcommand{\caE}{\mathcal{E}}
\newcommand{\caF}{\mathcal{F}}
\newcommand{\caH}{\mathcal{H}}
\newcommand{\caI}{\mathcal{I}}
\newcommand{\caL}{\mathcal{L}}
\newcommand{\caO}{\mathcal{O}}
\newcommand{\caR}{\mathcal{R}}
\newcommand{\caT}{\mathcal{T}}
\newcommand{\rmd}{\mathrm{d}}
\newcommand{\rmi}{\mathrm{i}}
\newcommand{\rmH}{\mathrm{H}}
\let\rmpjournal\rmp
\renewcommand{\rmp}{\ifmmode\mathrm{p}\else\rmpjournal\fi}
\newcommand{\rmr}{\mathrm{r}}
\newcommand{\sfT}{\mathsf{T}}
\newcommand{\scrS}{\mathscr{S}}
\newcommand{\scrM}{\mathscr{M}}

\newcommand{\GL}{\mathrm{GL}}
\newcommand{\SL}{\mathrm{SL}}
\newcommand{\CZ}{\mathrm{CZ}}
\newcommand{\SWAP}{\mathrm{SWAP}}

\newcommand{\eref}[1]{Eq.~\eqref{#1}}
\newcommand{\eqsref}[2]{Eqs.~\eqref{#1} and \eqref{#2}}
\newcommand{\thref}[1]{Theorem~\ref{#1}}
\newcommand{\pref}[1]{Proposition~\ref{#1}}
\newcommand{\lref}[1]{Lemma~\ref{#1}}
\newcommand{\fref}[1]{Fig.~\ref{#1}}
\newcommand{\tref}[1]{Table~\ref{#1}}
\newcommand{\aref}[1]{SM Sec.~\ref{#1}}
\newcommand{\emref}[1]{End Matter, Appendix~\ref{#1}}
\newcommand{\rcites}[1]{Refs.~\cite{#1}}

\newcommand{\emsection}[2]{%
  \par\medskip\noindent\refstepcounter{section}\label{#2}%
  \emph{Appendix \thesection: #1}---\ignorespaces}

\hypersetup{pdftitle={Ancilla-Free Log-Depth Circuits for Mutually Unbiased Bases and Classical Shadows}}
\begin{document}
\title{Ancilla-Free Log-Depth Circuits for Mutually Unbiased Bases and Classical Shadows}
\author{Zhiyao Yang}
\affiliation{State Key Laboratory of Surface Physics, Department of Physics, and Center for Field Theory and Particle Physics, Fudan University, Shanghai 200433, China}
\affiliation{Institute for Nanoelectronic Devices and Quantum Computing, Fudan University, Shanghai 200433, China}
\affiliation{Shanghai Research Center for Quantum Sciences, Shanghai 201315, China}
\author{Huangjun Zhu}
\email{zhuhuangjun@fudan.edu.cn}
\affiliation{State Key Laboratory of Surface Physics, Department of Physics, and Center for Field Theory and Particle Physics, Fudan University, Shanghai 200433, China}
\affiliation{Institute for Nanoelectronic Devices and Quantum Computing, Fudan University, Shanghai 200433, China}
\affiliation{Shanghai Research Center for Quantum Sciences, Shanghai 201315, China}
\affiliation{Hefei National Laboratory, Hefei 230088, China}

\begin{abstract}
	Mutually unbiased bases (MUBs) play a central role in quantum information, but existing circuits for measuring many qubits in MUBs are deep or require ancillas. Using in-place finite-field Fourier transforms, we construct exact ancilla-free Clifford circuits for measuring in a complete set of $n$-qubit MUBs with optimal $\Theta(\log n)$ worst-case depth and $\caO(n\log n)$ gates under all-to-all connectivity. With classical outcome relabeling, our explicit circuits have depth at most $54$ for $100$ qubits and $614$ for $10^6$ qubits. The same framework yields ancilla-free circuits with $\Theta(\log n)$ worst-case depth and $\caO(n\log n)$ gates for the restricted Clifford group, an exact unitary $2$-design. Combining these shallow MUB circuits with pair-superposition measurements, we further propose a logarithmic-depth classical-shadow protocol with a closed-form reconstruction. Its single-shot variance is at most $3\|O\|_2^2$ for any state and observable $O$. Compared with conventional MUB shadows, our protocol reduces the circuit depth from linear to logarithmic and eliminates the exponential growth of the worst-case variance.
\end{abstract}
\maketitle

\emph{Introduction}---Mutually unbiased bases (MUBs) embody maximal complementarity. A basis state in one MUB yields uniformly random outcomes when measured in another MUB~\cite{Schwinger1960OperatorBases,Durt2010MUB}. Measurement statistics from a complete set of MUBs suffice to reconstruct an arbitrary quantum state~\cite{Ivanovic1981MUB,Wootters1989MUB,Klappenecker2005MUBDesigns,Scott2006Tight,Roy2007Bases}. MUBs have found numerous applications in quantum tomography~\cite{Adamson2010MUBTomography,Lima2011MUBTomography,Giovannini2013MUBTomography}, cryptography~\cite{Bruss1998SixStates,Cerf2002QuditQKD,BennettBrassardBB84}, entanglement detection~\cite{Spengler2012MUBEntanglement,Erker2017TwoMUBs,Chruscinski2018MUBWitnesses,WuLiZhu2026Entanglement}, and state verification~\cite{ZhuHayashi2019Verification,LiHanZhu2019Verification,YuShangGuhne2019Verification,LiZhu2026Verification}. Yet realizing these global measurements on many qubits remains challenging on noisy intermediate-scale quantum devices, where deep circuits accumulate errors and ancillas consume limited qubit resources.

Complete sets of qubit MUBs can be constructed using finite fields and commuting Pauli operators~\cite{Lawrence2002PauliMUB,Bandyopadhyay2002MUB} or generated by powers of a Clifford unitary~\cite{Kern2010CyclicMUB,SeyfarthRanade2011CyclicMUB,Seyfarth2015CyclicCircuits}. Even with all-to-all connectivity, conventional circuits for measuring in these bases have depth $\caO(n)$~\cite{Wang2023MUBCircuits,Zhang2024MinimalClifford,Maslov2022DepthOptimization}. General Clifford synthesis reduces this bound only to $\caO(n/\log n)$~\cite{Aaronson2004Stabilizer,Jiang2020SpaceDepth}. The same finite-field structure underlies the restricted Clifford group, which permutes these MUBs and forms an exact unitary $2$-design~\cite{Zhu2015RestrictedClifford,Can2020Kerdock}. Logarithmic-depth circuits for exact unitary $2$-designs are known, but they use $\caO(n(\log n)(\log\log n))$ clean ancillas~\cite{Cleve2016Designs}. Can this finite-field structure be exploited to achieve logarithmic depth without ancillas?

We answer this question affirmatively. Our starting point is the known fact that the finite-field MUBs are specified by Hankel matrices~\cite{Zhang2024MinimalClifford}, which link the associated phases to polynomial multiplication. Finite-field Fourier transforms can accelerate such multiplication, but earlier constructions rely on clean ancillas~\cite{Fawzi2013Locking,Cleve2016Designs}. Our in-place Fourier transforms overcome this obstacle by using idle data qubits as uninitialized workspace, enabling exact ancilla-free MUB readout with depth $\caO(\log n)$ and $\caO(n\log n)$ gates. Logarithmic depth is also necessary for almost all bases in this family, establishing the optimality of this scaling. The advantage already appears at moderate sizes: with classical outcome relabeling, our depth bounds at 100 and 500 qubits are 54 and 98, versus 82 and 307 for optimized CZ synthesis~\cite{Maslov2022DepthOptimization}. The same approach yields ancilla-free circuits for the restricted Clifford group in any fixed polynomial basis, with the same optimal scaling.

Shallow MUB circuits directly reduce the cost of MUB-based classical shadows. However, the worst-case variance of canonical MUB shadows grows exponentially with the number of qubits, even for observables of bounded Hilbert--Schmidt norm, such as fidelities with pure states~\cite{Zhang2024MinimalClifford,WangCui2024MUBShadows}. Global Clifford shadows~\cite{Huang2020Shadows,Elben2023Toolbox} avoid this growth but typically require deep measurement circuits. We resolve this trade-off by appending a short circuit that measures superpositions of basis-state pairs. The resulting protocol achieves both logarithmic depth and dimension-independent worst-case variance (\tref{tab:shadow-comparison}). To reduce circuit reconfiguration, we further show that the basis-dependent circuit can be reused across copies, with only a final subcircuit of depth at most $\ceil{\log_2 n}+1$ updated for each copy, at an exponentially small cost in variance. Proofs are given in the Supplemental Material (SM)~\cite{SupplementalMaterial}.

\emph{Preliminaries}---Consider $n\ge1$ qubits with Hilbert space $\caH\cong\bbC^d$, where $d=2^n$. We write $\bbone$ for the identity operator, $\rho$ for a density operator, and $\phi=\proj{\phi}$ for the projector onto a pure state $\ket{\phi}$. The Hilbert--Schmidt and operator norms of an operator $O$ are $\|O\|_2=\sqrt{\tr(O^\dagger O)}$ and $\|O\|_\infty$, respectively. Bitstrings are column vectors over the binary field $\bbF_2$. We denote binary addition by $\oplus$, the $k$th unit bitstring by $e_k$, and the Hamming weight of a bitstring $s$ by $\wt(s)$.

Let $X,Y,Z$ denote the Pauli matrices. Clifford unitaries map Pauli operators to Pauli operators under conjugation. Unless stated otherwise, our elementary gates are CNOT, CZ, and arbitrary one-qubit Clifford gates, including the phase gate $S=\diag(1,\rmi)$ and the Hadamard gate $H$. Circuit depth $D$ counts layers of gates acting on disjoint qubits, excluding computational-basis readout. The gate count $G$ is the total number of elementary gates, with each one-qubit Clifford gate counted once. We assume all-to-all connectivity, use no ancillas, and ignore global phases. Classical outcome relabeling means applying a specified permutation to the recorded outcomes.

\emph{MUBs and Hankel phases}---An orthonormal basis $\caB_j=\{\ket{\psi_{j,x}}\}_{x\in\bbF_2^n}$ has projectors $P_{j,x}=\proj{\psi_{j,x}}$ and a basis unitary $U_j$ defined by $U_j\ket{x}=\ket{\psi_{j,x}}$. Two bases $\caB_j$ and $\caB_k$ are mutually unbiased if $\tr(P_{j,x}P_{k,y})=1/d$ for all $x,y$. A complete set consists of $d+1$ pairwise mutually unbiased bases~\cite{Durt2010MUB,Ivanovic1981MUB,Wootters1989MUB}.

\begin{figure}[tb]
	\centering
	\includegraphics[width=.73\columnwidth]{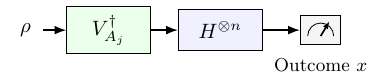}
	\setlength{\abovecaptionskip}{5pt}
	\caption{Readout in a fixed noncomputational MUB $\caB_j$. Applying $V_{A_j}^\dagger$ and then $H^{\otimes n}$ to $\rho$ gives the outcome label $x$ upon computational-basis measurement.}
	\label{fig:mub-readout}
\end{figure}

A binary matrix $A$ is Hankel if its entries are constant along each antidiagonal. For a binary symmetric $n\times n$ matrix $A$ and a bitstring $x\in\bbF_2^n$, lift their entries to the integers $0,1$ and define the diagonal unitary $V_A$ by
\begin{equation}
	V_A\ket{x}=\rmi^{q_A(x)}\ket{x},\qquad
	q_A(x)=x^{\sfT}Ax\pmod4.
	\label{eq:hankel-phase}
\end{equation}
When $A$ is Hankel, we call $V_A$ a Hankel phase. In general, $V_A$ can be implemented with $S$ and CZ gates as
\begin{equation}
	V_A=\prod_{u=0}^{n-1}S_u^{A_{uu}}
	\prod_{0\le u<v<n}\CZ_{uv}^{A_{uv}}.
	\label{eq:hankel-direct-circuit}
\end{equation}
The Hankel MUB family $\{\caB_j\}_{j=1}^{d+1}$ consists of the computational basis, with $U_j=\bbone$, and $d$ bases with $U_j=V_{A_j}H^{\otimes n}$, where the $A_j$ range over the Hankel matrices $A_\alpha$, $\alpha\in\bbF_{2^n}$, defined in \eref{eq:main-hankel-mub} (\emref{em:fourier-encoding}). To measure in a noncomputational MUB, we apply $V_{A_j}^\dagger$ and then $H^{\otimes n}$ before computational-basis readout (\fref{fig:mub-readout}).

\begin{figure}[t]
	\centering
	\includegraphics[width=.94\columnwidth]{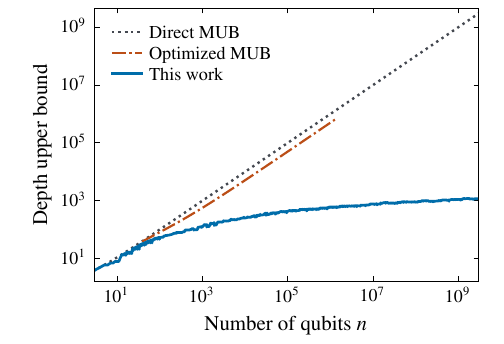}
	\setlength{\abovecaptionskip}{2pt}
	\caption{Depth upper bounds for exact MUB readout with all-to-all connectivity and no ancillas. Direct MUB uses the $n+1$ bound from $S$--CZ synthesis~\cite{Wang2023MUBCircuits,Zhang2024MinimalClifford}. Optimized MUB adds one local Clifford layer to the integer CZ depth bound of Ref.~\cite[Theorem~1]{Maslov2022DepthOptimization}, for $39\le n\le1\,345\,000$. We compute our finite-width depth upper bound $D_{\mathrm{alg}}(n)$ for all $2\le n\le 2^{16}$ and selected larger values of $n$.}
	\label{fig:mub-depth-comparison}
\end{figure}

\emph{Logarithmic-depth circuit synthesis}---To achieve logarithmic depth, we exploit the relation between Hankel matrices and polynomial multiplication. The asymptotic construction encodes the input register with reversible finite-field Fourier transforms, applies smaller phase circuits in parallel, and then reverses the encoding.

Let $D_{\mathrm{phase}}$ and $D_{\mathrm{MUB}}$ denote the depths for Hankel phase synthesis and MUB readout, respectively, and set $L=\log_2 n$ and $\ell=\log_2 L$ for $n\ge2$. As a baseline for small $n$, our direct construction implements any $n$-qubit diagonal Clifford unitary in depth at most $T(n)$, where $T(2)=2$ and, for $n\ge3$,
\begin{equation}
	T(n)=\min\left\{n,\ceil{\frac n2}+2\ceil{\log_2(n-1)}\right\}.
	\label{eq:main-depth-components}
\end{equation}
For comparison, optimized CZ synthesis gives a depth bound of $n/2+\caO(L^2)$~\cite{Maslov2022DepthOptimization}.

\begin{theorem}[Ancilla-free Hankel phases and MUB readout]\label{thm:circuits}
	For $n\ge2$, every $n$-qubit Hankel phase and every basis measurement in the Hankel MUB family can be implemented by exact ancilla-free Clifford circuits with depths satisfying
	\begin{equation}
		D_{\mathrm{phase}},D_{\mathrm{MUB}}\le
		\frac{144}{\log_2 3}L+\caO\bigl(\sqrt{L\ell}\lsp\bigr).
		\label{eq:log-depth-main}
	\end{equation}
	The direct construction also gives $D_{\mathrm{phase}}\le T(n)$ and $D_{\mathrm{MUB}}\le T(n)+1$. For either depth upper bound $D$, the circuit can be chosen to use at most $n(3D+1)/4$ gates.
\end{theorem}

Logarithmic depth is also necessary for almost all bases in this family (\aref{app:mub-depth-lower}).
\begin{proposition}[Depth lower bound]
	\label{prop:typical-mub-depth}
	For all but a fraction $2^{-\Omega(n)}$ of the noncomputational bases in the Hankel MUB family, exact ancilla-free measurement using arbitrary one- and two-qubit Clifford gates requires depth
	\begin{equation}
		D_{\mathrm{MUB}}\ge\ceil{\log_2(n/6)},
		\label{eq:typical-mub-depth}
	\end{equation}
	even with classical outcome relabeling.
\end{proposition}

The asymptotic bound in \eref{eq:log-depth-main} has leading coefficient \mbox{$144/\log_2 3\simeq90.85$}. For concrete values of $n$, a separate finite-width construction gives tighter bounds. It uses two polynomial remainders to reproduce the central antidiagonals of the Hankel matrix, while smaller Hankel phases act in parallel on the leading and trailing qubits. For MUB readout, the final inverse encoder is binary linear, so moving it past the Hadamard layer turns it into classical outcome relabeling. The resulting depth bound $D_{\mathrm{alg}}(n)$ satisfies $D_{\mathrm{alg}}(n)\le14L$ for all integers $2\le n\le1000$. At $n=10^3,10^4,10^6,10^9$, it gives 124, 256, 614, and 1118, respectively (\aref{app:mub-circuit}). Figure~\ref{fig:mub-depth-comparison} compares these bounds with those of conventional MUB readout circuits.

To establish the asymptotic bound, we decompose the bilinear form $x^{\sfT}Ay$ of a Hankel phase, where $x,y\in\bbF_2^n$, using polynomial multiplication. This form determines $V_A$ up to local $Z$ gates. Write the antidiagonal entries as $A_{uv}=h_{u+v}$, represent $x$ by the polynomial $f_x(z)=\sum_{u=0}^{n-1}x_uz^u$, and define $f_y$ analogously. Since polynomial multiplication collects precisely the terms on each antidiagonal, it follows that, over $\bbF_2$,
\begin{equation}
	x^{\sfT}Ay=\lambda_h(f_xf_y),
	\label{eq:main-hankel-product}
\end{equation}
where the binary linear functional $\lambda_h$ is specified by
$\lambda_h(z^k)=h_k$ for $0\le k\le2n-2$. We can therefore exploit fast polynomial multiplication without computing the full product.

To this end, we evaluate the input polynomials on three suitably chosen sets of finite-field points. The pointwise products across the three sets determine $f_xf_y$, so the bilinear form in \eref{eq:main-hankel-product} is a sum of contributions from individual evaluation points. The three sets are processed sequentially. Within each set, reversible coefficient folding followed by a finite-field Fourier transform encodes the evaluations into disjoint registers, so that the corresponding phases can be applied in parallel. For sufficiently large $n$, these registers occupy between $2n/3$ and $3n/4$ qubits, and the remaining data qubits serve as workspace. Because the evaluations depend only on the folded coefficients, this workspace need not be initialized. Reversing the encoding afterward restores the workspace qubits to their original values. Recursive synthesis of the phases contributes to the correction term in \eref{eq:log-depth-main} (\emref{em:fourier-encoding}).

\begin{figure*}[t]
	\centering
	\includegraphics[width=.91\textwidth]{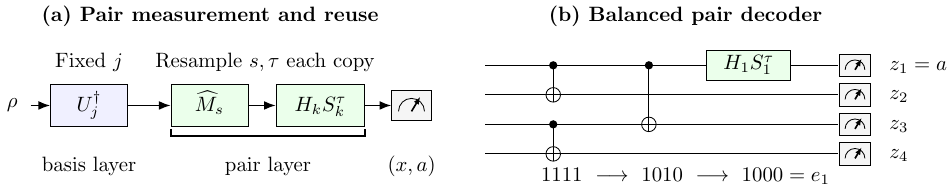}
	\setlength{\abovecaptionskip}{3pt}
	\caption{Pair measurements and basis-circuit reuse. (a) In the direct implementation, the basis choice $j$ is fixed within each block. The displacement $s$ and phase choice $\tau$ are resampled on each fresh copy. The local gates $S_k^\tau,H_k$ can be combined into one Clifford gate. (b) Two parallel CNOTs followed by $1\to3$ reduce the XOR displacement $1111$ to $e_1$.}
	\label{fig:architecture}
\end{figure*}

The same finite-field structure enables efficient synthesis of restricted Clifford unitaries. We identify Pauli labels with elements of $\bbF_d^2$ using a polynomial basis of $\bbF_d$ for the $X$ labels and its trace-dual basis for the $Z$ labels. The restricted Clifford group consists of Clifford unitaries whose conjugation action on these labels is $\bbF_d$-linear~\cite{Zhu2015RestrictedClifford}. It therefore permutes the Hankel MUBs, which correspond to the one-dimensional subspaces of $\bbF_d^2$. For any fixed polynomial basis, every restricted Clifford unitary can be implemented with at most six Hankel phases and six transversal Hadamard layers, up to a Pauli correction. Together with \thref{thm:circuits} and \pref{prop:typical-mub-depth}, this decomposition yields the following corollary.
\begin{corollary}[Restricted Clifford synthesis]\label{cor:restricted-clifford}
	For $n\ge2$ and any fixed polynomial basis of $\bbF_{2^n}$, every restricted Clifford unitary admits exact ancilla-free synthesis with depth $\caO(\log n)$ and gate count $\caO(n\log n)$. All but a fraction $2^{-\Omega(n)}$ of the group modulo global phases require depth $\Omega(\log n)$.
\end{corollary}

\emph{Application to classical shadows}---To achieve dimension-independent variance while retaining logarithmic depth, we construct classical shadows by measuring pairwise superpositions of basis states. Consider $K$ orthonormal bases $\caB_j$, and let $\caA$ be the ensemble of their $Kd$ basis projectors, each with weight $1/(Kd)$. The reconstruction requires only that $\caA$ form an exact projective $2$-design, meaning that it reproduces the second moment of uniformly distributed pure states. This condition holds for any complete set of MUBs~\cite{Ivanovic1981MUB,Wootters1989MUB,Klappenecker2005MUBDesigns,Scott2006Tight,Roy2007Bases}.

For each basis index $j\in\{1,\ldots,K\}$ and nonzero displacement $s\in\bbF_2^n$, we group the basis labels into $d/2$ disjoint pairs $\{x,x\oplus s\}$ and choose one endpoint of each pair as its representative $x$. For $\tau,a\in\{0,1\}$, set
\begin{equation}
	\ket{\phi^{\tau,a}_{j,s,x}}
	=\frac{\ket{\psi_{j,x}}+(-1)^a(-\rmi)^\tau
		\ket{\psi_{j,x\oplus s}}}{\sqrt{2}}.
	\label{eq:pair-states}
\end{equation}
The choices $\tau=0$ and $\tau=1$ probe the real and imaginary parts, respectively, of $\bra{\psi_{j,x}}\rho\ket{\psi_{j,x\oplus s}}$. For fixed $(j,s,\tau)$, the $d$ states in \eref{eq:pair-states} form an orthonormal basis. After sampling $j$, $s\ne0$, and $\tau$ independently and uniformly, we measure in this basis and record $\xi=(j,s,\tau,x,a)$. The corresponding projector is $\phi_\xi=\proj{\phi^{\tau,a}_{j,s,x}}$. There are $K_{\rmp}=2K(d-1)$ measurement settings, and the resulting positive-operator-valued measure (POVM) has elements $E_\xi=\phi_\xi/K_{\rmp}$. When the underlying bases form a complete MUB set, we call this the MUB--pair protocol.

For a state $\rho$, outcome $\xi$ occurs with probability $\tr(E_\xi\rho)$; $\E_\rho$ and $\Var_\rho$ denote expectation and variance over all measurement choices and outcomes. A fixed unbiased reconstruction assigns to each outcome a Hermitian operator $\hat\rho_\xi$, independent of the state and observable, such that $\E_\rho[\hat\rho_\xi]=\rho$ for every state. The pair reconstruction rescales the off-diagonal part of $\phi_\xi$ in $\caB_j$ and adds $\bbone/d$,
\begin{equation}
	\hat\rho_{\rmp,\xi}=\frac{\bbone}{d}
	+\frac{2(d^2-1)}d
	\left(\phi_\xi-\frac{P_{j,x}+P_{j,x\oplus s}}2\right).
	\label{eq:complete-D}
\end{equation}
For traceless $O$, the estimator $\hat o_{\rmp,\xi}(O)=\tr(O\hat\rho_{\rmp,\xi})$ thus uses only the off-diagonal part of each pair projector, whereas canonical reconstruction uses the full projector~\cite{Huang2020Shadows,Zhu2014Overcomplete,Innocenti2023Frames}.

\begin{theorem}[Pair-shadow reconstruction]\label{thm:linear}
	If the basis ensemble $\caA$ is an exact projective $2$-design, the pair reconstruction in \eref{eq:complete-D} is unbiased for every state $\rho$. For every state $\rho$ and traceless Hermitian observable $O$, the estimator satisfies
	\begin{equation}
		\Var_\rho[\hat o_{\rmp,\xi}(O)]\le3\|O\|_2^2.
		\label{eq:unbiased}
	\end{equation}
\end{theorem}
The variance bound in \eref{eq:unbiased} is asymptotically sharp in the worst case over states and observables. A related figure of merit is the squared shadow norm $\max_\rho\E_\rho[\hat o_{\rmp,\xi}(O)^2]$~\cite{Huang2020Shadows}. For any traceless Hermitian $O$, it is at most $4(1-1/d)\|O\|_2^2$, and the constant $4$ is also asymptotically sharp (\aref{app:linear}).

\begin{table}[!t]
	\caption{Comparison with global Clifford shadows~\cite{Huang2020Shadows} and MUB shadows~\cite{Zhang2024MinimalClifford,WangCui2024MUBShadows}. Depth bounds assume all-to-all connectivity and no ancillas. Global Clifford and MUB shadows use canonical reconstruction. Variance bounds are for single-shot estimates for any state and traceless Hermitian $O$ with \mbox{$\|O\|_2=1$}.}
	\label{tab:shadow-comparison}
	\centering
	\renewcommand{\arraystretch}{1.14}
	\begin{tabular*}{\columnwidth}{@{\extracolsep{\fill}}lcc@{}}
		\toprule
		Protocol & Depth bound & Variance bound\\
		\midrule
		Global Clifford
		& $\caO(n/\log n)$ & $2$\\
		MUB shadows ($S$--CZ)
		& $n+1$ & $d+1$\\
		MUB shadows (Fourier)
		& $\caO(\log n)$ & $d+1$\\
		MUB--pair shadows (Fourier)
		& $\caO(\log n)$ & $3$\\
		\bottomrule
	\end{tabular*}
\end{table}

The pair reconstruction is essential for this improvement. For the same complete MUB--pair POVM, canonical reconstruction has worst-case variance $\Theta(d)$ for traceless Hermitian $O$ with \mbox{$\|O\|_2=1$} (\emref{em:reconstruction}).

Like several existing shadow protocols~\cite{Mao2025QuditShadows,Park2025EquatorialShadows,Yang2026Settings,Cho2026BeyondDesigns,Zhang2025PhaseShadow}, ours attains, with a fixed unbiased reconstruction, order-optimal worst-case variance for observables of bounded Hilbert--Schmidt norm. For complete MUBs, it uses at most $2(d^2-1)$ distinct measurement bases. This number matches the $\Omega(d^2)$ lower bound for protocols based on orthonormal-basis measurements with constant worst-case variance and fixed unbiased reconstruction~\cite{Yang2026Settings}.

\emph{Pair circuit}---To implement the pair-basis measurement, we first apply $U_j^\dagger$, which maps each pair state to a superposition of $\ket{x}$ and $\ket{x\oplus s}$. A short circuit then maps this superposition to a computational basis state [\fref{fig:architecture}(a)]. This circuit uses a balanced CNOT tree determined by $s$. In each round, the current nonzero coordinates of $s$ are paired, and parallel CNOTs eliminate one coordinate per pair. After $\ceil{\log_2\wt(s)}$ rounds, the resulting invertible binary matrix $M_s$ satisfies $M_s s=e_k$ for the remaining nonzero coordinate $k$. The decoder $\widehat M_s$, defined by $\widehat M_s\ket{x}=\ket{M_sx}$, uses $\wt(s)-1$ CNOTs. The two decoded bitstrings differ only on qubit $k$, so applying $H_kS_k^\tau$ before readout completes the measurement. The full readout circuit is $H_kS_k^\tau\widehat M_sU_j^\dagger$. We take the representative $x$ with $(M_sx)_k=0$, relabeling $(x,a)$ as $(x\oplus s,a\oplus\tau)$ if the other endpoint was chosen in \eref{eq:pair-states}.

\begin{samepage}
	\begin{proposition}[Pair-layer resources]\label{prop:pair-layer-resources}
		For every $s\ne0$ and $\tau\in\{0,1\}$, the pair layer $H_kS_k^\tau\widehat M_s$ admits an ancilla-free circuit of depth $D_{\mathrm{pair}}$ and gate count $G_{\mathrm{pair}}$ satisfying
		\begin{equation}
			D_{\mathrm{pair}}\le\ceil{\log_2\wt(s)}+1,\qquad
			G_{\mathrm{pair}}\le\wt(s).
			\label{eq:pair-layer-resources}
		\end{equation}
	\end{proposition}
\end{samepage}
\begin{corollary}[MUB--pair circuit resources]\label{cor:mub-pair-circuit}
	For $n\ge2$, every pair-basis measurement associated with the Hankel MUB family admits an exact ancilla-free Clifford circuit with classical outcome relabeling and depth
	\begin{equation}
		D_{\mathrm{MUB\text{-}pair}}\le
		\left(\frac{144}{\log_2 3}+1\right)L+\caO\bigl(\sqrt{L\ell}\lsp\bigr).
		\label{eq:mub-pair-asym}
	\end{equation}
	The finite-width construction also gives
	\begin{equation}
		D_{\mathrm{MUB\text{-}pair}}\le D_{\mathrm{alg}}(n)+\ceil{L}.
		\label{eq:mub-pair-depth}
	\end{equation}
	In either case, the circuit can be chosen to use at most $n(3D_{\mathrm{MUB\text{-}pair}}+1)/4$ gates.
\end{corollary}
These bounds follow from fusing the decoder with the MUB readout circuit. For a noncomputational basis, write $V_{A_j}^\dagger=\widehat R_j C_j$, where $\widehat R_j\ket{x}=\ket{R_jx}$ for an invertible binary matrix $R_j$. Omitting $\widehat R_j$ leaves a circuit satisfying $H^{\otimes n}C_j\ket{\psi_{j,x}}=\ket{R_j^{\sfT}x}$. The decoder then uses displacement $R_j^{\sfT}s$, and classical outcome relabeling recovers the original labels. Swapping the control and target of each decoder CNOT while preserving the gate order moves the decoder before the Hadamards. The remaining one-qubit gates merge with the Hadamards into one layer, so the decoder adds at most $\ceil{L}$ layers (\aref{app:pair-circuit}).

\emph{Basis-circuit reuse}---To reduce circuit reconfiguration, we keep the basis-dependent prefix $C_j$ of the readout circuit fixed across a block of copies. Only the decoder and the final local layer change between copies, and their combined depth is at most $\ceil{L}+1$.

To analyze the resulting variance for a general ensemble of $K$ bases, we draw $N_B\ge1$ basis labels $J_1,\ldots,J_{N_B}$ independently and uniformly from $\{1,\ldots,K\}$ and use each $J_b$ for a block of $N_R\ge1$ fresh copies. For each copy $r$ in block $b$, the displacement $s\ne0$ and phase choice $\tau$ are resampled independently and uniformly, yielding outcome $\xi_{b,r}$. This sampling follows the idea of thrifty or multi-shot shadow estimation~\cite{Helsen2023Thrifty,Zhou2023MultiShot,Chen2024Nonstabilizerness}. Setting $o_{b,r}=\hat o_{\rmp,\xi_{b,r}}(O)$, we average the estimates as
\begin{equation}
	\bar o_{N_B,N_R}=\frac1{N_BN_R}
	\sum_{b=1}^{N_B}\sum_{r=1}^{N_R}o_{b,r}.
	\label{eq:thrifty-estimator}
\end{equation}
\begin{proposition}[Basis-circuit reuse]\label{prop:thrifty}
	If $\caA$ is an exact projective $2$-design, the estimator in \eref{eq:thrifty-estimator} satisfies
	\begin{equation}
		\Var_\rho(\bar o_{N_B,N_R})
		\le\frac{3+(N_R-1)(d-1)/d^2}{N_BN_R}\|O\|_2^2,
		\label{eq:thrifty-bound}
	\end{equation}
	for every state $\rho$ and traceless Hermitian $O$.
\end{proposition}
Compared with independent basis sampling, basis reuse adds at most $\|O\|_2^2/(dN_B)$ to the variance. The relative increase in the variance bound is thus below $N_R/(3d)$---negligible whenever $N_R\ll d$---while the number of basis draws decreases by a factor of $N_R$.
A similar benefit is known for thrifty shadow estimation with unitary $4$-designs~\cite{Helsen2023Thrifty,Zhou2023MultiShot,Chen2024Nonstabilizerness}, whereas \pref{prop:thrifty} requires only an exact projective $2$-design.

\emph{Discussion}---We have shown that the finite-field structure of complete sets of qubit MUBs can be harnessed to build circuits that are both shallow and ancilla-free. In-place Fourier transforms provide exact readout in every basis of the Hankel MUB family and synthesis of the restricted Clifford group, both with optimal worst-case logarithmic depth. Combined with pair-superposition measurements, these circuits enable classical shadows with logarithmic depth and dimension-independent variance for observables of bounded Hilbert--Schmidt norm. Reusing the basis-dependent circuit across copies further reduces circuit reconfiguration, with an exponentially small variance overhead. Moreover, the pair reconstruction applies to any collection of bases that form an exact projective $2$-design.

Our depth bounds assume all-to-all connectivity, which is readily available on trapped-ion processors and reconfigurable neutral-atom arrays~\cite{Debnath2016Processor,Bluvstein2022Transport}. Architectures with restricted connectivity will incur additional routing overhead. Natural next steps are to narrow the constant-factor gap between our upper and lower depth bounds and to optimize circuit compilation for specific hardware and noise. Such advances would further reduce the resource overhead of tomography, entanglement detection, and state verification in practice.

\emph{Acknowledgments}---We thank Datong Chen and Luyu Lu for inspiring discussions. This work is supported by Shanghai Science and Technology Innovation Action Plan (Grant No.\ 24LZ1400200), National Natural Science Foundation of China (Grant No.\ 92576101), Quantum Science and Technology-National Science and Technology Major Project (Grant No.\ 2024ZD0300101), and National Key Research and Development Program of China (Grant No.\ 2022YFA1404204).

\emph{AI use disclosure}---OpenAI ChatGPT (GPT-6) and Google Gemini Neon were used to assist with developing code and exploring proof strategies. The authors independently verified all resulting code and mathematical arguments and take full responsibility for the work.

\label{main-text-end}
\makeatletter
\if@filesw
  \immediate\write\@auxout{\string\citation{apsrev42Control}}
\fi
\makeatother
\bibliographystyle{apsrev4-2}
\ifdefined\AddToHook \AddToHook{env/thebibliography/begin}{\interlinepenalty=10000}
\fi
\bibliography{reference}

\bigskip
\onecolumngrid

\begin{center}\textbf{\large End Matter}\end{center}
\twocolumngrid
\appendix
\renewcommand{\theHsection}{endmatter.\Alph{section}}

\emsection{Hankel MUBs and circuit synthesis}{em:fourier-encoding}
Choose an irreducible polynomial $\pi_n(z)\in\bbF_2[z]$ of degree $n$ and set $\theta=z\bmod \pi_n(z)$, so that $\bbF_{2^n}=\bbF_2[z]/(\pi_n)$. For each $\alpha\in\bbF_{2^n}$, define the binary Hankel matrix
\begin{equation}
(A_\alpha)_{uv}=\Tr_{\bbF_{2^n}/\bbF_2}
(\alpha\theta^{u+v}),\qquad 0\le u,v<n,
\label{eq:main-hankel-mub}
\end{equation}
where $\Tr_{\bbF_{2^n}/\bbF_2}(\gamma)=\sum_{v=0}^{n-1}\gamma^{2^v}$ is the field trace. By linearity of the trace, $A_\alpha+A_{\alpha'}=A_{\alpha+\alpha'}$ over $\bbF_2$. Since the trace pairing is nondegenerate and $\alpha+\alpha'\ne0$ whenever $\alpha\ne\alpha'$, the matrix $A_\alpha+A_{\alpha'}$ is nonsingular over $\bbF_2$. Hence the bases formed by the columns of $V_{A_\alpha}H^{\otimes n}$ and $V_{A_{\alpha'}}H^{\otimes n}$ are mutually unbiased~\cite{Zhang2024MinimalClifford,Can2020Kerdock}. Together with the computational basis, these $2^n$ bases form a complete set of MUBs.

\begin{figure}[!b]
\centering
\includegraphics[width=\columnwidth]{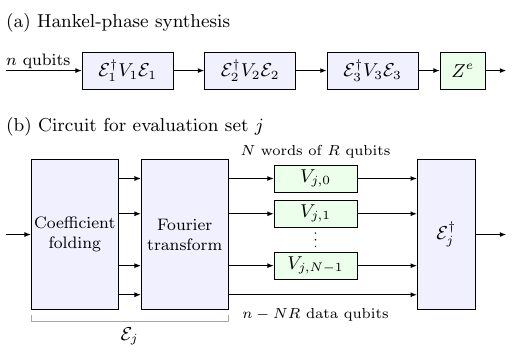}
\setlength{\abovecaptionskip}{5pt}
\caption{Logarithmic-depth synthesis of an $n$-qubit Hankel phase. (a) The three conjugated phases are applied sequentially and together reproduce $V_A$ up to a final layer of local $Z$ gates, $Z^e=\bigotimes_{u=0}^{n-1}Z_u^{(e)_u}$ with $e\in\bbF_2^n$. (b) The encoder $\caE_j$ performs coefficient folding and Fourier evaluation [\eref{eq:em-fourier-evaluations}]. The word phases $V_{j,k}$ act in parallel on disjoint registers, giving $V_j=(\bigotimes_{k=0}^{N-1}V_{j,k})\otimes\bbone_{2^{n-NR}}$. The inverse encoder restores the input coordinates.}
\label{fig:three-evaluation-sets}
\end{figure}

We now consider the synthesis of an arbitrary Hankel phase $V_A$. By \eref{eq:main-hankel-product}, the associated bilinear form $x^{\sfT}Ay$ is a binary linear functional of the polynomial product $f_xf_y$. Our strategy is to decompose this product into independent multiplications in a smaller finite field, so that the corresponding phases can be implemented in parallel.

For sufficiently large $n$, we choose a Fourier transform length $N=\prod_i(2^{p_i}-1)$ with distinct odd primes $p_i$ and a field extension degree $R$ divisible by each $p_i$, such that $2n/3\le NR\le3n/4$ and $\log_2 R=\caO\bigl(\sqrt{L\ell}\lsp\bigr)$. This choice ensures that $N\mid(2^R-1)$, so the field $\bbK=\bbF_{2^R}$ contains a primitive $N$th root of unity $\omega_N$. Since $\deg(f_xf_y)\le2n-2$ and $3NR\ge2n$, the Chinese remainder theorem (CRT) allows us to recover the product from its remainders modulo three pairwise coprime polynomials of degree $NR$. Each remainder occupies at most $3n/4$ qubits, leaving at least $n/4$ qubits available as workspace.

To enable efficient Fourier evaluation, we choose the three moduli to be $P_{\beta_j}(z^N)$, where $\beta_1,\beta_2,\beta_3\in \bbK$ have distinct minimal polynomials $P_{\beta_j}$ of degree $R$ over $\bbF_2$ and each $\beta=\beta_j$ has an $N$th root $\eta_\beta$ in $\bbK$. The distinct minimal polynomials ensure that the three moduli are pairwise coprime.

For each $\beta$, we have the ring isomorphisms
\begin{equation}
\bbF_2[z]/(P_\beta(z^N))
\cong \bbK[z]/(z^N-\beta)
\cong \bbK^N.
\label{eq:em-ring-decomposition}
\end{equation}
The first isomorphism identifies $z^N$ with $\beta$. The second evaluates a polynomial at the $N$ distinct roots $\eta_\beta\omega_N^k$, $0\le k<N$, of $z^N-\beta$. Hence multiplication modulo $P_\beta(z^N)$ reduces to $N$ independent multiplications in $\bbK$.

\begin{table}[!t]
\caption{Resource bounds for an $n$-qubit Hankel phase with all-to-all connectivity, where $L=\log_2n$ and $\ell=\log_2L$. The clean-ancilla construction uses the logarithmic-depth convolution circuit of Ref.~\cite{Cleve2016Designs} at each of $\caO(\log n)$ recursion levels.}
\label{tab:mub-compilation}
\centering\small
\setlength{\tabcolsep}{4pt}
\renewcommand{\arraystretch}{1.15}
\begin{tabular*}{\columnwidth}{@{\extracolsep{\fill}}lccc@{}}
\toprule
Method & Ancillas & Depth & Gates\\
\midrule
Direct $S$--CZ~\cite{Wang2023MUBCircuits,Zhang2024MinimalClifford}
& $0$ & $n$ & $\caO(n^2)$\\
Optimized CZ~\cite{Maslov2022DepthOptimization}
& $0$ & $n/2+\caO(L^2)$ & $\caO(n^2)$\\
Generic Clifford~\cite{Aaronson2004Stabilizer,Jiang2020SpaceDepth}
& $0$ & $\caO(n/L)$ & $\caO(n^2/L)$\\
Clean ancillas~\cite{Cleve2016Designs}
& $\caO(nL\ell)$ & $\caO(L^2)$ & $\caO(nL^2\ell)$\\
Fourier (this work)
& $0$ & $\caO(L)$ & $\caO(nL)$\\
\bottomrule
\end{tabular*}
\end{table}

The pointwise products of the evaluations from the three sets therefore determine $f_xf_y$ by linear reconstruction. Absorbing this reconstruction into the functional $\lambda_h$ in \eref{eq:main-hankel-product}, we obtain
\begin{equation}
x^{\sfT}Ay=
\sum_{j=1}^{3}\sum_{k=0}^{N-1}
\lambda_{j,k}\bigl(
f_x(\eta_{\beta_j}\omega_N^k)
f_y(\eta_{\beta_j}\omega_N^k)
\bigr),
\label{eq:em-product-decomposition}
\end{equation}
where each $\lambda_{j,k}:\bbK\to\bbF_2$ is a binary linear functional. Each map $(\gamma,\gamma')\mapsto\lambda_{j,k}(\gamma\gamma')$ defines a symmetric bilinear form on $R$-bit words and hence determines an $R$-qubit diagonal Clifford phase $V_{j,k}$ up to local $Z$ gates.

For each evaluation set, we reversibly encode the $N$ evaluations of $f_x$ in disjoint $R$-qubit registers, apply the corresponding word phases in parallel, and reverse the encoding. We process the three sets sequentially and apply a final layer of local $Z$ gates to obtain $V_A$ (\fref{fig:three-evaluation-sets}).

To implement the encoder, we group the input coefficients by index modulo $N$ and fold each group into a field element. After rescaling by $\eta_\beta^i$, a length-$N$ Fourier transform yields the desired evaluations,
\begin{equation}\label{eq:em-fourier-evaluations}
 g_i=\eta_\beta^i\sum_{\mathclap{0\le i+Nq<n}}x_{i+Nq}\beta^q,\quad
 f_x(\eta_\beta\omega_N^k)=\sum_{i=0}^{N-1}\omega_N^{ik}g_i.
\end{equation}
Here $0\le i,k<N$, and the second identity follows from $\eta_\beta^N=\beta$ and $\omega_N^N=1$. Retaining the highest $n-NR$ input coefficients makes the folding reversible.

Using the CRT factorization~\cite{Good1958} and Bluestein's identity~\cite{Bluestein1970}, we reduce the length-$N$ Fourier transform to shorter convolutions, which we implement using ternary Fourier transforms. The retained qubits serve as uninitialized workspace and are restored by reversing the encoding. Each forward or inverse length-$N$ transform has depth at most $24\log_3 N+\caO\bigl(\sqrt{L\ell}\lsp\bigr)$. The six transforms together account for the leading term in \eref{eq:log-depth-main}. Recursive synthesis of the word phases and all remaining operations contribute only to the correction term (\aref{app:log-depth}). \tref{tab:mub-compilation} compares resource bounds for Hankel phase synthesis.

At finite widths, a separate two-pass construction based on polynomial remainders gives tighter bounds (\aref{app:mub-circuit}). At $n=1000$, it synthesizes the Hankel phase in at most 126 layers, up to a known wire permutation. With classical outcome relabeling, MUB readout takes at most 124 layers, including the final Hadamard layer.

{\interlinepenalty=10000
\emsection{Pair-shadow reconstruction}{em:reconstruction} Our reconstruction exploits the off-diagonal coherences probed by pair-superposition measurements, which have previously been used in quantum tomography and shadow estimation~\cite{Goyeneche2015FiveBases,Wang2024DenseDualBases,Wang2025DenseDualShadows}. When the equally weighted vectors of the underlying bases form an exact projective $2$-design, these coherences suffice for unbiased estimation.\par}

For an operator $O$ on $\caH$, we define the dephasing map in $\caB_j$ by $\Delta_j(O)=\sum_x\tr(P_{j,x}O)P_{j,x}$. The off-diagonal part of the pair projector is $\Gamma_\xi=\phi_\xi-\Delta_j(\phi_\xi)$, as used in \eref{eq:complete-D}. For the pair POVM associated with an exact projective $2$-design $\caA$, the measurement channel $\caT$ and the off-diagonal map $\caC$ satisfy
\begin{align}
\caT(O)&=\sum_\xi\tr(E_\xi O)\phi_\xi
=\frac{O+\tr(O)\bbone}{d+1},
\label{eq:complete-physical-channel}\\
\caC(O)&=\sum_\xi\tr(E_\xi O)\Gamma_\xi
=\frac{d}{2(d^2-1)}O_0.
\label{eq:C-def}
\end{align}
Here $O_0=O-\tr(O)\bbone/d$. To derive these identities, note that each unordered pair $\{x,y\}$ within a basis belongs to a unique matching labeled by $x\oplus y$. We sum over the pairs, relative signs, and phase choices, using the full pair projectors for $\caT$ and their off-diagonal parts for $\caC$. Averaging over the bases and using the design identity $K^{-1}\sum_j\Delta_j(O)=[O+\tr(O)\bbone]/(d+1)$ yields both maps above. In particular, the equally weighted pair states also form an exact projective $2$-design. Inverting $\caC$ on traceless operators, we recover $\rho_0=\rho-\bbone/d$ from the expectation of $\Gamma_\xi$. Adding $\bbone/d$, we obtain
\begin{equation}
\hat\rho_{\rmp,\xi}
=\frac{\bbone}{d}+\caC^{-1}(\Gamma_\xi)
=\frac{\bbone}{d}+\frac{2(d^2-1)}{d}\Gamma_\xi.
\label{eq:pair-reconstruction-inverse}
\end{equation}
For a traceless Hermitian observable $O$, only the second term contributes to the estimate. Set $y=x\oplus s$ and $O^{(j)}_{xy}=\bra{\psi_{j,x}}O\ket{\psi_{j,y}}$. Then
\begin{equation}
\hat o_{\rmp,\xi}(O)=\frac{2(d^2-1)}d(-1)^a
\Rea\left[(-\rmi)^\tau O^{(j)}_{xy}\right].
\label{eq:pair-observable-estimator}
\end{equation}
The canonical reconstruction instead applies $\caT^{-1}$ to the full projector $\phi_\xi$, giving the canonical dual reconstruction operator $\hat\rho_\xi^{\mathrm{can}}=(d+1)\phi_\xi-\bbone$~\cite{Huang2020Shadows,Zhu2014Overcomplete,Innocenti2023Frames}.

For the same complete MUB--pair POVM, the worst-case variance over states and traceless Hermitian $O$ with \mbox{$\|O\|_2=1$} is $\Theta(d)$ for the canonical reconstruction (\aref{app:variance-comparisons}) and at most $3$ for the pair reconstruction (\thref{thm:linear}). For related work on noncanonical duals, see \rcites{Malmi2024Beyond,Fischer2024Dual,Caprotti2024Inversion}.
\label{end-matter-end}

\onecolumngrid
\clearpage
\begin{center}
\textbf{\large\hypertarget{supplemental-material}{}Supplemental Material}\\
\textbf{Ancilla-Free Log-Depth Circuits for Mutually Unbiased Bases and Classical Shadows}
\end{center}
We consider $n$ qubits in $\caH\cong\bbC^d$, where $d=2^n$, $L=\log_2 n$, and $\ell=\log_2 L$ for $n\ge2$. Bitstrings are columns over $\bbF_2$, with binary addition $\oplus$, Hamming weight $\wt(s)$, and unit bitstrings $e_k$. We write $\bbone$ for the identity and $\|\cdot\|_2$, $\|\cdot\|_\infty$ for the Hilbert--Schmidt and operator norms. Unless stated otherwise, circuits use CNOTs, CZs, and arbitrary one-qubit Clifford gates with all-to-all connectivity and no ancillas, intermediate measurements, or resets. Depth counts layers of disjoint gates and excludes computational-basis readout. Each one-qubit Clifford counts as one gate. We use the Hankel phases $V_A$ and pair states $\ket{\phi^{\tau,a}_{j,s,x}}$ defined in \eqsref{eq:hankel-phase}{eq:pair-states}, respectively. We label the pair measurement outcomes by $\xi=(j,s,\tau,x,a)$. We distinguish tracked wire permutations from circuits that restore the physical wire order.

For a positive integer $t$, a weighted ensemble of pure-state projectors $\{(\phi_i,w_i)\}_i$ with positive weights summing to one is an exact projective $t$-design if $\sum_i w_i\phi_i^{\otimes t}=P_{[t]}/D_{[t]}$~\cite{Scott2006Tight,Roy2007Bases}, where $P_{[t]}$ is the projector onto the symmetric subspace of $\caH^{\otimes t}$ and $D_{[t]}=\binom{d+t-1}{t}$ is its dimension.

\setcounter{section}{0} \setcounter{subsection}{0} \setcounter{equation}{0}
\counterwithout{equation}{section}
\renewcommand{\thesection}{S\arabic{section}}
\renewcommand{\thesubsection}{\thesection.\arabic{subsection}}
\renewcommand{\theequation}{S\arabic{equation}}
\renewcommand{\theHequation}{supp.\arabic{equation}}
\renewcommand{\theHsection}{supp.\arabic{section}}
\renewcommand{\theHsubsection}{supp.\arabic{section}.\arabic{subsection}}
\setcounter{theorem}{0} \setcounter{proposition}{0} \setcounter{lemma}{0} \setcounter{corollary}{0}
\renewcommand{\thetheorem}{S\arabic{theorem}}
\renewcommand{\theproposition}{S\arabic{proposition}}
\renewcommand{\thelemma}{S\arabic{lemma}}
\renewcommand{\thecorollary}{S\arabic{corollary}}
\renewcommand{\theHtheorem}{supp.\arabic{theorem}}
\renewcommand{\theHproposition}{supp.\arabic{proposition}}
\renewcommand{\theHlemma}{supp.\arabic{lemma}}
\renewcommand{\theHcorollary}{supp.\arabic{corollary}}
\setcounter{table}{0}
\renewcommand{\thetable}{S\arabic{table}}
\renewcommand{\theHtable}{supp.\arabic{table}}
\setcounter{figure}{0}
\renewcommand{\thefigure}{S\arabic{figure}}
\renewcommand{\theHfigure}{supp.\arabic{figure}}
\makeatletter
\def\@seccntformat#1{\@nameuse{the#1}\quad}
\def\@sectioncntformat#1{\@nameuse{the#1}}
\def\p@subsection{}
\makeatother
\begingroup
\makeatletter
\let\sm@contentsline\contentsline
\def\sm@section{section}
\def\sm@numbered@line\numberline#1#2\@nil#3#4{%
  \if\relax\detokenize{#1}\relax\else
    \sm@contentsline{section}{\numberline{#1}#2}{#3}{#4}%
  \fi}
\renewcommand{\contentsline}[4]{%
  \def\sm@kind{#1}%
\ifx\sm@kind\sm@section
    \sm@numbered@line#2\@nil{#3}{#4}%
  \else
    \sm@contentsline{#1}{#2}{#3}{#4}%
  \fi}
\makeatother
\small
\tableofcontents
\endgroup
\medskip

\section{Proofs of Theorem~\ref*{thm:circuits} and Corollary~\ref*{cor:restricted-clifford}: Logarithmic-depth circuit synthesis}\label{app:log-depth}
We prove the logarithmic depth bound by reducing an $n$-qubit Hankel phase to smaller Hankel phases using finite-field Fourier transforms. We first develop the required field arithmetic, then construct three sets of evaluation points and implement the corresponding Fourier transforms without ancillas. Combining these ingredients yields the asymptotic depth and gate-count bounds in \thref{thm:circuits}.

Let $D_{\rmH}(n)$ denote the minimum depth sufficient to implement any $n$-qubit Hankel phase exactly without ancillas, restoring the original wire order. Unless otherwise specified, logarithms in this section are binary.

\subsection{Field arithmetic using smaller phase circuits}\label{log:sec:word-operations}
For a Hankel matrix $A_{ij}=h_{i+j}$, the polynomial representation in \eref{eq:main-hankel-product} gives
\begin{equation}\label{log:eq:polar}
 q_A(x+y)-q_A(x)-q_A(y)=2\lambda_h(f_xf_y)\pmod4,
 \qquad \lambda_h(z^k)=h_k.
\end{equation}
Additions of bitstrings are over $\bbF_2$. The identity follows from \eref{eq:hankel-phase} and $x_i\oplus y_i=x_i+y_i-2x_iy_i$ for integer bits. We write $\bbZ_m=\bbZ/m\bbZ$ and denote the multiplicative group of a field $\bbF$ by $\bbF^\times$.

A normalized refinement of a symmetric binary form $B(x,y)$ is a function $q\colon\bbF_2^n\to\bbZ_4$ with $q(0)=0$ and $q(x+y)-q(x)-q(y)=2B(x,y)\pmod4$; we call $B$ the polar form. Two refinements differ by an additive map into $\bbZ_4$, hence twice a binary linear functional, implemented by one $Z$-gate layer. Any refinement of a $v$-qubit Hankel form thus costs at most $D_{\rmH}(v)+1$. A product phase on a binary algebra is a normalized refinement of $(x,y)\mapsto\lambda(xy)$, with $\lambda$ binary linear.

A word stores a field or quotient-ring element in binary coordinates; a unit is an invertible element. A matching consists of gates on disjoint wire pairs. A monomial map permutes words and scales each by a known unit. Encoders implement invertible coordinate maps, with tracked wire permutations: if $U\ket{x}=e^{\rmi\theta(x)}\ket{Ax}$, then $U^\dagger VU$ for diagonal $V$ applies its phase on $Ax$, canceling the input phases and restoring the original order.

The field bases used below are indexed by two integers. The following lemma allows us to reduce product phases in these bases to two Hankel phases.
\begin{lemma}[Two index sums]\label{log:lem:flatten}
Let $B$ be a symmetric bilinear form on $\bbF_2^{ab}$ with coordinates indexed by $(i,j)$, where $0\le i<a$ and $0\le j<b$. If the matrix entry $B_{(i,j),(i',j')}$ depends only on $i+i'$ and $j+j'$, then $B$ is the sum of two Hankel forms in the coordinate orders $i+aj$ and $i+a(b-1-j)$, respectively.
\end{lemma}
\begin{proof}
Use the orders $i+aj$ and $i+a(b-1-j)$. Fix a residue $0\le z<a$ of $i+i'$ modulo $a$. Write $u_k$ for the first Hankel moment at $z+ak$, and $v_k$ for the second at $z+a(2b-2-k)$. If the prescribed form has entries $H_{i+i',j+j'}$, the requirements for the two possible sums $i+i'=z,z+a$ are
\begin{equation}
 u_k+v_k=H_{z,k},\qquad
 u_{k+1}+v_{k-1}=H_{z+a,k}\qquad (0\le k\le2b-2).
\end{equation}
Set $u_0=v_{-1}=0$ and solve successively for $v_k,u_{k+1}$. At $z=a-1$ the second equation is unnecessary. All moments that correspond to actual entries have now been specified. The sum of the two phase refinements has the required polar form. Any remaining difference from the desired refinement can be corrected by a single layer of $Z$ gates.
\end{proof}

The binary degree of an element is its degree over $\bbF_2$, and the multiplicative order of a nonzero element $a$ is the smallest positive integer $m$ such that $a^m=1$. We use the standard finite-field facts about cyclic multiplicative groups, subfields and Frobenius conjugation~\cite[Chap.~2]{LidlNiederreiter}. Let $\bbK_0=\bbF_{2^r}$, where $r$ is even and coprime to three. Choose $\gamma,\omega\in\bbK_0$ with $\gamma$ of binary degree $r$ and $\omega$ of order three. Besides the ordinary power basis we use $\omega^f\gamma^j$, where $0\le f<2$ and $0\le j<r/2$, since $\gamma$ has degree $r/2$ over $\bbF_4$. For a power $B$ of three, choose $w$ of order $3B$ with $w^B=\omega$. Since $r$ is even and coprime to three, $2^r-1$ is divisible by three but not by nine. More generally, $2^{r3^j}-1$ contains exactly $j+1$ factors of three, as follows inductively from $x^3-1=(x-1)(x^2+x+1)$. Hence $2^r$ has order $B$ modulo $3B$, so the evaluation field $\bbK=\bbK_0(w)=\bbF_{2^R}$ has binary degree $R=Br$. We use the following tower basis for $\bbK$,
\begin{equation}\label{log:eq:tower}
 w^i\gamma^j,\qquad 0\le i<2B,\quad 0\le j<r/2.
\end{equation}
It has $R$ independent elements because the first $B$ powers of $w$ form a basis over $\bbK_0$, and $1,\omega$ span $\bbF_4$. Products of basis elements depend only on the two index sums, so \lref{log:lem:flatten} reduces their polar forms to two Hankel forms. For $B=1$, the same argument applies to $\bbK_0$. Multiplication by a power of $w$ shifts coefficient pairs $(w^i\gamma^j,w^{i+B}\gamma^j)$ cyclically, introducing powers of $\omega$ at wraparound. In the basis $(1,\omega)$, multiplication by $\omega$ maps $(a,b)$ to $(b,a+b)$, costing one CNOT up to relabeling. Thus multiplication by any power of $w$ costs at most one CNOT layer up to wire relabeling.

Define
\begin{equation}
 M_R=2+\max_{1\le v\le R}D_{\rmH}(v),
\end{equation}
where $D_{\rmH}(1)=1$. A word phase costs at most $2M_R$ layers, including the linear correction.

Fourier evaluation also requires multiplication by fixed field elements. We show how to implement these linear transformations using the phase circuits above.
\begin{lemma}[Multiplication by a fixed unit]\label{log:lem:scaling}
Let $a$ be a fixed unit in a binary polynomial quotient of dimension at most $R$, and encode an element $x$ in the ordinary power basis. An ancilla-free Clifford circuit on the qubits storing $x$ maps $\ket{x}$ to $e^{\rmi\theta(x)}\ket{ax}$ in depth $\caO(M_R)$. The same bound and map hold for a fixed nonzero scalar $a$ in $\bbK$ in the basis~\eqref{log:eq:tower}, or in $\bbK_0$ in the paired basis obtained by taking $B=1$.
\end{lemma}
\begin{proof}
Let $\caA$ be a finite commutative binary algebra with a nondegenerate product pairing $\lambda(xy)$ with binary Gram matrix $G$. Represent Pauli operators by their binary labels $(x,z)$, ignoring scalar phases. By \eref{log:eq:polar}, a phase $P_S$ with symmetric polar matrix $S$ sends $(x,z)$ to $(x,z+Sx)$, while transversal Hadamards $J$ exchange $x,z$. In coordinates $(x,y)$ with $y=G^{-1}z$, $P_G$ adds $x$ to $y$ and $JP_{G^{-1}}J$ adds $y$ to $x$. Thus the three-addition swap
\begin{equation}
 T_G=P_GJP_{G^{-1}}JP_G
\end{equation}
exchanges the coordinates.

For a unit $a\in\caA$, let $A$ be its multiplication matrix. The phases $P_{GA}$ and $P_{GA^{-1}}$ add $Ax$ and $A^{-1}x$ to $y$, respectively; their polar matrices are symmetric product forms. Applying $T_G,P_{GA^{-1}},T_G,P_{GA},T_G$ in that order maps a pure $Z$ label as follows:
\begin{equation}
(0,y)\to(y,0)\to(y,A^{-1}y)\to(A^{-1}y,y)\to(A^{-1}y,0)\to(0,A^{-1}y).
\end{equation}
The original $Z$ label becomes $GA^{-1}G^{-1}z=A^{-\sfT}z$, since $GA=A^{\sfT}G$. Thus the circuit sends $\ket{x}$ to $e^{\rmi\theta(x)}\ket{Ax+b}$, where $b$ is fixed by the signs of the transformed $Z$ generators. One $X$ layer removes $b$. Only $G,G^{-1},GA,GA^{-1}$ and local Clifford gates are needed.

In a polynomial quotient of dimension $s$, let $\lambda$ extract the coefficient of $z^{s-1}$. Its Hankel Gram matrix $G$ has zeros for $i+j<s-1$ and ones for $i+j=s-1$. Let $J_s$ reverse the coefficient order. Then $GJ_s$ is a unit lower triangular Toeplitz matrix, and so is its inverse. Thus the pairing is nondegenerate and $G^{-1}=J_s(GJ_s)^{-1}$ is Hankel. The matrices $GA$ and $GA^{-1}$ are also Hankel since they represent product forms.

For the tower basis, extract the coefficient of $w^{B-1}\gamma^{r/2-1}$ and apply a nonzero binary functional on $\bbF_4$. In the word order $1,w,\ldots,w^{B-1}$ over $\bbK_0$, the Gram matrix is $J_B\otimes G_{\bbK_0}$, since only exponent sums $B-1$ contribute. Its inverse is $J_B\otimes G_{\bbK_0}^{-1}$. The coefficient Gram matrix on $\bbK_0$ over $\bbF_4$ and its inverse are Hankel by the preceding triangular argument. In binary coordinates their blocks take the forms $J_0M_c$ and $M_cJ_0^{-1}$, respectively, where $J_0$ is the Gram matrix of the nonzero binary product pairing in the basis $(1,\omega)$ (nondegenerate by field invertibility), and $M_c$ is multiplication by the field-matrix entry $c$. Both blocks are symmetric by self-adjointness of field multiplication. Write $i=i_0+Bf$ in \eref{log:eq:tower}, with $0\le i_0<B$ and $f\in\{0,1\}$. Reversal forces $i_0+i'_0=B-1$, so the full $i$-sum determines $f+f'$. Thus both matrices depend only on the two index sums. Together with the product forms $GA,GA^{-1}$ they cost $\caO(M_R)$ by \lref{log:lem:flatten}.

\end{proof}

\begin{lemma}[Coefficient folding and basis conversion]\label{log:lem:fold}
Suppose $\beta=wc_0$ with $c_0\in \bbK_0^\times$, $\gamma=\beta^B$ of binary degree $r$, and $\alpha=w^{a_0}u_0$ with $u_0\in\bbK_0^\times$. On $n$ qubits with $2n/3\le NR\le n$, an encoder of depth $\caO(M_R)$ implements the following map on $x\in\bbF_2^n$ up to input-dependent phases and tracked wire permutations:
\begin{equation}
x\longmapsto \bigl(g_0(x),\ldots,g_{N-1}(x),x_{NR},\ldots,x_{n-1}\bigr),
\qquad
g_i(x)=\alpha^i\sum_{0\le i+Nk<n}x_{i+Nk}\beta^k,\qquad 0\le i<N.
\label{log:eq:fold}
\end{equation}
Each $g_i(x)\in \bbK$ is stored in the basis~\eqref{log:eq:tower}.
\end{lemma}
\begin{proof}
A rectangular Toeplitz addition across two disjoint registers of total width at most $R$ costs $\caO(M_R)$: reverse the controls to obtain a Hankel cross block, extend it to a Hankel matrix on both registers, and cancel the diagonal blocks with parallel phases. Hadamards on the targets convert the cross phase into the addition.

To convert a $\bbK_0$ word between its ordinary binary power basis in $\gamma$ and the basis $(1,\omega)\gamma^j$, $j<r/2$, write the monic minimal polynomial over $\bbF_4$ as $A_0+\omega B_0$, where $A_0,B_0\in\bbF_2[z]$, $\deg A_0=r/2=:s$, and $\deg B_0<s$. Since $\gamma$ has binary degree $r$, $B_0\ne0$; irreducibility of the minimal polynomial and $\deg B_0<s$ imply $\gcd(A_0,B_0)=1$. For binary polynomials $a,b$ of degree below $s$, form $B_0a+A_0b$ and multiply its field value by $B_0(\gamma)^{-1}$. The result is $a(\gamma)+\omega b(\gamma)$ since $A_0(\gamma)+\omega B_0(\gamma)=0$. To implement this map, add the quotient of $B_0a$ by $A_0$ to $b$ and call the result $v$. The quotient map is Toeplitz because reversing the coefficient order reduces polynomial division to multiplication by a fixed truncated power series. Multiply $a$ by $B_0$ modulo $A_0$ to obtain $u$. Now the desired polynomial is $u+A_0v$. Add its low half contribution from $A_0v$ to $u$ and replace $v$ by the high half of $A_0v$. The former is Toeplitz; the latter multiplies by the reversed monic polynomial modulo $z^s$ in reversed order, hence is invertible. This constant number of scalings and additions gives a depth of $\caO(M_R)$ in either direction by \lref{log:lem:scaling}.

In each residue class modulo $N$, the first $R$ bits occupy a word in the power basis of $\beta$, and the remaining bits in that residue class form a polynomial $b'$ of degree less than $R$ because $NR\ge2n/3$. The identity $\beta^{Bj+i}=\gamma^jw^ic_0^i$ for $0\le i<B$ identifies groups of power-basis coefficients with ordinary $\bbK_0$ words. Add their contribution $\beta^R b'$ to the low word $a$: multiply $a$ by $\beta^{-R}$, add the high bits, and reverse that multiplication. Both multiplications are blockwise scalings of $\bbK_0$ words because $\beta^R=\gamma^r$. Group the coordinates by residue modulo $B$. The identity $\beta^i=w^ic_0^i$ reduces the basis change to the preceding conversion and scalings on the independent $\bbK_0$ words. Finally multiplication by $\alpha^i$ shifts and scales those words. The operations on distinct residue classes run in parallel and require no ancillas.
\end{proof}

\subsection{Three sets of polynomial evaluation points}\label{log:sec:evaluation-sets}
We now choose the field size and Fourier transform length so that each evaluation set fits on the input register and the three sets together determine the polynomial product. We first construct pairwise coprime transform lengths that will serve as factors of $N$.

\begin{lemma}[Coprime lengths]\label{log:lem:orders}
For sufficiently large $L$, put
\begin{equation}
 s_0=\floor{\sqrt{L/\ell}\lsp},\qquad Y=\ceil{L/s_0}.
\end{equation}
There exist distinct odd primes $p_1,\ldots,p_{s_0}$ and an even integer $u\ge L$ with $\gcd(u,3)=1$ such that each $p_i$ divides $u$. The integers $a_i=2^{p_i}-1$ are pairwise coprime and each is coprime to three. Moreover,
\begin{equation}\label{log:eq:orders}
 a_i\mid(2^u-1),\qquad Y\le\log a_i\le16Y,\qquad \log u=\caO(Y).
\end{equation}
\end{lemma}
\begin{proof}
We need $s_0$ primes in $(Y,16Y]$. For completeness, let $\psi(m)=\log\lcm(1,\ldots,m)$. For each prime power $p^j$, the factorial formula contributes $\left(\floor{2m/p^j}-2\floor{m/p^j}\right)\log p$ to $\log\binom{2m}{m}$; the integer in parentheses is zero or one. Every prime power in $(m,2m]$ contributes once. Hence
\begin{equation}
 \psi(2m)-\psi(m)\le\log\binom{2m}{m}\le\psi(2m).
\end{equation}
Since $2m-\log(2m+1)\le\log\binom{2m}{m}\le2m$, summing the upper bound over powers of two gives $\psi(Y)\le4Y$, and the lower bound gives $\psi(16Y)\ge16Y-\log(16Y+1)$. The contribution from powers $p^j$ with $j\ge2$ is at most $4\sqrt{Y}\lsp[\log(16Y)]^2=o(Y)$, since $p\le4\sqrt{Y}$ and $j\le\log(16Y)$. Thus for sufficiently large $Y$ the primes in $(Y,16Y]$ contribute at least $10Y$ to $\psi(16Y)-\psi(Y)$, and their number is at least $10Y/\log(16Y)>s_0$ since $Y/s_0\ge\ell$ and $\log(16Y)<\ell$ for large $L$.

Choose $s_0$ of these primes $p_i$ and put $a_i=2^{p_i}-1$. They are coprime to three because $p_i$ is odd, and pairwise coprime because $\gcd(2^v-1,2^w-1)=2^{\gcd(v,w)}-1$ by the Euclidean algorithm. The length bounds follow from $p_i>Y$. Take $u=2^{\ceil{\log L}}\prod_i p_i$. Then $u$ is even, coprime to three, and divisible by every $p_i$. Finally,
\begin{equation}
 \log u\le\ell+1+s_0\log(16Y)=\caO(Y),
\end{equation}
since $s_0\log s_0=\caO(Y)$ and $Y=\Theta\bigl(\sqrt{L\ell}\lsp\bigr)$.
\end{proof}

\begin{lemma}[Three polynomial evaluation sets]\label{log:lem:evaluation-sets}
For sufficiently large $n$, let $s_0$, $Y$, $u$, and $a_1,\ldots,a_{s_0}$ be as in \lref{log:lem:orders}. There exist an even integer $2\le k_0\le s_0$, a positive even integer $r$ with $u\mid r$ and $\gcd(r,3)=1$, and powers of three $B,b_1,\ldots,b_{k_0}$ such that, for $N=\prod_{i=1}^{k_0}a_i$ and $R=Br$,
\begin{equation}
100s_0a_i\le b_i<300s_0a_i,\quad b_i\mid B \quad (1\le i\le k_0),
\qquad
\frac{2n}{3}\le NR\le\frac{3n}{4},\quad r\ge16L,\quad \log R=\caO(Y).
\label{log:eq:width}
\end{equation}
Let $\bbK_0=\bbF_{2^r}$ and $\bbK=\bbK_0(w)$, where $w$ has order $3B$ and $w^B=\omega$. There exist a primitive $N$th root $\omega_N\in\bbK_0$ and three elements $\alpha_j\in \bbK^\times$ such that $\beta_j=\alpha_j^N$ and $\gamma_j=\beta_j^B$ have binary degrees $R$ and $r$, respectively, with $\gamma_j\in\bbK_0$. The elements $\beta_j$ have pairwise distinct minimal polynomials over $\bbF_2$. We can choose $\beta_j=wc_j$ and $\alpha_j=w^{a_0}u_j$, where $c_j,u_j\in\bbK_0^\times$ and $a_0N\equiv1\pmod{3B}$. The combined evaluation map on the three sets $\{\alpha_j\omega_N^i:0\le i<N\}$ is injective on binary polynomials of degree at most $2n-2$. In the notation of Appendix~\ref{em:fourier-encoding}, $\eta_{\beta_j}=\alpha_j$.
\end{lemma}

\begin{proof}
Choose $b_i$ to be the least power of three at least $100s_0a_i$, and $B=\max_i b_i$, so $\log B=\caO(Y)$. Take the longest even prefix of the factors $a_i$ whose product $N$ is at most $T_0=n/(24uB)$. For sufficiently large $L$, the product of the first two factors does not exceed $T_0$, since $\log(uB)=\caO(Y)=o(L)$ and $\log a_i=\caO(Y)$. The full product is at least $2^{s_0Y}\ge n$, so $N$ contains an even number $2\le k_0\le s_0$ of factors. At most two unused factors are needed to exceed $T_0$; if only one remains, the entire product already exceeds $T_0$. In either case
\begin{equation}
 \frac{T_0}{(\max_i a_i)^2}<N\le T_0.
\end{equation}
Retain these $k_0$ factors and their associated $b_i$ without changing $B$. Thus $N=\prod_{i=1}^{k_0}a_i$, where $100s_0a_i\le b_i<300s_0a_i$ and $b_i\mid B$ for each retained factor.

Let $r$ be the least multiple of $u$ coprime to three that is at least $2n/(3NB)$, and put $R=Br$. The gaps between admissible multiples are at most $2u$, and $r\ge16u\ge16L$ by the upper bound on $N$. The upper width bound follows from $2uNB\le n/12$, and the lower width bound follows from the choice of $r$. The lower bound on $N$ gives $r<16u(\max_i a_i)^2+2u$, so $\log R=\caO(Y)$. Set $\bbK_0=\bbF_{2^r}$ and $\bbK=\bbF_{2^R}$ as in Sec.~\ref{log:sec:word-operations}; since $u\mid r$, every $a_i$ divides $2^r-1$ and their pairwise coprimality implies $N\mid(2^r-1)$. Thus $\bbK_0$ contains an element of order $N$, called a primitive $N$th root.

For $u_0\in\bbK_0^\times$, set $c_0=u_0^N$ and $\gamma=\omega c_0^B$. We seek three values of $\gamma$ of binary degree $r$ in distinct Frobenius orbits. The number of possible values of $\gamma$ is $(2^r-1)/\gcd(NB,2^r-1)\ge(2^r-1)/(3N)$, since $2^r-1$ has precisely one factor of three. Fewer than $2^{r/2+1}$ elements lie in proper subfields. By \eref{log:eq:width}, $N\le2^{r/16}$, so $(2^r-1)/(3N)-2^{r/2+1}>2r$ for sufficiently large $L$. A degree-$r$ Frobenius orbit (under iterated squaring) has $r$ elements, so three distinct orbits exist. For each choice set
\begin{equation}
 \beta=wc_0,\qquad\alpha=w^{a_0}u_0,\qquad a_0 N\equiv1\pmod{3B},
\end{equation}
where $\omega=w^B$ and $a_0$ exists since $\gcd(N,3B)=1$. Then $\alpha^N=\beta$ and $\beta^B=\gamma$. In particular $\beta$ generates $\bbK$, because its powers generate $\bbK_0$ and then $w=\beta/c_0$. If $\omega_N$ is a primitive $N$th root, the points $\alpha\omega_N^i$, $0\le i<N$, determine the binary polynomial remainder modulo $P_\beta(z^N)$, where $P_\beta$ is the binary minimal polynomial of $\beta$. To see this, a binary polynomial vanishing at all the points is divisible over $\bbK$ by $z^N-\beta$ and by all its distinct Frobenius conjugates; their product is $P_\beta(z^N)$. Since the three $\gamma_j=\beta_j^B$ lie in distinct Frobenius orbits, so do the $\beta_j$. Their minimal polynomials are therefore distinct, and the three moduli $P_{\beta_j}(z^N)$ are pairwise coprime. Their combined degree is $3NR\ge2n$; hence the combined evaluation map is injective on binary polynomials of degree at most $2n-2$.
\end{proof}

\subsection{Ancilla-free Fourier transforms}
The Fourier transforms account for the leading term in the circuit depth. We implement them by combining shorter transforms and using the remaining data qubits as workspace.

A length-$q$ Fourier transform with primitive $q$th root of unity $\omega_q$ maps $(X_j)_{j=0}^{q-1}$ to $Y_i=\sum_{j=0}^{q-1}\omega_q^{ij}X_j$. Since $q$ is odd, the normalization factor $1/q$ equals one in characteristic two. Thus the inverse transform is obtained by replacing $\omega_q$ with $\omega_q^{-1}$.

\begin{lemma}[Tensor products of ternary Fourier transforms]\label{log:lem:tern}
Let $F_i$ be a length-$3^{h_i}$ Fourier matrix with primitive root in $\langle w\rangle$. On axis $i$ of an array over $\bbK$, let $\widetilde F_i$ be a direct sum of copies of $F_i$ or $F_i^{-1}$ on disjoint blocks of $3^{h_i}$ coordinates and an identity on the remaining coordinates of that axis. With each element of $\bbK$ stored in the basis~\eqref{log:eq:tower}, a CNOT circuit implements $\bigotimes_i\widetilde F_i$ up to tracked wire permutations in depth at most
\begin{equation}\label{log:eq:tern}
 3\sum_i h_i+\max_i h_i+1 .
\end{equation}
\end{lemma}
\begin{proof}
For the three-point transform $F_3=(\omega^{2ij})_{0\le i,j<3}$, in the pair basis $(1,\omega)$ use the following three matchings, with wires numbered zero through five:
\begin{equation}
 (3\to0,1\to4,5\to2),\quad
 (0\to5,2\to1,4\to3),\quad
 (3\to2,1\to0,5\to4).
\end{equation}
Read the output wires in the order $3,0,1,4,5,2$. This realizes $\diag(\omega,\omega,1)F_3\diag(1,1,\omega^2)$, as checked by applying the matchings to the six unit vectors. Replacing $\omega^2$ by $\omega$ in $F_3$ simply exchanges its last two rows. In the radix-three factorization~\cite{CooleyTukey1965} of a length-$3q$ transform with root $\omega_{3q}$,
\begin{equation}
 Y_{3v+e}=\sum_{i<q}(\omega_{3q}^3)^{vi}\omega_{3q}^{ei}\sum_{j=0}^2(\omega_{3q}^q)^{ej}X_{i+jq},\label{log:eq:radix}
\end{equation}
all factors $\omega_{3q}^{ei}$ and the pair corrections are powers of $w$. Align the stages across axes, inserting identity stages on axes with fewer stages. Within each stage, run the three-layer matchings for the respective axes in succession. At each common boundary, combine the scalings by powers of $w$ into one monomial map of depth one. The matchings contribute $3\sum_i h_i$ layers and the boundaries at most $1+\max_i h_i$. On each axis the identity blocks require no gates, and an inverse transform uses the inverse root.
\end{proof}

Using Bluestein's identity~\cite{Bluestein1970}, we reduce several length-$a_i$ Fourier transforms to length-$b_i$ transforms, where $b_i$ is a power of three.
\begin{lemma}[Packed chirp transform]\label{log:lem:packed}
Take $a=a_i$ and $b=b_i$ from \lref{log:lem:evaluation-sets}, and let $\omega_a$ be a primitive $a$th root in $\bbK_0$. Let $l$ be the largest odd integer not exceeding $b/a-1$. In each of two registers of $b$ words over $\bbK$, designate $l$ blocks of length $a$. An ancilla-free Clifford circuit on the $2bR$ qubits implements the following map in logical coordinate order up to input-dependent phases and tracked wire permutations
\begin{equation}\label{log:eq:packed-map}
 F^{\oplus 2l}\oplus W,\qquad
 F=(\omega_a^{ij})_{0\le i,j<a},\qquad W\in\GL_{2(b-la)}(\bbK).
\end{equation}
The circuit uses eight successive rounds, each applying a length-$b$ Fourier transform or its inverse to each of the two registers in parallel. It also uses a constant number of monomial layers and weighted-addition matchings.
\end{lemma}
\begin{proof}
Put $M=\diag(\omega_a^{j^2/2})$, with the exponents interpreted modulo the odd number $a$. Then
\begin{equation}
 F=MCM,\qquad C_{ij}=\omega_a^{-(i-j)^2/2}.
\end{equation}
This uses $ij=(i^2+j^2-(i-j)^2)/2$ modulo $a$. Reversing the signs of the exponents gives $C^{-1}$ since $F^{-1}_{ij}=\omega_a^{-ij}$. Divide each length-$b$ register into $l$ blocks of length $a$ and one last block of length $b-la\in[a,3a)$. Let $A$ be cyclic convolution on all $b$ words (the matrix is constant along cyclic diagonals) with kernel $\omega_a^{-k^2/2}$ at offsets $-(a-1)\le k\le a-1$, and zero elsewhere. Assign alternating signs $+,-$ to all blocks including the last. Their number is even. Let $P$ multiply each block by $\omega$ or $\omega^{-1}$ according to its sign. Then
\begin{equation}\label{log:eq:mask}
 PAP+P^{-1}AP^{-1}=\diag(C,\ldots,C,C_{\mathrm{last}}).
\end{equation}
Opposite signs cancel because the characteristic is two; equal signs yield $\omega+\omega^{-1}=1$. Different blocks of the same sign are separated cyclically by at least one whole block of length $a$ or greater, so the kernel cannot couple them. 	Reversing the signs of the exponents gives $C^{-1}$ in place of $C$ on the full blocks.

For corresponding full blocks of the two registers, initially apply $M$ and $M^{-1}$ respectively, then use the three additions
\begin{equation}
 y\gets y+Cx,\qquad x\gets x+C^{-1}y,\qquad y\gets y+Cx.
\end{equation}
Substitution gives $(C^{-1}y,Cx)$. Exchange the registers and apply $M,M^{-1}$; the outputs are respectively $F$ and $F^{-1}$ on the original inputs. Negating the latter frequency index yields $F$. By \eref{log:eq:mask}, the two remaining blocks of $b-la$ words interact only with each other. Each addition between these blocks is invertible even if the convolution matrix is singular, so their combined map is the invertible $W$ in \eref{log:eq:packed-map}.

For the depth count, let $F_b$ be the length-$b$ Fourier matrix with root $w^{3B/b}$. A cyclic convolution is $F_b^{-1}\Delta F_b$ with $\Delta$ diagonal, since cyclic shifts multiply Fourier components by powers of the root. To implement $y\gets y+PAPx$, we encode $x$ and $y$ using $F_bP$ and $F_bP^{-1}$, respectively. In these coordinates, the operation reduces to parallel additions between corresponding words, weighted by the diagonal entries of $\Delta$. For the other summand in \eref{log:eq:mask}, exchange the two coordinate maps. Write $\caF_\sigma=(F_bP^\sigma)\oplus(F_bP^{-\sigma})$ for the encoding on the two registers, with $\sigma\in\{+1,-1\}$. By \eref{log:eq:mask}, each of the three additions above splits into two. The resulting six additions use the following values of $\sigma$ in order:
\begin{equation}
 +1,\ -1,\ -1,\ +1,\ +1,\ -1.
\end{equation}
Between consecutive additions with the same sign, the next encoding $\caF_\sigma$ cancels the preceding decoding $\caF_\sigma^{-1}$. The four runs of equal signs each require one encoding and one decoding, giving eight length-$b$ Fourier transforms or inverses on each register. All other maps are a constant number of monomial layers and weighted matching layers. The monomial layers may scale by arbitrary nonzero elements of $\bbK$, which are covered by \lref{log:lem:scaling}.
\end{proof}

\begin{lemma}[Ancilla-free length-$N$ Fourier transform]\label{log:lem:combined}
Let $N$, $a_i,b_i$, $\bbK$, and $\omega_N$ be as in \lref{log:lem:evaluation-sets}. Store each element of $\bbK$ in the tower basis \eref{log:eq:tower} with $\gamma=\gamma_j$ for the chosen evaluation set. An ancilla-free circuit on the $n$ data qubits implements the length-$N$ Fourier transform in depth at most
\begin{equation}\label{log:eq:fourierbound}
 \frac{24}{\log_2 3}L+\caO(Y+M_R).
\end{equation}
Let $F_N=(\omega_N^{ij})_{0\le i,j<N}$. Up to input-dependent phases and tracked wire permutations, the circuit implements $(x,y)\mapsto(F_Nx,Cy)$, where $x\in \bbK^N$ is the Fourier input, $y\in\bbF_2^{n-NR}$ contains the remaining data bits, and $C\in\GL_{n-NR}(\bbF_2)$.
\end{lemma}
\begin{proof}
The Chinese remainder theorem (CRT) factorization~\cite{Good1958} expresses the length-$N$ Fourier matrix as a tensor product of the length-$a_i$ matrices up to index permutations: write the input index as $\sum_i(N/a_i)x_i$ and use the residues $y_i$ of the output index. The kernel factors as $\prod_i(\omega_N^{N/a_i})^{x_i y_i}$.

Group the even number of axes into pairs. For a group of total active size $p=\prod_{i\in\mathrm{group}}a_i$, there are $p/a_i$ lines along axis $i$. With $l_i$ as in \lref{log:lem:packed}, pad the line count to a multiple of $2l_i$ and use the packed chirp transform on each such batch. The required number of positions is
\begin{equation}
 m_{p,i}=2b_i\ceil{\frac{p/a_i}{2l_i}},
 \qquad
 \frac{m_{p,i}}p
 \le\left(1+\frac3{l_i}\right)
       \left(1+\frac{2l_i}{p/a_i}\right).
\end{equation}
Here $100s_0-3<l_i\le300s_0$, and $p/a_i\ge2^Y$, so for sufficiently large $L$ the ratio is at most $1+1/(10s_0)$. Give each group $m_p=\max_i m_{p,i}$ positions. For each axis, place each active line in a full block. The other coordinates fill the unused full blocks and the last block of each packed register. By \eref{log:eq:packed-map}, the unused full blocks undergo their own length-$a_i$ transforms and the last blocks undergo $W$. Undo the placement permutation after the transform. Tensor these padded groups, so the total number of field words is at most
\begin{equation}
 N\left(1+\frac{1}{10s_0}\right)^{s_0/2}<\frac43 N .
\end{equation}
By \eref{log:eq:width}, all these field words fit within the $n$ input qubits. Since the map is block diagonal, the additional words can have arbitrary initial values without affecting the desired outputs.

Synchronize the two packed circuits of all groups, padding with identities. Monomial maps on separate tensor indices combine into one operation of depth $\caO(M_R)$ by \lref{log:lem:scaling}. To add a nonzero multiple of a source word, scale the source by that weight, perform an unweighted addition, and reverse the scaling. At the level of binary coordinate maps, the scalings commute with additions on other tensor axes. The corresponding scalings therefore combine, and the unweighted matchings run consecutively. The two packed schedules require only a constant number of general scaling layers, costing $\caO(M_R)$, and $\caO(k_0)$ matching layers outside the ternary stages. For each of the eight Fourier rounds in each schedule, apply \lref{log:lem:tern}, keeping the separate axes of the padded groups. Their total leading cost is $3\sum_i8\log_3 b_i$, and the boundary costs are $\caO(\max_i\log b_i)$ because there are 16 synchronized rounds. In particular the total depth is bounded by
\begin{equation}
 \frac{24}{\log_2 3}\sum_i\log b_i+\caO(k_0+\max_i\log b_i+M_R).
\end{equation}
As $100s_0a_i\le b_i<300s_0a_i$, $\sum_i\log b_i\le\log N+k_0\log(300s_0)\le L+\caO(s_0\log s_0)$. Also $\max_i\log b_i=\caO(Y)$ and $s_0\log s_0=\caO(Y)$ for large $L$. This proves \eref{log:eq:fourierbound}. Track permutations and reverse them with the encoder.
\end{proof}

\subsection{Asymptotic depth and gate count}\label{log:sec:depth-proof}
\begin{proof}[Proof of the asymptotic depth bound in \thref{thm:circuits}]
By \lref{log:lem:evaluation-sets}, the combined evaluation map is injective on the product polynomials. The functional $\lambda_h$ in \eref{log:eq:polar} thus induces a linear functional on the evaluation image. Extend it to the full array and restrict it to each coordinate to obtain the word product phases. For each evaluation set, \lref{log:lem:fold} gives preprocessing cost $\caO(M_R)$ and \lref{log:lem:combined} gives the Fourier-transform depth. Apply parallel word phases of depth $\caO(M_R)$ (\lref{log:lem:flatten}) and undo the full encoder. Because the word phases are diagonal, reversing the encoder restores the input coordinates and cancels its input-dependent phases. Three Fourier transforms, their inverses, and one sign layer suffice. Thus
\begin{equation}\label{log:eq:recurrence}
 D_{\rmH}(n)\le\frac{144}{\log_2 3}L+\caO(Y+M_R),
 \qquad \log R=\caO(Y)=o(L).
\end{equation}
Write $a_*=144/\log_2 3$. Since $Y=o(L)$ and $\log R=o(L)$, fix a threshold above which the recurrence implies $D_{\rmH}(n)\le(a_*+1)L+(C/2)L$ whenever the induction hypothesis $D_{\rmH}(j)\le C\log j$ holds for $2\le j<n$. Indeed $R<n$ and $M_R\le3+C\log R$; the threshold can be chosen independently of $C$. For $C\ge2(a_*+1)$ large enough to cover the finite initial range, strong induction thus gives $D_{\rmH}(n)\le C L$. Substituting the bound back into \eref{log:eq:recurrence} yields
\begin{equation}
 D_{\rmH}(n)\le a_*L+\caO\bigl(\sqrt{L\ell}\lsp\bigr),
\end{equation}
as asserted in \eref{eq:log-depth-main}.

For a lower bound on $D_{\rmH}(n)$, consider the all-ones Hankel matrix. Its phase maps a one-qubit $X_i$ under Clifford conjugation to a Pauli supported on all $n$ qubits by \eref{log:eq:polar}. Each disjoint two-qubit layer can at most double the support of a Pauli. Hence $D_{\rmH}(n)\ge\ceil{L}$, so $D_{\rmH}(n)=\Theta(L)$.

Appending one Hadamard layer gives the same leading depth bound for MUB readout.
\end{proof}

\begin{lemma}[Gate count from depth]\label{lem:gate-count-from-depth}
Any depth-$D$ Clifford circuit on $n$ qubits using one- and two-qubit gates admits an equivalent circuit of depth at most $D$ with at most $n(3D+1)/4$ gates.
\end{lemma}

\begin{proof}
On each wire, combine consecutive one-qubit gates between successive two-qubit gates into a single Clifford gate without increasing the depth. Let $G_1$ and $G_2$ denote the resulting numbers of one- and two-qubit gates, respectively. Then
\begin{equation}
G_1\le n+2G_2,\qquad G_1+2G_2\le nD.
\end{equation}
Combining these inequalities gives $4(G_1+G_2)\le n(3D+1)$, proving the gate-count bound in \thref{thm:circuits}.
\end{proof}

\subsection{Proof of Corollary~\ref*{cor:restricted-clifford}: Restricted Clifford synthesis}
Fix a polynomial basis $(1,\theta,\ldots,\theta^{n-1})$ of $\bbF_d=\bbF_2[\theta]$ and let $\lambda:\bbF_d\to\bbF_2$ be the $\bbF_2$-linear functional that extracts the coefficient of $\theta^{n-1}$. Define the binary Hankel matrices
\begin{equation}\label{log:eq:restricted-gram}
(B_t)_{uv}=\lambda(t\theta^{u+v}),\qquad
B=B_1,\qquad 0\le u,v<n,\quad t\in\bbF_d.
\end{equation}

\begin{lemma}[Restricted Clifford factorization]\label{log:lem:restricted-factor}
The matrix $B$ defined in \eref{log:eq:restricted-gram} is invertible, and $B^{-1}$ is Hankel with zero entries for $u+v\ge n$. Let $J=H^{\otimes n}$ and $U=JV_{B^{-1}}J$. Every restricted Clifford unitary $C$ associated with the prescribed polynomial basis admits a decomposition
\begin{equation}\label{log:eq:restricted-unitary-factor}
C=P V_{B_{t_3}}U V_{B_{t_2}}U V_{B_{t_1}}U^\epsilon
\end{equation}
up to global phase, where $P$ is a Pauli operator, $t_1,t_2,t_3\in\bbF_d$, and $\epsilon\in\{0,1\}$.
\end{lemma}

\begin{proof}
Let $J_n$ be the permutation matrix that reverses the coefficient order. By the definition of $B$, we have
\begin{equation}
 (BJ_n)_{uv}=\lambda(\theta^{n-1+u-v}).
\end{equation}
This entry is zero for $u<v$ and one for $u=v$. Moreover, it depends only on $u-v$, so $BJ_n$ is unit lower triangular Toeplitz. Its inverse is also unit lower triangular Toeplitz. Consequently, $B$ is invertible and $B^{-1}=J_n(BJ_n)^{-1}$ is Hankel with zero entries for $u+v\ge n$.

Throughout this proof, we identify field elements with their binary coefficient vectors in the prescribed polynomial basis. Label the Pauli operator $X^x Z^{By}$ by $(x,y)\in\bbF_d^2$. Since $\lambda(w)=\Tr_{\bbF_d/\bbF_2}(\kappa w)$ for some nonzero $\kappa\in\bbF_d$, the same Pauli operator has field labels $(x,\kappa y)$ under the polynomial and trace-dual basis convention. The group of label actions is $\SL(2,\bbF_d)$~\cite{Zhu2015RestrictedClifford}, which is invariant under this change of coordinates.

By the definition of $B_t$, we have $B_tx=B(tx)$ for every $x\in\bbF_d$. Hence, by \eref{log:eq:polar}, $V_{B_t}$ adds $B(tx)$ to the binary $Z$ label. Since $J$ exchanges the binary $X$ and $Z$ labels, $U$ adds $B^{-1}(By)=y$ to the binary $X$ label. The corresponding actions on $(x,y)$ are
\begin{equation}\label{log:eq:restricted-shears}
 V_{B_t}\ \longmapsto
 \mathsf L(t)=\begin{pmatrix}1&0\\t&1\end{pmatrix},
 \qquad
 U\ \longmapsto
 \mathsf U=\begin{pmatrix}1&1\\0&1\end{pmatrix}.
\end{equation}

Let $F=\bigl(\begin{smallmatrix}\alpha&\beta\\\gamma&\delta\end{smallmatrix}\bigr)\in\SL(2,\bbF_d)$ be the label action of $C$ in these coordinates. For $\beta\ne0$, we have
\begin{equation}\label{log:eq:restricted-factor}
 F=
 \mathsf L\left(\frac{\delta+1+\beta}{\beta}\right)
 \mathsf U\,\mathsf L(\beta)\,\mathsf U
 \mathsf L\left(\frac{\alpha+1+\beta}{\beta}\right).
\end{equation}
The product has the prescribed entries $\alpha$, $\beta$, and $\delta$, and the determinant-one condition fixes $\gamma$. If $\beta=0$, we apply \eref{log:eq:restricted-factor} to $F\mathsf U$, whose upper-right entry is $\alpha\ne0$, and use $F=(F\mathsf U)\mathsf U$ since $\mathsf U^2=I$.

Replacing the shears by the corresponding Clifford unitaries in \eref{log:eq:restricted-shears}, we obtain a unitary $W$ with the same Pauli-label action as $C$. Consequently, $CW^\dagger$ is a Pauli operator up to global phase, which establishes \eref{log:eq:restricted-unitary-factor}.
\end{proof}

\begin{proof}[Proof of Corollary~\ref*{cor:restricted-clifford}]
By \lref{log:lem:restricted-factor}, every restricted Clifford unitary admits a decomposition into three Hankel phases $V_{B_t}$, $m=2+\epsilon$ triangular Hankel phases $V_{B^{-1}}$, and $2m$ transversal Hadamard layers, together with a Pauli correction. Conjugating the Pauli correction through the intervening Clifford gates, we absorb it into a transversal Hadamard layer without increasing the circuit depth. Using the Hankel-phase depth bound established in Sec.~\ref{log:sec:depth-proof}, we obtain a circuit of depth at most
\begin{equation}
 (3+m)D_{\rmH}(n)+2m
 \le 6D_{\rmH}(n)+6=\caO(\log n).
\end{equation}
Since each layer contains at most $n$ gates, the gate count is $\caO(n\log n)$.

For the lower bound, use the polynomial and trace-dual basis coordinates. The vertical line labels the computational basis. The line $y=\alpha x$ has binary labels $(x,A_\alpha x)$ with $A_\alpha$ defined in \eref{eq:main-hankel-mub}, and hence specifies a noncomputational MUB. Since $\SL(2,\bbF_d)$ acts transitively on the lines, a uniformly sampled restricted Clifford modulo global phases maps the computational basis to a uniformly sampled basis in this family. Inverting a circuit for $C$ gives a circuit of the same depth for measuring in the resulting basis. By \pref{prop:typical-mub-depth}, all but a fraction $2^{-\Omega(n)}$ of the noncomputational bases require measurement depth $\Omega(\log n)$. Since the computational basis occurs with probability $1/(d+1)$, all but a fraction $2^{-\Omega(n)}$ of the restricted Clifford group require circuit depth $\Omega(\log n)$.
\end{proof}

\section{Proof of Theorem~\ref*{thm:circuits}: Explicit circuit depth bounds}\label{app:mub-circuit}
\begin{figure}[tb]
\centering
\includegraphics[width=.50\textwidth]{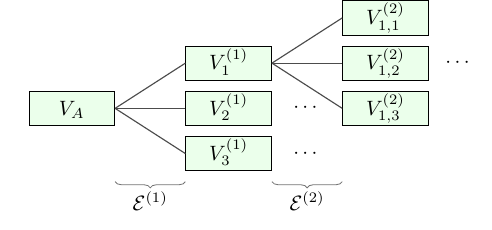}
\setlength{\abovecaptionskip}{1pt}
\caption{Recursive Hankel-phase synthesis. The reversible encodings $\caE^{(1)}$ and $\caE^{(2)}$ decompose Hankel phases into smaller ones at successive recursion levels. The phase $V_{i,j}^{(2)}$ is the $j$th smaller phase obtained from $V_i^{(1)}$. The schematic illustrates the finite-width ring recursion; phases on disjoint registers run in parallel within each branch.}
\label{fig:mub-architecture}
\end{figure}

To obtain the finite-width bounds in \fref{fig:mub-depth-comparison}, we combine the two-pass construction in Sec.~\ref{fin:sec:two-pass} with recursive synthesis of smaller phases (\fref{fig:mub-architecture}). We first establish direct bounds and small-register starting depths. The recursive bounds and the savings from classical outcome relabeling are evaluated in Sec.~\ref{fin:sec:algorithms}.

\subsection{Direct diagonal Clifford synthesis}\label{fin:sec:direct-proof}
Before readout, the finite constructions use CNOT, CZ, and local gates $X^bS^a$ ($b\in\bbF_2$, $a\in\bbZ_4$), on exactly $n$ qubits. They implement phases with tracked wire permutations. Any wire permutation can be implemented in at most six CNOT layers. Each cycle decomposes into two layers of disjoint SWAPs by reflecting its cyclic order twice, and each SWAP requires three CNOTs. Readout can absorb that permutation classically.

The bounds allow all normalized refinements of \eref{log:eq:polar}. If several encoders jointly determine the input, distribute an even linear correction among their outputs by extending the associated functional from the joint image to the full output space.

Let $f(n)$ and $u(n)$ bound the depth of arbitrary and triangular Hankel phases on $n$ qubits, including all normalized refinements; triangular means that $h_k=0$ for $k\ge n$. We take $f(0)=u(0)=0$. For the remainder phases we use the cyclic ring $C_m$ and the Fourier ring $R_m$~\cite{Schonhage1977}, defined by
\begin{equation}
 C_m=\bbF_2[z]/(z^m+1),\qquad
 R_m=\bbF_2[z]/(z^{2m}+z^m+1).
\end{equation}
These rings have dimensions $m$ and $2m$, respectively. Let $c(m)$ and $r(m)$ bound the depths of product phases in their respective power bases. Let $s(m)$ bound phases on $R_m$ in arbitrary independent binary bases of the coefficient pairs, as explained in Sec.~\ref{fin:sec:ring}. All these bounds allow a known tracked wire order. An exact phase circuit therefore costs at most $f(n)+6$ layers, or $T(n)$ by direct synthesis.

\paragraph{Direct bound.} A diagonal Clifford phase on $n$ wires has depth at most
\begin{equation}
 T(n)=\min\left\{n,\ceil{\frac n2}+2\ceil{\log_2(n-1)}\right\},\quad n\ge3,
 \qquad T(0)=0,\ T(1)=1,\ T(2)=2.
 \label{fin:eq:direct}
\end{equation}
\begin{proof}[Proof of the explicit depth bound $T(n)$ in \thref{thm:circuits}]
At $n=1,2$, direct local phases and at most one CZ layer give the stated bounds. For $n\ge3$, we obtain the depth bound $n$ by decomposing the complete graph into $n$ matching layers, leaving an idle slot for each local phase. For odd $n$, label vertices by $\bbZ_n$ and pair distinct labels with sum $2j$ in layer $j$, leaving vertex $j$ idle. For even $n$, use the same schedule on $n-1$ vertices, pair each idle vertex with the remaining vertex, and add one local layer. To obtain the second bound, repeatedly switch all edges incident on a vertex of degree greater than $(n-1)/2$ until no such vertex remains. Each step toggles the edges incident on a vertex (Seidel switching~\cite{vanLintSeidel1966,Jelinkova2011SeidelSwitching}) and decreases the edge count. The net effect is addition modulo two of the complete bipartite graph between vertices switched an odd number of times and all others. By Vizing's edge-coloring theorem~\cite{Vizing1964}, a simple graph of maximum degree $\Delta$ admits a decomposition into at most $\Delta+1$ matchings. Here $\Delta\le\floor{(n-1)/2}$, so $\ceil{n/2}$ layers suffice, with an idle slot at each vertex for its local phase. To implement the cut, put $k=\ceil{\log_2(n-1)}$. At most one side has more than $2^{k-1}$ vertices since $n\le2^k+1$. Split that side into two groups, and compute the parities of the at most three groups by disjoint depth-$(k-1)$ CNOT trees~\cite[Lemma~1]{Maslov2022DepthOptimization}. At most two sequential CZ gates between the opposite roots supply the cut phase. Uncompute the parities. This costs at most $2k$ layers. Thus \eref{fin:eq:direct} covers every refinement in every binary basis. Inverting the phase and adding transversal Hadamards gives the readout bound $T(n)+1$.
\end{proof}

\subsection{Verified starting circuits for small registers}\label{fin:sec:seeds}
To obtain tighter base cases, we enumerate the polar forms for Hankel phases on $6$ to $11$ qubits and three families of product phases on $12$ qubits. For each form, we find and verify a circuit meeting the stated depth bound.

For each positive integer $g$, define two additional ring bases for product phases modulo $P_{19}(z^g)$ and $P_{25}(z^g)$, where $P_j(Y)$ is the binary polynomial whose coefficient of $Y^i$ is the $i$th bit of the nonnegative integer $j$. Use the basis $z^iP_j(z^g)$, $0\le i<g$, with indices $j$ drawn from the respective lists $(9,14,6,3)$ and $(12,10,1,9)$. Each list forms a basis of the corresponding degree-four quotient in $Y$ (verified by binary elimination). Let $w(g)$ bound the larger of the depths for these two product-phase families, including all normalized refinements. Direct synthesis gives $w(g)\le T(4g)$.

\begin{lemma}[Verified small circuits]\label{fin:lem:seeds}
The depth bounds $f(n)$ for Hankel phases and $r(6),w(3)$ for ring product phases can be chosen as follows, with all normalized refinements included:
\begin{equation}
\begin{array}{c|rrrrrr}
n&6&7&8&9&10&11\\\hline
f(n)&5&6&6&7&7&7
\end{array}
\qquad r(6)\le7,\quad w(3)\le7.
\label{fin:eq:seed-bounds}
\end{equation}
\end{lemma}
\begin{proof}
\emph{Enumerating the forms.} A Hankel polar matrix is specified by its $2n-1$ binary moments. Reversing the qubit order reverses the moment string, so we test the moment strings up to reversal. There are $2^{2n-2}+2^{n-1}$ such representatives, by counting the $2^n$ strings fixed by reversal. Let $b_i$ denote the $i$th basis element in the ordinary basis of $R_6$ or in one of the two quartic bases at $g=3$. In each basis we reduce all products $b_ib_j$ modulo the defining polynomial. The $2^{12}$ binary functionals $\lambda$ give polar matrices with entries $\lambda(b_ib_j)$.

\emph{Circuit search.} For each polar matrix, we allow local phases, CZ gates, and up to two CNOT matchings with their inverses. A bounded backtracking search tests both CNOT orientations for the inner matching. If needed, we choose an outer matching heuristically. We place CZ gates on idle wires in the CNOT layers and schedule the rest by edge coloring, then verify the polar form and depth.

\emph{Local phase corrections.} On wires with free slots, local phase corrections can be implemented directly using powers of $S$. To correct signs on the remaining wires, we insert $X$ gates at successive free slots of other wires. Each intervening CZ induces a $Z$ correction on its neighboring wire, since $(-1)^{(1-x)y}=(-1)^y(-1)^{xy}$. The resulting sign vectors add modulo two, up to a global phase. We verify by binary elimination that they span all required corrections on wires without free slots. Local $X$ and $S$ gates can be combined into a single Clifford gate, and the outer CNOT circuits preserve the completeness of the corrections by invertible changes of coordinates.

For every enumerated form, we found a circuit that achieves the stated depth and accommodates all local $Z$ corrections.
\end{proof}

\subsection{Two-pass phase synthesis by polynomial remainders}\label{fin:sec:two-pass}
\begin{figure}[htb]
\centering
\includegraphics[width=.50\textwidth]{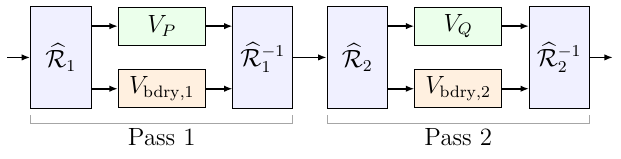}
\setlength{\abovecaptionskip}{5pt}
\caption{Two-pass Hankel phase synthesis with moduli $P$ and $Q$. The first encoder $\widehat{\caR}_1$ reverses the coefficient order before computing the remainder. The second encoder $\widehat{\caR}_2$ may include the translation $z\mapsto z+1$ to ensure coprimality. In each pass, the remainder phase ($V_P$ or $V_Q$) and the boundary phase act on disjoint registers.}
\label{fig:remainder-two-pass}
\end{figure}

In Appendix~\ref{em:fourier-encoding}, three remainders determine the full product $f_xf_y$. For finite widths, we choose two moduli so that linear functionals of the remainders reproduce the central antidiagonals of $A$. The remaining low- and high-index moments define triangular Hankel phases on the first and last groups of qubits, respectively. Each of these boundary phases runs in parallel with one remainder phase (\fref{fig:remainder-two-pass}).

To accommodate coefficient reversal in the first pass, we use a reciprocal polynomial $P$, which satisfies $z^kP(z^{-1})=P(z)$ for $k=\deg P$. For a monic modulus of degree $s\le n$, a remainder encoder maps the coefficients of an input polynomial $p$ of degree below $n$ to its (possibly unit-scaled) remainder on $s$ wires and retains the highest $n-s$ coefficients on the other wires. Let $U_E$ be the remainder encoder and $V$ the product of the phases on the encoded blocks. We denote the depth upper bounds for the complete pass $U_E^\dagger VU_E$ and the forward-only pass $VU_E$ by $D_{\mathrm{full}}$ and $D_{\mathrm{fwd}}$, respectively. These bounds count the remainder encoding and the block phases. We account separately for polynomial translation and track coefficient reversal as a wire permutation.

\begin{lemma}[Two-remainder decomposition]\label{fin:lem:two}
Let $P,Q$ be monic binary polynomials of degrees $s,s'\in(n/2,n]$ with constant coefficient one and $\deg\gcd(P,Q)\le1$. Suppose $P$ is reciprocal. For any binary Hankel matrix $A\in\bbF_2^{n\times n}$, there exist binary linear functionals $\lambda_P,\lambda_Q$ on the respective quotient rings such that
\begin{equation}\label{fin:eq:two-forms}
 x^{\sfT}Ay=\lambda_P([f_xf_y]_P)+\lambda_Q([f_xf_y]_Q)
 +B_{\mathrm{low}}(x,y)+B_{\mathrm{high}}(x,y),
\end{equation}
where $[g]_P$ denotes reduction modulo $P$. The two boundary forms are triangular Hankel on the first $n-s$ and last $n-s'$ qubits, respectively, with the latter taken in reverse order.

Given the corresponding remainder encoders, any normalized refinement of this form can be implemented in two passes, each applying a remainder phase and a boundary phase in parallel.
\end{lemma}

\begin{proof}
The joint remainder map modulo $P$ and $Q$ is injective on the quotient by $\lcm(P,Q)$. Since $\deg\lcm(P,Q)\ge s+s'-1$ and $z$ is invertible in this quotient, any $s+s'-1$ consecutive monomials are linearly independent. We can therefore choose $\lambda_P,\lambda_Q$ to reproduce the Hankel moments $h_k$ for $n-s\le k\le n+s'-2$.

The remaining low-index moments involve only the first $n-s$ qubits, while the high-index moments involve only the last $n-s'$ qubits. They give the two triangular Hankel forms in \eref{fin:eq:two-forms}.

In the first pass, we reverse the input coefficients so that the encoder for $P$ retains the low-index block. Since $P$ is reciprocal, reversal induces the substitution $z\mapsto z^{-1}$ and multiplication by a unit, both of which can be absorbed into the remainder functional. The second pass directly retains the high-index block.

If $Q(z)=Q_0(z+1)$, we may instead translate the input by $z\mapsto z+1$ and use the encoder for $Q_0$. Translation preserves the triangular structure of the high-index correction because $(z+1)^k$ contains only monomials of degree at most $k$.

In each pass, the remainder and boundary phases act on disjoint registers. Finally, since $\deg\lcm(P,Q)\ge n$, the two remainders jointly determine the input, so any even linear correction can be absorbed into the remainder phases.
\end{proof}

The next lemma gives simple remainder encoders for $C_m$ and $R_m$. Sections~\ref{fin:sec:ring} and~\ref{fin:sec:fft} reduce the ring phases to smaller phases using CRT factorizations and Fourier transforms.

\begin{lemma}[Simple remainder passes]\label{fin:lem:simple-passes}
The defining moduli of $C_m$ and $R_m$ are reciprocal. For either modulus of degree in $(n/2,n]$, the forward-only and complete depth bounds are
\begin{equation}\label{fin:eq:fold}
\begin{aligned}[b]
 D_{\mathrm{fwd}}(n,C_m)&=\bfone_{m<n}+\max\{c(m),u(n-m)\},&
 D_{\mathrm{full}}(n,C_m)&=D_{\mathrm{fwd}}(n,C_m)+\bfone_{m<n},\\
 D_{\mathrm{fwd}}(n,R_m)&=2\bfone_{2m<n}+\max\{r(m),u(n-2m)\},&
 D_{\mathrm{full}}(n,R_m)&=D_{\mathrm{fwd}}(n,R_m)+2\bfone_{2m<n},
\end{aligned}
\end{equation}
where each indicator equals one if the stated inequality holds and zero otherwise. The bounds also hold with $f$ in place of $u$.

In the following gcd conditions, the ring names denote their defining moduli. Write $\nu_3(m)$ for the exponent of three in $m$. The moduli of $C_a$ and $R_b$ are coprime if $\nu_3(a)\le\nu_3(b)$, and those of $R_a$ and $R_b$ are coprime if $\nu_3(a)\ne\nu_3(b)$. The gcd of the moduli of $C_a$ and $C_b$ is $z^{\gcd(a,b)}+1$.
\end{lemma}

\begin{proof}
For $P=z^m+1$ of degree $m>n/2$, compute the remainder by adding each coefficient at $m+j$ to the coefficient at $j$ in one CNOT layer. For $P=z^{2m}+z^m+1$ of degree $2m>n/2$, a high coefficient at $2m+j$ adds into $j$ and $m+j$, and a coefficient at $3m+j$ adds into $j$. Here $0\le j<m$ in all three additions. Use the two matchings $2m+j\to j$, and then $2m+j\to m+j$ and $3m+j\to j$, omitting absent controls. The high coefficients remain in place. The encoder overhead vanishes at degree $n$. With the ring and boundary phases in parallel, these encoders give \eref{fin:eq:fold}.

Each root of $C_a$ has order dividing $a$. For each root $\alpha$ of $R_b$, the element $\alpha^b$ has order three, so the order of $\alpha$ contains exactly $\nu_3(b)+1$ factors of three. Thus the moduli of $C_a$ and $R_b$ are coprime if $\nu_3(a)\le\nu_3(b)$, and those of $R_a$ and $R_b$ are coprime if $\nu_3(a)\ne\nu_3(b)$. In addition, $C_a,C_b$ have polynomial gcd $z^{\gcd(a,b)}+1$, so their polynomial gcd is $z+1$ when $\gcd(a,b)=1$, as required by \lref{fin:lem:two}.
\end{proof}

\subsection{Recursive synthesis by block decomposition}
We derive recursive depth bounds by partitioning Hankel matrices into smaller blocks and implementing several block phases in parallel. These bounds also apply to the smaller phases arising in the two-remainder decomposition.

For two or three equal blocks, we obtain
\begin{equation}
 f(2m)\le2f(m),\qquad f(3m)\le2f(m)+6.
 \label{fin:eq:block}
\end{equation}
The equal-block bounds in \eref{fin:eq:block} also hold with $f$ replaced by any of $c,r,w$.
For the three-block bound, any Hankel phase on $3m$ qubits admits the factorization
\begin{equation}\label{fin:eq:three-block-factor}
 V=U_E^\dagger V_2 U_E V_1,\qquad
 E:(A,B,C)\longmapsto(A+B,B+C,A+B+C),
\end{equation}
where $U_E$ implements $E$ in logical wire order. Each $V_i$ consists of three $m$-qubit Hankel phases run in parallel with depth at most $f(m)$. The encoder $U_E$ consists of three successive CNOT layers $A\to B$, $B\to C$, and $C\to A$, up to a tracked wire permutation. Its inverse uses the same layers in reverse order.

For two blocks of lengths $m$ and $b$ with $1\le b\le m$, we also have
\begin{equation}\label{fin:eq:unequal-block}
 f(m+b)\le\max\{f(m),f(b)\}+f(m)+2.
\end{equation}

\begin{proof}[Derivation of the recursive depth bounds]
\emph{Two-block decomposition.} The phases associated with the two diagonal blocks can be implemented in parallel. The cross phase $(-1)^{x^{\sfT}By}$ for their Hankel block $B$ is obtained from the polar refinement circuit for $B$: replay each CNOT on both copies, replace a local $X^bS^a$ by a CZ on corresponding bits if $a$ is odd (and otherwise omit it), and replace each CZ by two cross CZs. Even powers of $S$ can be omitted. The replay computes the linear part of each affine wire value; constants contribute only global phases and even linear terms, with zero polar form. Thus the replacements yield exactly the cross phase, with the same depth and wire permutations.

For \eref{fin:eq:unequal-block}, run the initial phases in parallel, add the short block into the first $b$ coordinates of the long block, apply an $m$-wire phase supplying the cross terms, and reverse the addition. The Hankel cross block can be extended to an $m\times m$ Hankel matrix by choosing arbitrary values for the moments not specified by the short block. Correct the induced diagonal terms in the first phases.

\emph{Three-block decomposition.} We first apply parallel phases to the original blocks $A,B,C$ and then to the sums $A+B,B+C,A+B+C$. If $B_{AB},B_{AC},B_{BC}$ are the three Hankel cross blocks, use phases of polar matrices $B_{AB}+B_{AC}$, $B_{BC}+B_{AC}$, and $B_{AC}$ on these three sums, respectively. This supplies exactly the three cross terms. Correct the diagonal terms in the first phase batch and apply $U_E^\dagger$ to restore the original coordinates.

\emph{Extension to quotient rings.} For polynomials modulo $P(z^j)$ with $j=2,3$, we group the coefficients by their indices modulo $j$. The factor $z^{i+i'}$ on each product of two blocks and polynomial carries are absorbed into the child functional. Grouping the index $i$ modulo $j$ in the quartic bases preserves their basis-polynomial lists. Thus the equal-block decompositions yield \eref{fin:eq:block} for $c,r,w$. Since the ordinary basis is a special case of the allowed pair bases, we can take $r(m)\le s(m)$. Converting arbitrary pair bases to the ordinary basis and back costs at most two layers, giving $s(m)\le r(m)+2$. Applying the two-block decomposition to $R_{2m}$ then gives $s(2m)\le2r(m)+2$. Together with direct synthesis, we obtain
\begin{equation}
r(m)\le s(m)\le\min\{T(2m),r(m)+2\},\qquad s(2m)\le2s(m)+2.
\label{fin:eq:color-bounds}
\end{equation}
\end{proof}

The boundary phases in \lref{fin:lem:two} have additional triangular structure, which allows us to improve the preceding block decompositions.
\begin{lemma}[Triangular Hankel phase synthesis]\label{fin:lem:triangular-splits}
For $k\ge1$ and $0\le b\le k$,
\begin{equation}
 u(3k+b)\le6+2\max\{f(k),u(b)\}.
 \label{fin:eq:tri}
\end{equation}
For $k\ge1$ and $0\le b\le3k$, we also have
\begin{equation}
 u(9k+b)\le12+4\max\{f(k),f(b\bmod k)\}.
 \label{fin:eq:tri9}
\end{equation}
\end{lemma}

\begin{proof}
\emph{Three-block decomposition with a boundary block.}
For \eref{fin:eq:tri}, partition the input into three $k$-bit blocks $A,B,C$ and a $b$-bit block $D$. We extend the three-block construction in \eref{fin:eq:three-block-factor} by adding the first $b$ bits of $A$ to $D$. This addition fits in the second CNOT layer, where $A$ is idle and unchanged.

Define $H_j(z^i)=h_{jk+i}$, with $h_t=0$ for $t\ge3k+b$. In the second phase layer, apply the functionals $H_1+H_2, H_2+H_3, H_2, H_3$ to $A+B$, $B+C$, $A+B+C$, and $D+\Pi_b A$, respectively, where $\Pi_b$ selects the first $b$ bits. This produces the required cross terms on $AB,AC,BC,AD$, while all other cross terms vanish. The first phase layer corrects the individual-block terms. Since the phases on $D$ are triangular, the two phase layers together with the encoder and its inverse give \eref{fin:eq:tri}.

\emph{Nested three-block decomposition.}
To obtain \eref{fin:eq:tri9}, we apply the three-block decomposition twice and combine the encoders at successive levels to reduce the depth. Partition the input into three blocks of $3k$ bits and a boundary block of $b$ bits. Split each long block into three $k$-bit words. Using \eref{fin:eq:three-block-factor}, we implement the first phase on each long block in depth $2f(k)+3$, leaving the words encoded as
\begin{equation}
(u_1,u_2,u_3)=(x_1+x_2,x_2+x_3,x_1+x_2+x_3).
\end{equation}
The second phase is implemented in reverse order after the outer encoding, restoring the original word coordinates.

For the boundary block, group bits by their indices modulo $k$. Encode groups of one, two, or three bits as $(a)$, $(a,a+b')$, or $(a+b',b'+c,a+b'+c)$, respectively. The corresponding additions from the first long block are $u_2+u_3$, $(u_2+u_3,u_1)$, or $(u_1,u_2,u_3)$.

These additions fit within the three outer CNOT layers. Indeed, the two gate orders $(C\to B,B\to A,A\to C)$ and $(A\to B,B\to C,C\to A)$ implement the same map up to a permutation. For each target receiving $u_2+u_3$, choose the first order for the triplet containing $u_2$ and the second for that containing $u_3$, leaving the respective controls available in layers one and two. All other targets require only one addition.

Let $j=b\bmod k$. The boundary phase and encoding require at most $2\max\{f(k),f(j)\}+3$ layers. For $b\le k$, apply the phase directly. For $k<b<2k$, implement the cross term using the sum of the short word and the corresponding prefix of the first word. For $b=2k+j<3k$, let $G_i$ denote the moment functionals shifted by $ik$. On words $A',B',C'$ of lengths $k,k,j$, apply $G_1+G_2$ to $A'+B'$ and $G_2$ to the first $j$ bits of both $B'+C'$ and $A'+B'+C'$. This gives cross terms $G_1,G_2,0$ on $A'B',A'C',B'C'$, respectively. The initial phases correct the diagonal terms. For $b=3k$, use the full three-block decomposition.

Combining the two phase stages with the outer encoder and its inverse gives $2\bigl(2\max\{f(k),f(j)\}+3\bigr)+6$, which proves \eref{fin:eq:tri9}.
\end{proof}

\subsection{CRT decomposition of ring phases}\label{fin:sec:ring}
We use the Chinese remainder theorem to decompose product phases over $C_m$ and $R_m$ into smaller phases that can be implemented in parallel.

In $R_m$, the element $\omega=z^m$ satisfies $\omega^2+\omega+1=0$ and generates a copy of $\bbF_4$. We represent each pair of binary coefficients $(x,y)$ in a basis labeled by $c\in\{0,1,2\}$, so that it encodes $\omega^{-c}(x+y\omega)$. We call $c$ the color of the pair and take color arithmetic modulo three. Up to exchanging the two coordinates, these three colors cover all binary bases of $\bbF_4$. Changing the color requires at most one CNOT up to wire relabeling. Multiplication by a power of $z$ permutes the coefficient pairs and changes their colors.

\paragraph{Small CRT decompositions.}
The factorization
$z^{3m}+1=(z^m+1)(z^{2m}+z^m+1)$
gives the ring isomorphism $C_{3m}\cong C_m\times R_m$. The corresponding CRT map on three $m$-bit blocks,
\begin{equation}
(A,B,C)\mapsto(A+B+C,A+C,B+C),
\end{equation}
requires three CNOT layers, $A\to C$, $C\to B$, and $B\to A$, up to a wire permutation. Applying the two smaller phases in parallel and reversing the encoding gives
\begin{equation}
 c(3m)\le6+\max\{c(m),r(m)\}.
 \label{fin:eq:cyc}
\end{equation}

Similarly, setting $Y=z^g$, we use the factorizations
\begin{equation}
Y^7+1=(Y+1)(Y^3+Y+1)(Y^3+Y^2+1),
\quad
Y^{10}+Y^5+1=(Y^2+Y+1)(Y^4+Y+1)(Y^4+Y^3+1).
\end{equation}
The factors of each polynomial are pairwise coprime. The CRT encoders act independently on coefficients with the same index modulo $g$ and have depths five and six, respectively (\tref{fin:tab:smallcrt}). Fixed invertible scalings of the remainders can be absorbed into the phase functionals. Since the cubic and quartic factors yield Hankel phases in the ordinary power bases, we obtain
\begin{equation}
 c(7g)\le10+\max\{c(g),f(3g)\},\qquad
 r(5g)\le12+\max\{r(g),f(4g)\}.
 \label{fin:eq:smallcrt}
\end{equation}

For $R_{5g}$, a different choice of bases reduces the encoding depth from six to five (\tref{fin:tab:smallcrt}). We use the ordinary basis of $R_g$ scaled by $1+Y$ and the two quartic bases defining $w(g)$ in Sec.~\ref{fin:sec:seeds}. This gives the alternative bound
\begin{equation}
r(5g)\le10+\max\{r(g),w(g)\}.
\label{fin:eq:five-crt}
\end{equation}

The factor and multiplier indices use the polynomial representation defined in Sec.~\ref{fin:sec:seeds}. We verified each circuit on all binary unit vectors, which suffices by linearity.
\begin{table}[t]
\centering
\caption{CNOT circuits for the CRT decompositions of $C_{7g}$ and $R_{5g}$. Each pair $ij$ denotes CNOT $i\to j$. The last column uses the alternative bases described in the text. The output order specifies the physical locations of the logical output bits.}
\label{fin:tab:smallcrt}
\renewcommand{\arraystretch}{1.1}
\begin{tabular*}{.85\textwidth}{@{}l@{\extracolsep{\fill}}ccc@{}}
\toprule
Ring & $C_{7g}$ & $R_{5g}$ & $R_{5g}$ \\
Depth & 5 & 6 & 5 \\
\midrule
Factor indices & 3,11,13 & 7,19,25 & 7,19,25 \\
Unit multipliers & 1,1,1 & 3,14,7 & -- \\
\midrule
Layer 1 & 53 46 & 02 13 96 85 47 & 03 17 26 49 85 \\
Layer 2 & 21 65 40 & 24 61 37 08 59 & 41 72 35 69 \\
Layer 3 & 52 30 14 & 12 60 53 79 & 87 34 25 90 \\
Layer 4 & 45 23 06 & 38 70 45 91 & 97 56 48 32 10 \\
Layer 5 & 35 21 64 & 23 86 74 01 & 08 29 54 63 71 \\
Layer 6 & -- & 58 39 & -- \\
\midrule
Output order & 4652013 & 0381245697 & 4902671358 \\
\bottomrule
\end{tabular*}
\end{table}

To reduce the circuit depth, we start each block phase as soon as the encoder finishes acting on that block.

\begin{lemma}[Scheduling block phases]\label{fin:lem:release}
Let $t_i$ be the last encoder layer acting on output block $i$, with $t_i=0$ if the block is untouched. Suppose the phase on each block $i$ has depth at most $D_i$. For disjoint blocks, the complete and forward-only passes admit the depth bounds
\begin{equation}
 D_{\mathrm{full}}=\max_i\{2t_i+D_i\},\qquad
 D_{\mathrm{fwd}}=\max_i\{t_i+D_i\}.
\label{fin:eq:release}
\end{equation}
\end{lemma}
\begin{proof}
Each block phase can start at layer $t_i+1$. For a complete pass, schedule the inverse encoder backward from layer $D_{\mathrm{full}}$, leaving layers $t_i+1$ through $D_{\mathrm{full}}-t_i$ available for the phase on block $i$. Omitting the inverse encoder gives the forward-only bound.
\end{proof}

For cyclic moduli of degree $m=3g$ or $7g$, we combine remainder encoding with CRT decomposition while retaining the highest $b=n-m$ input coefficients. The circuits in \tref{fin:tab:folded} act independently on each residue class modulo $g$, with gates controlled by absent inputs omitted. We verify the resulting linear maps on binary unit vectors for every allowed block size. Applying \lref{fin:lem:release} gives the corresponding depth bounds.

\begin{table}[ht]
\centering
\caption{CRT encoders for cyclic moduli of degree $m$, retaining $b=n-m$ input coefficients. The last entry in each tuple corresponds to the retained block. The factor indices are $3,7$ for $m=3g$ and $3,11,13$ for $m=7g$. Gate notation follows \tref{fin:tab:smallcrt}, with $a$ denoting wire 10.}
\label{fin:tab:folded}

\normalsize
\renewcommand{\arraystretch}{1.16}
\begin{tabular*}{.92\textwidth}{@{}l@{\extracolsep{\fill}}ccc@{}}
\toprule
Degree $m$&$3g$&$3g$&$7g$\\
Boundary width&$b\le g$&$b\le2g$&$b\le4g$\\
\midrule
Phase depths $D_i$&$c(g),r(g),u(b)$&$c(g),r(g),u(b)$&$c(g),f(3g),f(3g),u(b)$\\
Last encoder layers $t_i$&3, 3, 1&4, 3, 4&5, 5, 5, 2\\
\midrule
Layer 1&12 30&21&53 46 81 92 70\\
Layer 2&20&02 41&21 a3 65 40\\
Layer 3&01&10 32&52 30 14\\
Layer 4&--&30&45 23 06\\
Layer 5&--&--&35 21 64\\
\midrule
Output order&0123&02134&4652013789a\\
\bottomrule
\end{tabular*}
\end{table}

\subsection{Fourier evaluation circuits for smaller ring phases}\label{fin:sec:fft}
Fourier evaluation provides another way to reduce product phases over $R_m$ to phases over smaller rings. We first construct efficient Fourier circuits of power-of-three lengths and then use them to derive recursive depth bounds.

\begin{lemma}[Ternary Fourier encoders]\label{fin:lem:ternary-fft}
The three-point Fourier transform
$Y_v=\sum_{j=0}^2\omega^{vj}X_j$, $0\le v<3$,
requires at most four CNOT layers for arbitrary prescribed input and output colors. Three layers suffice if the input colors have nonzero sum modulo three and the output colors can be chosen freely. More generally, for $q=3^h\mid3m$, the length-$q$ Fourier transform over $R_m$ with root $z^{3m/q}$ can be implemented for arbitrary input pair bases and suitably chosen output pair bases. Both the transform and its inverse have depth at most
\begin{equation}
 D_{\mathrm{FFT}}(h)=3h+\ceil{h/2}
 \label{fin:eq:fft}
\end{equation}
up to known wire permutations.
\end{lemma}

\begin{proof}
We verified the five circuits in \tref{fin:tab:butterfly} on all six binary unit vectors. If the input colors have nonzero sum, exactly two coincide. Permuting the inputs and shifting all colors by the same amount reduces the input colors to $001$ or $002$, covered by the first two circuits. Any resulting output permutation or scaling can be absorbed into the choice of output bases. One additional CNOT layer suffices to obtain arbitrary output colors. Reversing the circuits gives the same bound when the output colors have nonzero sum.

If both color sums vanish, write the input and output colors as $a+bj$ and $c+ev$, respectively, modulo three. The Fourier matrix in these coordinates has entries
\begin{equation}
\omega^{vj+c+ev-a-bj}=\omega^{(v-b)(j+e)+c-a+be}.
\end{equation}
Thus, up to input and output permutations, it suffices to consider input colors $000$ and three identical output colors, as in the last three rows of \tref{fin:tab:butterfly}. Replacing $v$ by $-v$ gives the inverse transform.
\begin{table}[ht]
\centering
\caption{Three-word Fourier circuits. Input and output colors are listed in order; each numbered column is one CNOT layer. Wires are numbered 0--5; output order gives physical locations of the logical output bits.}
\label{fin:tab:butterfly}

\normalsize
\renewcommand{\arraystretch}{1.16}
\begin{tabular*}{.88\textwidth}{@{}c@{\extracolsep{\fill}}cccccc@{}}
\toprule
&&\multicolumn{4}{c}{Layer}&\\
\cmidrule(lr){3-6}
Input&Output&1&2&3&4&Output order\\
\midrule
001&101&30 14 52&05 21 43&32 10 54&--&305214\\
002&220&05 21 43&30 14 52&01 23 45&--&125034\\
000&000&24 35&40 13 52&02 51 43&24 35&012345\\
000&111&02 31&40 15 23&53 24 01&54 12 30&542301\\
000&222&40 15&02 31 54&53 24 10&23 41 05&324501\\
\bottomrule
\end{tabular*}
\end{table}

For $q=3^h\mid3m$, let $\omega_q=z^{3m/q}$. For $1\le j<q$, some power of $\omega_q^j$ equals $\omega$ or $\omega^2$. Hence $\omega_q^j-1$ divides a unit and is itself invertible. The Fourier transform over $R_m$ is therefore invertible and admits the standard radix-three Cooley--Tukey decomposition~\cite{CooleyTukey1965}.

We group the $h$ stages into consecutive pairs. In the first stage of each pair, we choose the output colors so that every input triple of the next stage has nonzero color sum after the required scalings and permutations. These choices are independent because the triples are disjoint. The two stages thus require four and three CNOT layers, respectively. Any remaining stage requires four layers, giving a total depth of
\begin{equation}
7\floor{h/2}+4(h\bmod2)=3h+\ceil{h/2}.
\end{equation}
Reversing the circuit implements the inverse transform with the same depth.
\end{proof}

\paragraph{Decomposition using two Fourier evaluation sets.}
Write $m=qu$ with $q=3^h$ and $q\mid3u$. Grouping coefficients by their indices modulo $q$ gives the ring isomorphism
\begin{equation}
R_m\cong R_u[y]/(y^q-z).
\end{equation}
To multiply two polynomials of degree below $q$ in this quotient, we first recover their ordinary product over $R_u$ and then reduce it modulo $y^q-z$.

For $q\mid u$, we evaluate the polynomials at two sets of points,
\begin{equation}
\omega_q^j,\qquad z\omega_q^j,\qquad
0\le j<q,\quad \omega_q=z^{3u/q}.
\end{equation}
These evaluations determine the product modulo $y^q-1$ and $y^q-z^q$, respectively. The two moduli are coprime because $1-z^q$ divides the unit $1-z^u$. Since their combined degree is $2q$, the CRT recovers the ordinary product. The subsequent reduction modulo $y^q-z$ can be absorbed into the phase functionals.

For each evaluation set, we use the encoder in \lref{fin:lem:ternary-fft}, apply the smaller phases in parallel, and reverse the encoding. The additional scalings by $z^i$ in the second set require only permutations and changes of the coefficient-pair bases. Processing the two sets sequentially gives
\begin{equation}
 s(m)\le2s(m/3^h)+4D_{\mathrm{FFT}}(h),\quad 1\le h\le\floor{\nu_3(m)/2}.
 \label{fin:eq:even}
\end{equation}
When $\nu_3(m)=2h-1\ge3$, we have $q\mid3u$ but $q\nmid u$. To obtain two coprime moduli in this case, we replace the second evaluation set by $\{\gamma\omega_q^j\}_{j=0}^{q-1}$, where $\gamma$ is an element of order seven in a subfield of $R_u$.

Specifically, $\zeta=z^{u/3}$ generates a copy of $\bbF_{64}$, since its minimal polynomial $t^6+t^3+1$ is irreducible. We choose $\gamma=\zeta^4+\zeta^2+\zeta$, which has order seven. Since $q$ is a power of three, $1-\gamma^q$ is a nonzero field element and hence invertible.

Multiplication by powers of $\gamma$ requires at most four CNOT layers (\tref{fin:tab:gamma}), applied in parallel to groups of six coefficients spaced $u/3$ apart. Converting the input pair bases requires at most one additional layer. Including the inverse operations adds at most ten layers, giving
\begin{equation}
 s(m)\le2s(m/3^h)+4D_{\mathrm{FFT}}(h)+10,\quad \nu_3(m)=2h-1\ge3.
 \label{fin:eq:odd}
\end{equation}
In both constructions, the invertible evaluation maps allow all local $Z$ corrections to be absorbed into the smaller phases.

\begin{table}[ht]
\centering
\caption{Four-layer CNOT circuits for multiplication by $\gamma^j$ in the polynomial basis of $\bbF_{64}$. The circuits for $j=4,5,6$ follow by reversing those for $j=3,2,1$, respectively, up to wire permutations.}
\label{fin:tab:gamma}
\renewcommand{\arraystretch}{1.1}
\begin{tabular*}{.8\textwidth}{@{}c@{\extracolsep{\fill}}ccccc@{}}
\toprule
$j$ & Layer 1 & Layer 2 & Layer 3 & Layer 4 & Output order\\
\midrule
1&05 21&10 24 53&40 31 52&05 21&430521\\
2&10 25 43&30 12 45&51 24&35 04&153240\\
3&03 15 42&02 53&21 30&15 04&231450\\
\bottomrule
\end{tabular*}
\end{table}

\paragraph{Three-point Fourier evaluation.}
For $R_{3m}$, we can improve the depth bound by combining three Fourier evaluations with two direct multiplications. Using $R_{3m}\cong R_m[y]/(y^3-z)$, write each input as $a+by+cy^2$. Let $w_0,\ldots,w_4$ denote the coefficients of the unreduced product. Evaluating at $1,\omega,\omega^2$ and applying the inverse Fourier transform to the pointwise products gives
\begin{equation}
(w_0+w_3,\ w_1+w_4,\ w_2).
\end{equation}
The remaining information is supplied by $w_0$ and $w_4$, obtained directly from the first and last words.

We apply the two corresponding phases in parallel while adjusting the basis of the middle word so that each input color triple has nonzero sum. By \lref{fin:lem:ternary-fft}, the Fourier transform and its inverse each require three layers. The three phases in the Fourier basis run in parallel, and restoring the original basis of the middle word takes one additional layer. Since the Fourier transform is invertible, all local sign corrections can be absorbed into these phases. Hence
\begin{equation}
 s(3m)\le 2s(m)+7 .
 \label{fin:eq:five}
\end{equation}

\paragraph{Seven-point Fourier evaluation.}
For $7\nmid m$, grouping coefficients by their indices modulo seven gives
\begin{equation}
R_{7m}\cong R_m[y]/(y^7-z).
\end{equation}
We evaluate at the seven roots $z^c\gamma^j$, $0\le j<7$, where $7c\equiv1\pmod{3m}$ and $\gamma=\zeta^4+\zeta^2+\zeta$ has order seven. The differences between distinct roots are units, so the evaluation map is invertible over the ring containing $\gamma$.

If $3\mid m$, we take $\zeta=z^{m/3}$ in $R_m$, and all seven evaluations belong to $R_m$. Otherwise, we adjoin $\zeta$ satisfying $\zeta^3=\omega$. The resulting ring is isomorphic to $R_{3m}$ under $z\mapsto v^3$ and $\zeta\mapsto v^m$, where $v$ is the variable of $R_{3m}$. Indeed, the exponents $3i+mj$ for $0\le i<m$ and $0\le j<3$ are distinct modulo $3m$.

In the latter case, the automorphism fixing $R_m$ and sending $\zeta$ to $\zeta^4$ maps $\gamma$ to $\gamma^4$ and hence the evaluation index $j$ to $4j\bmod7$. The seven indices therefore split into three orbits,
\begin{equation}
\{0\},\qquad \{1,2,4\},\qquad \{-1,-2,-4\}.
\end{equation}
Thus the evaluations at $j=0,1,-1$ determine all seven values. Comparing binary dimensions gives the ring decompositions
\begin{equation}
R_{7m}\cong
\begin{cases}
R_m^7,&3\mid m,\\
R_m\times R_{3m}^2,&3\nmid m.
\end{cases}
\end{equation}

For input coefficients $d_i$, put $b_i=z^{ci}d_i$. These scalings require only permutations and changes of the coefficient-pair bases.

To compute the seven Fourier outputs
$B_j=\sum_{i=0}^6\gamma^{ij}b_i$, we group the six nonzero indices into two triples, as in Rader's Fourier transform~\cite{Rader1968}. Let $F_3$ denote the three-point Fourier transform with root $\omega^2$. We first compute $X=F_3(b_1,b_2,b_4)$ and $Y=F_3(b_3,b_6,b_5)$ in parallel. Direct calculation in $\bbF_{64}$ gives
\begin{equation}\begin{aligned}[b]
 (B_0,A_+,A_-)&=(b_0+X_0+Y_0,b_0+Y_0,b_0+X_0),\\
 (U_+,U_-)&=(\omega^2(X_1+Y_1),\omega X_1+Y_1),\\
 (V_+,V_-)&=(X_2+Y_2,\omega X_2+\omega^2Y_2),\\
 (B_{\pm1},B_{\pm2},B_{\pm4})&=F_3(A_\pm,\zeta U_\pm,\zeta^2V_\pm).
 \label{fin:eq:rader}
\end{aligned}\end{equation}

The two initial transforms producing $X,Y$ take four layers, with $X_0,Y_0$ available after three layers. We also convert $b_0$ to the ordinary pair basis within these three layers. We compute $(B_0,A_+,A_-)$ in layers four through six and the $U,V$ maps in layers five and six.

If $3\mid m$, group the $\bbF_4$ coefficients by their indices modulo $m/3$. Multiplication by $\zeta$ or $\zeta^2$ cyclically shifts the three coefficients in each group by one or two positions, respectively, introducing a factor of $\omega$ whenever the index reaches or exceeds $m$. For coordinate $k\in\{0,1,2\}$, choose both $U$ output colors to be $\bfone_{k=2}$ and both $V$ output colors to be $1+\bfone_{k\ge1}$. With $A_\pm$ in the ordinary pair basis, the resulting input colors of each final $F_3$ are $(0,0,1)$. The final transforms take three layers and produce colors $(1,1,0)$. Each output word thus has a uniform color, which can be absorbed into its product functional. The total encoder depth is nine, and the child phases have depth at most $r(m)$.

We verified these schedules by exhaustive enumeration of parallel CNOT layers on four or six wires, allowing output wire permutations. For all $3^6$ input-color choices of the two initial transforms and each $k$, suitable intermediate colors allow the prescribed output colors and layer assignments. The map producing $(B_0,A_+,A_-)$ takes three layers for all colors of $X_0,Y_0$ and produces three zero-color outputs.

If $3\nmid m$, we retain $B_0$ and the three coefficients of each of
$B_{\pm1}=A_\pm+\zeta U_\pm+\zeta^2V_\pm$
in $R_{3m}$. The final transforms are unnecessary, and the two $R_{3m}$ child phases permit arbitrary pair colors. The encoder therefore takes only six layers. Including the parallel child phases and inverse encoder yields
\begin{equation}
s(7m)\le
\begin{cases}
18+r(m),&3\mid m,\\
12+\max\{r(m),s(3m)\},&3\nmid m,
\end{cases}
\qquad 7\nmid m.
\label{fin:eq:seven}
\end{equation}

\subsection{Two-pass circuits with translated remainders}
We now construct the two moduli in \lref{fin:lem:two} from products of Fourier-ring moduli. This allows us to apply the preceding Fourier circuits in parallel to blocks of different sizes. We use a ternary expansion to select the block sizes and polynomial translation to ensure coprimality between the two passes.

Choose $b\in\{1,2,4,7,8,14,28\}$ and write $\floor{n/(2b)}$ in base three, with digits $d_i$ and leading digit $d_k>0$. For a cutoff $1\le a\le k$ with $d_a>0$, write
\begin{equation}
 n=s+\delta,\quad s=2b\sum_{i=a}^k 3^i d_i,\quad
 \delta=n\bmod(2\cdot3^a b)<2\cdot3^a b.
 \label{fin:eq:ternary-cutoff}
\end{equation}
For each nonzero digit $d_i$ with $a\le i\le k$, define
\begin{equation}
 p_i=z^{2\cdot3^i b d_i}+z^{3^i b d_i}+1,\quad
 P_{>i}=\prod_{j>i}p_j,\quad P=\prod_i p_i,
\end{equation}
where the products run over the selected nonzero digits. The factors $p_i$ are pairwise coprime because the orders of their roots contain distinct powers of three. Their product $P$ is self-reciprocal and has degree $s>n/2$, since $s\ge2\cdot3^a b>\delta$.

\begin{lemma}[Reversible remainder encoding]
\label{fin:lem:encoder}
With the notation above, let $g\in\bbF_2[z]$ have degree below $n$, and let $g_{\mathrm{high}}$ denote its highest $\delta$ coefficients. A CNOT circuit on the $n$ input qubits implements
\begin{equation}\label{fin:eq:remainder-encoder-map}
 g\longmapsto
 \left(\left(P_{>i}^{-1}g\bmod p_i\right)_{\substack{a\le i\le k\\d_i>0}},\ g_{\mathrm{high}}\right),
\end{equation}
where each inverse is taken modulo $p_i$. Let $v=k-a+1$ and let $o$ be the number of nonzero digits among $d_a,\ldots,d_k$. The encoder has depth at most $E$, and the retained high coefficients are available for the boundary phase after layer $E_{\rmr}$, where
\begin{equation}
 E=\begin{cases}
 2,&o=1,\\
 4v+o-1+\bfone_{d_k=2},&o>1,
 \end{cases}
 \qquad E_{\rmr}=\min(E,2o+1).
\end{equation}
\end{lemma}

\begin{proof}
The encoder works in two steps. We first perform successive polynomial divisions to obtain
\begin{equation}
 g=\sum_i P_{>i}z_i+Pq,\qquad \deg z_i<\deg p_i.
 \label{fin:eq:division-expansion}
\end{equation}
We then combine the $z_i$ to obtain the scaled remainders in \eref{fin:eq:remainder-encoder-map}.

Starting from the largest index, we successively divide by each $p_i$. At position $i$, set $m=3^i b$. Each division involves at most four $d_i m$-bit words $(A,B,C,D)$, ordered from low to high, with incomplete high words allowed. The quotient and remainder are
\begin{equation}
 (C+D,D),\qquad (A+C+D,B+C),
\end{equation}
respectively. The first two CNOT layers $(A\to B,D\to C)$ and $(C\to A,D\to B)$ produce the quotient. A third layer adds the first remainder word to the second, completing the division. Gates with missing controls are omitted.

For $o=1$, the two layers $(C\to B,D\to A)$ and $C\to A$ directly produce the remainder while retaining the high coefficients. For $o>1$, we recover the original high coefficients by multiplying the reversed quotient by the reversed $P$ modulo $z^\delta$. Since $\delta<2\cdot3^a b$, the reversed $P$ reduces to either $1$ or $1+z^{3^a b}$ modulo $z^\delta$. Thus at most one additional CNOT layer is needed, and the high coefficients are available after $2o+1$ layers.

We now convert the $z_i$ into the scaled remainders. Reducing \eref{fin:eq:division-expansion} modulo $p_i$ gives
\begin{equation}
 P_{>i}^{-1}g
 \equiv z_i+P_{>i}^{-1}\sum_{j>i}P_{>j}z_j
 \pmod{p_i}.
\end{equation}
Thus each $z_i$ requires a correction determined by the higher-index terms. Since $p_i$ divides $z^{6m}+1$ for $m=3^i b$, it suffices to store their sum in an accumulator
\begin{equation}
 S=\sum_{j>i}P_{>j}z_j\bmod(z^{6m}+1).
\end{equation}
Each higher factor reduces to either $1$ or $z^{3m}$ modulo $z^{6m}+1$, so $P_{>i}\equiv z^{3m\eta_i}$ for some $\eta_i\in\{0,1\}$.

At each position, we need to update the accumulator for the next position and correct the current remainder. Both operations can be performed independently within each residue class modulo $m$. Writing $y=z^m$, let $a_{\mathrm{acc}}$ and $z_{\mathrm{dig}}$ denote the corresponding polynomials of degrees below six and $2d_i$, respectively. Set $h=y^{3\eta_i}$, so that $h^{-1}=h$ modulo $y^6+1$. The five-layer circuits in \tref{fin:tab:acc} implement
\begin{equation}
a_{\mathrm{next}}=(a_{\mathrm{acc}}+h z_{\mathrm{dig}})\bmod(y^2+1),
\qquad
(a_{\mathrm{acc}},z_{\mathrm{dig}}) \longmapsto \left(a_{\mathrm{acc}}, z_{\mathrm{dig}}+ \bigl(h^{-1}a_{\mathrm{acc}}\bmod(y^{2d_i}+y^{d_i}+1)\bigr)\right).
\label{fin:eq:local-accumulator}
\end{equation}
The Down layers store the two coefficients of $a_{\mathrm{next}}$ on the designated wires. At the next position, with $m$ reduced to $m/3$, three such pairs form a six-bit accumulator. The recursive circuit restores these wires before the Up layers complete the remainder correction. We verified \eref{fin:eq:local-accumulator} on all binary unit inputs for each circuit in \tref{fin:tab:acc}.

At a zero digit, the accumulator reduction and its inverse take four layers in total. At the lowest nonzero digit, only the remainder correction is needed. Each target receives at most four source bits, and each source has at most two targets, so bipartite edge coloring~\cite{Konig1916} gives a four-layer implementation. The leading block supplies the initial accumulator. If $d_k=2$, we first reduce this block modulo $z^{2m}+1$ at $m=3^k b$ by adding its high $2m$ coefficients into its low $2m$ coefficients in one layer, which we undo after the recursive circuit.

The divisions and accumulator updates overlap. The $j$th division produces its quotient by layer $2j$ and its remainder by layer $2j+1$. The first accumulator update starts in layer six, and successive updates start at least two layers apart. Thus each remainder is available when needed. For $o\ge2$, summing the contributions from the initial layers, intermediate nonzero digits, zero digits, and lowest nonzero digit gives
\begin{equation}
 E=5+5(o-2)+4(v-o)+4+\bfone_{d_k=2}=4v+o-1+\bfone_{d_k=2},
\end{equation}
where the last term accounts for undoing the leading-block reduction. The high-coefficient correction acts on disjoint wires and finishes by layer $2o+1$.
\end{proof}

\begin{table}[ht]
\centering
\caption{CNOT schedules for \eref{fin:eq:local-accumulator}, with digit $d_i$ and flag $\eta_i$. Inputs consist of six accumulator bits followed by $2d_i$ digit bits. A gate $ij$ denotes CNOT $i\to j$. The ordered slots contain the coefficients of $a_{\mathrm{next}}$ and are restored by the lower-position circuit. The Down and Up rows give the layers before and after that circuit.}
\label{fin:tab:acc}

\normalsize
\renewcommand{\arraystretch}{1.16}
\begin{tabular*}{\textwidth}{@{}l@{\extracolsep{\fill}}cccc@{}}
\toprule
Digit $d_i$&1&1&2&2\\
$\eta_i$&0&1&0&1\\
\midrule
Down 1&40 26 37 51&04 27 16 53&06 84 13 59&47 02 36 15\\
Down 2&06 17&47 36&42 39&29 68\\
Down 3&--&--&26 97&79 58\\
\midrule
Slots&67&76&67&98\\
\midrule
Up 1&56 47&57 26 04&48 26 19 57&02 79 68 15\\
Up 2&51 46 37&53 17 06&86 24 13 97&27 16\\
Up 3&40 36 27&16 07&--&--\\
\midrule
Output order&01234567&01234567&0143856729&0123456789\\
\bottomrule
\end{tabular*}
\end{table}

To obtain two coprime moduli for the two-pass construction, we translate the second modulus by replacing $z$ with $z+1$.

\begin{lemma}[Translated remainder passes]\label{fin:lem:translated-passes}
Let $P_1,P_2$ be the product moduli from \lref{fin:lem:encoder}, with parameters $b_1,b_2$ and cutoffs $a_1,a_2$. Suppose that either both $b_1$ and $b_2$ are powers of two or $a_2\ge2$. Then $P_1(z)$ and $P_2(z+1)$ are coprime and satisfy the hypotheses of \lref{fin:lem:two}. The translation $g(z)\mapsto g(z+1)$ requires at most $\ceil{\log_2 n}$ CNOT layers.

For each pass, use the notation of \lref{fin:lem:encoder}. Excluding translation, the depth bounds for the complete and forward-only circuits are
\begin{equation}\label{fin:eq:pass}
\begin{aligned}[b]
 D_{\mathrm{ring}}&=\max_{\substack{a\le i\le k\\d_i>0}}s(3^i b d_i),\\
 D_{\mathrm{full}}&=\max\{2E+D_{\mathrm{ring}},2E_{\rmr}+u(\delta)\},\\
 D_{\mathrm{fwd}}&=\max\{E+D_{\mathrm{ring}},E_{\rmr}+u(\delta)\}.
\end{aligned}
\end{equation}
The same bounds hold with $f(\delta)$ in place of $u(\delta)$.
\end{lemma}

\begin{proof}
Suppose that $P_1(z)$ and $P_2(z+1)$ have a common root $x$. Then $x$ and $x+1$ are roots of $P_1$ and $P_2$, respectively. A root associated with digit $j$ has multiplicative order $3^{j+1}e$, where $e$ divides the odd part of the corresponding $b$. Let $i$ be the larger of the two digit indices and set $q=2^{2\cdot3^{i-1}}$. Then
\begin{equation}
 x^q=\zeta_1 x,\qquad (x+1)^q=\zeta_2(x+1),
\end{equation}
where $\zeta_1,\zeta_2$ are cube roots of unity, at least one of which is nontrivial. Indeed, $q-1$ is divisible by $3^i$ but not by $3^{i+1}$. If either $b_1$ or $b_2$ is divisible by seven, then $i\ge2$ and $7$ also divides $q-1$.

Since $(x+1)^q=x^q+1$, we have
\begin{equation}
 \zeta_2(x+1)=\zeta_1x+1.
\end{equation}
If $\zeta_1=\zeta_2$, both must equal one. Otherwise,
$x=(1+\zeta_2)/(\zeta_1+\zeta_2)\in\bbF_4$,
contradicting the fact that the order of $x$ is divisible by nine. Thus the two moduli are coprime. To implement polynomial translation, write $j=\sum_k j_k2^k$. Over $\bbF_2$, we have
\begin{equation}
 (z+1)^j=\prod_{k:j_k=1}(z^{2^k}+1).
\end{equation}
For each binary digit $k$, one parallel CNOT layer adds every coefficient with $j_k=1$ to the coefficient indexed by $j-2^k$. Thus translation takes at most $\ceil{\log_2 n}$ layers.

Each scaled remainder belongs to $R_{3^i b d_i}$, so its phase has depth at most $s(3^i b d_i)$. Applying \lref{fin:lem:release} with release times bounded by $E$ for the remainder blocks and $E_{\rmr}$ for the retained block gives \eref{fin:eq:pass}.
\end{proof}

\paragraph{MUB readout with classical relabeling.}
For MUB readout, we can absorb the final inverse encoder into classical outcome relabeling. For an invertible binary matrix $R$, let $\widehat R\ket{x}=\ket{Rx}$. Changing the summation variable to $y=R^{\sfT}z$ in
$H^{\otimes n}\ket{Rx}=2^{-n/2}\sum_z(-1)^{z^{\sfT}Rx}\ket{z}$
gives
\begin{equation}
 H^{\otimes n}\widehat R=\widehat{R^{-\sfT}}H^{\otimes n}.
 \label{eq:mub-readout-fourier-duality}
\end{equation}
Thus the binary linear map $R$ before the Hadamards can be implemented by applying $R^{-\sfT}$ to the measurement outcome.

\begin{proposition}[MUB readout depth]\label{fin:prop:readout}
Let $A$ be a binary Hankel matrix and take two remainder passes for $V_A$ satisfying the hypotheses of \lref{fin:lem:two}. Let $D_{\mathrm{full}}^{(i)}$ and $D_{\mathrm{fwd}}^{(i)}$ bound the depth of the complete and forward-only versions of pass $i$, respectively. Set $D_{\mathrm{tr}}=\ceil{\log_2 n}$ if the second pass uses polynomial translation and $D_{\mathrm{tr}}=0$ otherwise. Let $U=V_AH^{\otimes n}$. There is an invertible binary matrix $R$ and a circuit $C$ of depth at most $D_{\mathrm{full}}^{(1)}+D_{\mathrm{tr}}+D_{\mathrm{fwd}}^{(2)}$ such that
\begin{equation}\label{fin:eq:readout-prefix}
 U^\dagger=\widehat{R^{-\sfT}}H^{\otimes n}C.
\end{equation}
Here $\widehat{R^{-\sfT}}$ implements the binary linear map $R^{-\sfT}$ on computational-basis labels. Hence the readout depth with classical outcome relabeling satisfies
\begin{equation}
 D_{\mathrm{MUB}}\le D_{\mathrm{full}}^{(1)}+D_{\mathrm{tr}}+D_{\mathrm{fwd}}^{(2)}+1.
 \label{fin:eq:readout}
\end{equation}
A circuit implementing $V_A$ with tracked wire order has depth at most $D_{\mathrm{full}}^{(1)}+2D_{\mathrm{tr}}+D_{\mathrm{full}}^{(2)}$. Direct synthesis gives depth bounds $T(n)+1$ for readout and $T(n)$ for the phase. For $n=1,2$, every stabilizer basis admits readout in depth at most $n$ with classical outcome relabeling.
\end{proposition}
\begin{proof}
To implement $V_A^\dagger$, we invert the phases in each pass without changing the circuit depth. Since both complete passes are diagonal, we can keep their original order. Write $V_A^\dagger=\widehat R C$, where $\widehat R$ comprises the final inverse encoder, any inverse translation, and the output wire permutation. Applying \eref{eq:mub-readout-fourier-duality} gives \eref{fin:eq:readout-prefix}. We therefore apply $H^{\otimes n}C$ and relabel the measurement outcome $z$ as $R^{-\sfT}z$, yielding \eref{fin:eq:readout}.

For $n=1,2$, product stabilizer bases require only one layer of local Cliffords. An entangled two-qubit stabilizer basis is determined, up to outcome relabeling, by a permutation of the three Pauli axes on the second qubit relative to the first. All six permutations can be realized by preparing local Pauli bases followed by one entangling gate. Specifically, CZ acting on the input bases $XX,XY,YX,YY$ realizes four permutations, and CNOT acting on $XZ,YZ$ realizes the remaining two. Reversing these circuits gives readout depth at most two.
\end{proof}

\subsection{Evaluation of the depth bounds}\label{fin:sec:algorithms}

We evaluate the recursive bounds $f,u,c,r,s,w$ and the MUB readout bound $D_{\mathrm{alg}}$ in order of increasing register size up to $n_{\mathrm{tab}}=2^{16}$.

At each width $n$, we first obtain a preliminary bound $f(n)$ using direct synthesis, the verified small circuits, and the block decompositions in \eqsref{fin:eq:block}{fin:eq:unequal-block}. We use this bound and the ring recurrences to compute preliminary depth bounds for ring phases on $n$ qubits.

We then evaluate the simple and translated two-pass constructions, using $u$ for the boundary phases. For $C_a,R_b$ pairs, we also consider the cyclic encoders in \tref{fin:tab:folded}. For two cyclic moduli, we choose the smallest $m$ minimizing $D_{\mathrm{full}}(n,C_m)$ in \eref{fin:eq:fold} and test $C_m$ against every $C_k$ with $n/2<k\le n$ and $\gcd(m,k)=1$. We update $f(n)$ using the complete passes and evaluate $D_{\mathrm{alg}}(n)$ by taking the smaller of $f(n)+1$ and the two-pass readout bounds in \pref{fin:prop:readout}. At $n=2$, we use the two-layer readout bound.

Finally, we compute $u(n)$ using the updated $f(n)$ and \eqsref{fin:eq:tri}{fin:eq:tri9}, and recompute the ring bounds at width $n$ using the updated $f(n)$.

For $n>n_{\mathrm{tab}}$, we compute the depth bounds recursively and store previously computed results. We consider direct synthesis and both simple and translated remainder passes. For simple passes, we restrict the ring indices to $m=3^aj$, with $1\le j\le16$ for phase synthesis and $1\le j\le64$ for MUB readout, and retain only moduli of degree in $(n/2,n]$. At these widths, cyclic remainder passes use the simple encoder in \eref{fin:eq:fold}.

We use the tabulated triangular bounds for boundary blocks of size at most $n_{\mathrm{tab}}$ and the general Hankel bounds for larger blocks. We also consider smaller-ring decompositions and the small CRT constructions whenever their general-phase or quartic-basis subproblems lie within the table.

We verified the local circuits and independently reproduced the tabulated depth bounds for register sizes up to 2048 qubits. To certify the bounds $D(n)\le c\log_2 n$ in \tref{fin:tab:complete-ranges}, we checked the equivalent integer inequality $2^{D(n)}\le n^c$ at every integer $n$ in the stated ranges. For \fref{fig:mub-depth-comparison}, we additionally evaluated the bounds at logarithmically spaced widths above $2^{16}$.

\begin{table}[ht]
\centering
\caption{Maximum depth bounds and logarithmic guarantees for all integers $2\le n\le N$. The Hankel phase bounds include restoration of the original wire order.}
\label{fin:tab:complete-ranges}
\normalsize
\renewcommand{\arraystretch}{1.17}
\begin{tabular*}{.82\textwidth}{@{}r@{\extracolsep{\fill}}rcrc@{}}
\toprule
&\multicolumn{2}{c}{Hankel phase}&\multicolumn{2}{c}{MUB readout}\\
\cmidrule(lr){2-3}\cmidrule(lr){4-5}
$N$&Maximum&Logarithmic&Maximum&Logarithmic\\
\midrule
1\,000&138&$14\log_2 n$&130&$14\log_2 n$\\
10\,000&280&$22\log_2 n$&272&$21\log_2 n$\\
65\,536&432&$28\log_2 n$&419&$27\log_2 n$\\
\bottomrule
\end{tabular*}
\end{table}

Restoring the original wire order requires at most six additional CNOT layers for phase synthesis, while MUB readout allows classical outcome relabeling. Hence
\begin{equation}
D_{\mathrm{phase}}\le\min\{T(n),f(n)+6\},\qquad
D_{\mathrm{MUB}}\le D_{\mathrm{alg}}(n).
\label{fin:eq:finite-depths}
\end{equation}

\tref{fin:tab:sample-depths} compares the readout bounds at selected widths. At $n=1000$, for example, the coprime moduli of $R_{378}$ and $C_{945}$ have degrees $756$ and $945$, leaving $244$ and $55$ qubits for the respective boundary phases in \fref{fig:remainder-two-pass}. With $r(378)=64$ and $u(244)=68$, \eref{fin:eq:fold} bounds the depth of the first complete pass by $4+\max\{64,68\}=72$.

For $C_{945}$, we use the combined remainder and CRT encoder in \tref{fin:tab:folded} for $g=315$ and $b=55$. The phase depths are bounded by $(c(315),r(315),u(55))=(43,48,30)$, with $(t_1,t_2,t_3)=(3,3,1)$. By \eref{fin:eq:release}, the $R_{315}$ block determines both depth bounds, $48+2\cdot3=54$ for the complete pass and $48+3=51$ without the inverse encoder. The two complete passes thus take at most $72+54=126$ layers up to a known wire permutation. For MUB readout, classical outcome relabeling replaces the final inverse encoder (\pref{fin:prop:readout}), giving a depth bound of $72+51+1=124$ including the Hadamard layer.
\begin{table}[t]
\centering
\caption{Readout depth bounds including the final local Clifford layer. Dashes mark widths outside the range of the optimized CZ bound~\cite[Theorem~1]{Maslov2022DepthOptimization}. The MUB--pair column adds $\ceil{\log_2 n}$ to our MUB bound.}
\label{fin:tab:sample-depths}
\renewcommand{\arraystretch}{1.05}
\begin{tabular*}{.92\textwidth}{@{}r@{\extracolsep{\fill}}rrrr@{}}
\toprule
&\multicolumn{3}{c}{MUB readout}&MUB--pair readout\\
\cmidrule(lr){2-4}\cmidrule(lr){5-5}
$n$&Direct&Optimized&This work&This work\\
\midrule
20&21&\multicolumn{1}{c}{--}&15&20\\
50&51&48&38&44\\
100&101&82&54&61\\
200&201&142&73&81\\
500&501&307&98&107\\
1\,000&1\,001&569&124&134\\
10\,000&10\,001&5\,118&256&270\\
100\,000&100\,001&50\,177&435&452\\
1\,000\,000&1\,000\,001&500\,248&614&634\\
1\,000\,000\,000&1\,000\,000\,001&\multicolumn{1}{c}{--}&1\,118&1\,148\\
\bottomrule
\end{tabular*}
\end{table}

\subsection{Circuit resource comparison with clean ancillas}\label{app:clean-workspace}
\begin{lemma}[Hankel phase synthesis with clean ancillas]\label{lem:clean-ancilla-synthesis}
An $n$-qubit Hankel phase can be synthesized by an exact Clifford circuit with $\caO(n(\log n)(\log\log n))$ clean ancillas, $\caO((\log n)^2)$ depth, and $\caO(n(\log n)^2(\log\log n))$ gates.
\end{lemma}
\begin{proof}[Proof of \lref{lem:clean-ancilla-synthesis}]
Split an $m$-qubit Hankel phase into phases on its two halves, labeled by $x,y$, and the cross phase $(-1)^{x^{\sfT}By}$, with $B$ the off-diagonal block of the Hankel matrix. Multiplication by $B$ selects the middle coefficients of the convolution of its Hankel coefficients with the reversed bitstring $y$. With the Hankel coefficients fixed, the binary convolution uses only CNOTs, and it has $\caO(\log m)$ depth and $\caO(m(\log m)(\log\log m))$ gates~\cite[Sec.~6.2]{Cleve2016Designs}. Copy the computational-basis bits of $y$ into zero-initialized qubits and compute $By$ on the workspace. Apply parallel CZ gates between $x$ and the computed bits, then reverse the convolution and the copy. This gives the cross phase and restores the workspace to $\ket{0}$.

At each level, disjoint blocks of total width at most $n$ run in parallel. The ancillas can be reused at the $\caO(\log n)$ levels, giving the claimed resource bounds (\tref{tab:mub-compilation}).
\end{proof}

\section{Proofs of Proposition~\ref*{prop:pair-layer-resources} and Corollary~\ref*{cor:mub-pair-circuit}: MUB and pair-basis readout}
\label{app:pair-circuit}
We construct the Hankel MUBs, reduce each interference measurement to one pivot qubit, and combine the pair decoder with the final Hadamards.

\subsection{Construction of complete Hankel MUBs}
The field trace supplies Hankel matrices with nonsingular pairwise differences, yielding MUBs to which \thref{thm:circuits} applies.

Let $\pi_n(z)\in\bbF_2[z]$ be irreducible of degree $n\ge1$. Identify $\bbF_{2^n}$ with $\bbF_2[z]/(\pi_n)$ and write $\theta=z\bmod \pi_n(z)$. For each $\alpha\in\bbF_{2^n}$, define the binary Hankel matrix
\begin{equation}
(A_\alpha)_{uv}=\Tr_{\bbF_{2^n}/\bbF_2}(\alpha\theta^{u+v}),\qquad 0\le u,v<n.
\label{eq:supp-hankel-mub-representation}
\end{equation}

\begin{lemma}[Hankel MUB representation,~\cite{Zhang2024MinimalClifford,Can2020Kerdock}]
\label{lem:hankel-mub}
The computational basis and the column bases of $V_{A_\alpha}H^{\otimes n}$, one for each $\alpha\in\bbF_{2^n}$, form a complete set of $n$-qubit MUBs. The sum $A_\alpha+A_{\alpha'}$ is nonsingular whenever $\alpha\ne\alpha'$. Given $\pi_n(z)$ and $\alpha$, all entries of $A_\alpha$ are computable in polynomial time by arithmetic in $\bbF_{2^n}$.
\end{lemma}

\begin{proof}[Proof of \lref{lem:hankel-mub}]
For distinct $\alpha,\alpha'\in\bbF_{2^n}$, the bilinear form of $A_\alpha+A_{\alpha'}$ is the field trace pairing with one argument multiplied by $\alpha+\alpha'$. The trace is nonzero because its defining polynomial has degree $2^{n-1}<2^n$. Multiplication by any nonzero field element is bijective, so the trace pairing is nondegenerate; for $\alpha\ne\alpha'$ this implies nonsingularity of $A_\alpha+A_{\alpha'}$. For basis vectors $V_{A_\alpha}H^{\otimes n}\ket{x}$ and $V_{A_{\alpha'}}H^{\otimes n}\ket{y}$, put $v=x\oplus y$ and $q_{\alpha'\alpha}=q_{A_{\alpha'}}-q_{A_\alpha}$. Their overlap is $d^{-1}$ times $\sum_z \rmi^{q_{\alpha'\alpha}(z)}(-1)^{v^{\sfT}z}$, with $d=2^n$ and $z\in\bbF_2^n$. Squaring the modulus of the sum and grouping by the XOR difference $s$ gives
\begin{equation}
\sum_s \rmi^{q_{\alpha'\alpha}(s)}(-1)^{v^{\sfT}s}
\sum_z(-1)^{z^{\sfT}(A_\alpha+A_{\alpha'})s}=d .
\end{equation}
The inner sum vanishes except at $s=0$ by nonsingularity. Thus the squared overlap is $1/d$. Each noncomputational basis is unbiased to the computational basis because $V_{A_\alpha}$ preserves the absolute values of all entries of $H^{\otimes n}$. The $2n-1$ Hankel moments can be evaluated in polynomial time by modular multiplication and repeated squaring.
\end{proof}

\subsection{Pair decoding and pair-layer resources}\label{app:pair-layer-proof}
A balanced CNOT tree reduces the displacement $s$ to a single nonzero coordinate in $\ceil{\log_2\wt(s)}$ layers using $\wt(s)-1$ CNOTs. Figure~\ref{fig:architecture}(b) illustrates the construction for four qubits.

\begin{lemma}[Balanced pair decoder]\label{lem:pair-decoder}
For every $s\in\bbF_2^n\setminus\{0\}$, there is an invertible binary matrix $M_s$ and an ancilla-free CNOT unitary $\widehat M_s\ket{x}=\ket{M_sx}$ such that $M_s s=e_k$ for one pivot $k$. The circuit uses exactly $\wt(s)-1$ CNOT gates in $\ceil{\log_2\wt(s)}$ layers. Both counts are minimal among CNOT circuits mapping $s$ to a unit bitstring.
\end{lemma}
\begin{proof}[Proof of \lref{lem:pair-decoder}]
A CNOT from coordinate $p$ to $q$ sends $x_q$ to $x_q\oplus x_p$ and applies the same transformation to the XOR difference between two labels. Let $\scrS_r$ be the set of nonzero coordinates of the displacement after $r$ rounds, with $\scrS_0=\{i:s_i=1\}$. In each round, list these coordinates in increasing order, pair consecutive entries, and apply a CNOT from the smaller index to the larger in each pair. A pair $(1,1)$ becomes $(1,0)$. Keep the source of each pair and any unpaired coordinate. Thus, for $0\le r\le\ceil{\log_2\wt(s)}$,
\begin{equation}
|\scrS_r|=\ceil{\frac{\wt(s)}{2^r}}.
\label{eq:decoder-support-size}
\end{equation}
The gates in each round are disjoint. After $\ceil{\log_2\wt(s)}$ rounds a single nonzero coordinate $k$ remains, so the invertible product matrix obeys $M_s s=e_k$. Every CNOT reduces the weight by one, giving exactly $\wt(s)-1$ gates. Any CNOT removes at most one nonzero coordinate. A layer of disjoint CNOTs reduces the weight by at most a factor of two. These facts give the matching lower bounds on gate count and depth.
\end{proof}

\begin{proof}[Proof of \pref{prop:pair-layer-resources}]
Apply the balanced decoder from \lref{lem:pair-decoder}. The product $H_kS_k^\tau$ is one single-qubit Clifford and adds at most one gate and one layer. This gives both bounds in \eref{eq:pair-layer-resources}.
\end{proof}

\subsection{Classical relabeling of measurement outcomes}\label{app:outcome-recovery}

For a noncomputational basis $\caB_j$, write the phase circuit as $V_{A_j}^{\dagger}=\widehat R_jC_j$, where $\widehat R_j\ket{x}=\ket{R_jx}$ is its final invertible binary linear map and $C_j$ is the remaining circuit. By \eref{eq:mub-readout-fourier-duality},
\begin{equation}
Q_j:=H^{\otimes n}C_j
=\widehat{R_j^{\sfT}}\,U_j^\dagger.
\label{eq:compiled-mub-prefix}
\end{equation}
Thus $Q_j\ket{\psi_{j,x}}=\ket{R_j^{\sfT}x}$. Apply $R_j^{-\sfT}$ classically to recover $x$. For the computational basis take $Q_j=\bbone$ and $R_j=I_n$, the binary identity matrix.

For pair readout, decode the transformed displacement $R_j^{\sfT}s$.

\begin{lemma}[Classical outcome recovery]\label{lem:pair-outcome-decoding}
Fix a pair measurement setting $(j,s,\tau)$ from \eref{eq:pair-states}. Let $R_j$ be an invertible $n\times n$ binary matrix and $Q_j=\widehat{R_j^{\sfT}}U_j^\dagger$. The direct readout in \fref{fig:architecture}(a) uses $R_j=I_n$. Put $s'=R_j^{\sfT}s$, and let $M_{s'},k$ be as in \lref{lem:pair-decoder}. The compiled circuit is $W_{j,s,\tau}=H_kS_k^\tau\widehat M_{s'}Q_j$. For each representative $x$ with $(M_{s'}R_j^{\sfT}x)_k=0$ and $a\in\{0,1\}$,
\begin{equation}
W_{j,s,\tau}\ket{\phi^{\tau,a}_{j,s,x}}
=\ket{M_{s'}R_j^{\sfT}x\oplus ae_k}.
\label{eq:pair-circuit-outcome}
\end{equation}
The labels recovered from the output $z$ are
\begin{equation}
a=z_k,\qquad x=R_j^{-\sfT}M_{s'}^{-1}z^{(0)},
\label{eq:pair-recovered-labels}
\end{equation}
where $z^{(0)}=z\oplus z_ke_k$.
\end{lemma}
\begin{proof}[Proof of \lref{lem:pair-outcome-decoding}]
The identity $Q_jU_j=\widehat{R_j^{\sfT}}$ shows that the pair phase is preserved when the endpoint labels map to $R_j^{\sfT}x$ and $R_j^{\sfT}x\oplus s'$. After applying $\widehat M_{s'}$, the two bitstrings agree on every qubit except $k$, whose state is
\begin{equation}
\frac{\ket{0}+(-1)^a(-\rmi)^\tau\ket{1}}{\sqrt{2}}.
\label{eq:pivot-interference-state}
\end{equation}
The gate $S_k^\tau$ cancels the phase $(-\rmi)^\tau$, and $H_k$ gives $\ket{a}$. Setting the pivot bit to zero recovers $M_{s'}R_j^{\sfT}x$, yielding \eref{eq:pair-recovered-labels}. Classically, we implement $M_{s'}^{-1}$ by reversing the CNOT order and $R_j^{-\sfT}$ by exchanging the control and target of each CNOT while preserving the gate order.
\end{proof}

If \eref{eq:pair-states} uses $x\oplus s$ as the representative, relabel $(x,a)$ as $(x\oplus s,a\oplus\tau)$. In the swapped order the relative phase is $(-1)^{a\oplus\tau}(-\rmi)^\tau$, the conjugate of $(-1)^a(-\rmi)^\tau$, so the projector is unchanged.

\subsection{Combining the decoder with the Hadamard layer}
\label{app:fourier-readout}
We move the pair decoder before the final Hadamards by swapping the control and target of each CNOT while preserving the gate order. This lets the pivot Clifford and the Hadamards share one local layer.

\begin{lemma}[Fused pair readout]\label{fft:lem:fusion}
For a pair setting $(j,s,\tau)$, suppose the readout unitary $Q_j$ in \eref{eq:compiled-mub-prefix} has an ancilla-free Clifford circuit on $n$ qubits with depth at most $D$, gate count at most $G$, and final layer $H^{\otimes n}$. With $s'=R_j^{\sfT}s$, measurement in the pair basis of \eref{eq:pair-states} admits an ancilla-free circuit on the $n$ data qubits with classical outcome relabeling. Its depth $D_{\mathrm{setting}}$ and gate count $G_{\mathrm{setting}}$ include the decoder and satisfy
\begin{equation}
D_{\mathrm{setting}}\le D+\ceil{\log_2\wt(s')},\quad
G_{\mathrm{setting}}\le G+\wt(s')-1.
\label{fft:eq:fused}
\end{equation}
\end{lemma}
\begin{proof}[Proof of \lref{fft:lem:fusion}]
Use the decoder $M_{s'}$ from \lref{lem:pair-decoder}, with pivot $k$. Reversing every CNOT arrow in the original gate order implements $\widetilde M_{s'}=M_{s'}^{-\sfT}$. By \eref{eq:mub-readout-fourier-duality}, $\widehat M_{s'}H^{\otimes n}=H^{\otimes n}\widehat{\widetilde M_{s'}}$, so
\begin{equation}
H_kS_k^\tau\widehat M_{s'}H^{\otimes n}
=\left[(HS^\tau H)_k\bigotimes_{i\ne k}H_i\right]
\widehat{\widetilde M_{s'}}.
\label{fft:eq:fusion-identity}
\end{equation}
The bracketed factor replaces the final Hadamard layer by at most $n$ one-qubit Clifford gates in one layer. The reversed-arrow decoder has $\wt(s')-1$ gates in $\ceil{\log_2\wt(s')}$ layers, proving \eref{fft:eq:fused}.
\end{proof}

\subsection{MUB--pair depth and gate count}\label{app:readout-bounds}
\begin{proof}[Proof of Corollary~\ref{cor:mub-pair-circuit}]
For the computational basis, we take the basis-dependent prefix $C_j$ to be empty. The pair layer alone has depth at most $\ceil{\log_2\wt(s)}+1\le\ceil{L}+1$. Since $D_{\mathrm{alg}}(n)\ge1$, this satisfies \eref{eq:mub-pair-depth} and has the asserted asymptotic scaling.

For a noncomputational basis, the asymptotic construction applies the complete inverse phase followed by the Hadamards ($R_j=I_n$). By \lref{fft:lem:fusion}, adding the pair layer increases the depth by at most $\ceil{L}$, proving \eref{eq:mub-pair-asym}.

For the finite-width construction with $n\ge3$, we distinguish two cases. If $D_{\mathrm{alg}}(n)=f(n)+1$, complex conjugation of the phase circuit implements the inverse phase up to the same tracked output permutation, since the target phase is diagonal and the permutation is real. Taking $R_j$ to correct that permutation in \eref{eq:compiled-mub-prefix} leaves at most $f(n)$ layers before the Hadamards. If the bound is obtained from two remainder passes, take $C_j=C$ and $R_j=R$ from \pref{fin:prop:readout}. Equation~\eqref{fin:eq:readout-prefix} gives the factorization required in \eref{eq:compiled-mub-prefix}.

In either case $Q_j$ has depth at most $D_{\mathrm{alg}}(n)$ and ends with a Hadamard layer. Decoding $s'=R_j^{\sfT}s$ by \lref{lem:pair-outcome-decoding} and applying \lref{fft:lem:fusion} gives \eref{eq:mub-pair-depth}. 
At $n=2$, take the single CZ (or identity) in the diagonal phase as the fixed prefix. The image of each pair basis under this prefix is a stabilizer basis, so its readout takes at most two layers by \pref{fin:prop:readout}. The three layers meet \eref{eq:mub-pair-depth}, since $D_{\mathrm{alg}}(2)=2$.

By \lref{lem:gate-count-from-depth}, both constructions satisfy the gate-count bound $n(3D+1)/4$. The basis-dependent prefix can be reused for all pair settings associated with the same basis.
\end{proof}

\section{Proof of Proposition~\ref*{prop:typical-mub-depth}: MUB measurement-depth lower bound}
\label{app:mub-depth-lower}
A single layer of one- and two-qubit Clifford gates can at most double the weight of a Pauli operator. We show that almost all noncomputational bases in the Hankel MUB family have minimum nonzero stabilizer weight linear in $n$.

\subsection{Growth of Pauli weight in Clifford circuits}
Label each Pauli operator up to phase by $(x,z)\in\bbF_2^{2n}$, where $X^x Z^z=\bigotimes_{u=0}^{n-1}X^{x_u}Z^{z_u}$. Its Pauli weight is the number of qubits on which it acts nontrivially. For a stabilizer basis $\caB$, the labels of the Pauli operators diagonal in $\caB$ form an $n$-dimensional subspace $\scrS\subset\bbF_2^{2n}$. Define its minimum nonzero Pauli weight by
\begin{equation}
d_{\mathrm P}(\scrS):=\min_{0\ne(x,z)\in\scrS}
\bigl|\{u:(x_u,z_u)\ne(0,0)\}\bigr|.
\label{eq:supp-pauli-distance}
\end{equation}

\begin{lemma}[Depth from stabilizer weight]\label{lem:stabilizer-depth}
Let $\caB$ be an $n$-qubit stabilizer basis with Pauli-label subspace $\scrS$. Any ancilla-free circuit of one- and two-qubit Clifford gates that measures $\caB$ exactly by computational-basis readout, with classical outcome relabeling allowed, has depth $D$ satisfying
\begin{equation}
D\ge\ceil{\log_2 d_{\mathrm P}(\scrS)}.
\label{eq:stabilizer-weight-depth-bound}
\end{equation}
\end{lemma}
\begin{proof}
Let $U$ be the circuit before computational-basis readout. Exact measurement up to classical outcome relabeling means that the projectors $U^\dagger\ketbra{z}{z}U$ are precisely the basis projectors of $\caB$, up to a permutation. Thus each $U^\dagger Z_k U$ is a nonidentity Pauli operator diagonal in $\caB$ and has weight at least $d_{\mathrm P}(\scrS)$.

Only gates that meet the current support of a Pauli operator can enlarge it. Since the gates in each layer are disjoint and act on at most two qubits each, conjugation by one layer can at most double the support size. Starting from $Z_k$ of weight one, we obtain $d_{\mathrm P}(\scrS)\le 2^D$.
\end{proof}

\subsection{Typical MUB readout depth}\label{sec:typical-mub-depth}
\begin{proof}[Proof of \pref{prop:typical-mub-depth}]
The computational basis has Pauli labels $(0,z)$, and the noncomputational basis indexed by $\alpha$ has labels $(x,A_\alpha x)$: conjugation of $Z^x$ by $H^{\otimes n}$ gives $X^x$, and conjugation by $V_{A_\alpha}$ adds the $Z$ label $A_\alpha x$ by \eref{log:eq:polar}. For $x\ne0$, the map $\alpha\mapsto A_\alpha x$ is injective, since $A_\alpha+A_\beta$ is invertible for $\alpha\ne\beta$ by \lref{lem:hankel-mub}. As domain and codomain both have size $2^n$, it is bijective. Hence each label with $x\ne0$ occurs in exactly one noncomputational basis and has probability $2^{-n}$ of occurring in a uniformly sampled such basis.

For a fixed support of size $v$, each occupied qubit carries $X$, $Y$, or $Z$. Only the all-$Z$ choice has $x=0$. A union bound over labels of Pauli weight at most $r$ therefore gives
\begin{equation}
\Pr\{d_{\mathrm P}(\scrS)\le r\}
\le 2^{-n}\sum_{v=1}^r\binom nv(3^v-1).
\label{eq:supp-mub-distance-probability}
\end{equation}
Take $r=\floor{n/6}$. For $0<t<1$, we have $t^v\ge t^{n/6}$ whenever $v\le r$. By the binomial theorem,
\begin{equation}
\Pr\{d_{\mathrm P}(\scrS)\le r\}
\le 2^{-n}t^{-n/6}\sum_{v=0}^n\binom nv(3t)^v
=\left(\frac{1+3t}{2t^{1/6}}\right)^n.
\label{eq:supp-pauli-tail}
\end{equation}
Choosing $t=1/15$ makes the base $3\cdot 15^{1/6}/5<1$. Thus $d_{\mathrm P}(\scrS)>n/6$ except for a fraction $2^{-\Omega(n)}$ of the noncomputational bases. The depth bound follows from \lref{lem:stabilizer-depth}.
\end{proof}

\section{Proofs of Theorem~\ref*{thm:linear} and Proposition~\ref*{prop:thrifty}: Pair shadows and basis reuse}
\label{app:linear}
In this section, we use pair measurement identities to prove unbiasedness and bound the single-shot variance. We then use that bound to analyze the variance when the basis is reused.

Write $\caL(\caH)$ and $\caL_0^{\rmH}(\caH)$ for all operators and traceless Hermitian operators, respectively, with Hilbert--Schmidt inner product $\langle X,Y\rangle_{\mathrm{HS}}=\tr(X^\dagger Y)$. Let $\caD(\caH)$ denote the density operators. Expectations and variances are over the measurement choices and outcomes for the fixed state $\rho$ unless otherwise specified.

\subsection{Design identities and pair coherences}\label{app:identities}

\begin{lemma}[Average dephasing over a projective $2$-design]\label{lem:basis-design}
Suppose the basis ensemble $\caA$ is an exact projective $2$-design. Let $\Delta_j$ denote the dephasing map in $\caB_j$. For every $X\in\caL(\caH)$,
\begin{equation}
\frac1K\sum_j\Delta_j(X)=\frac{X+\tr(X)\bbone}{d+1}.
\label{eq:supp-design-dephasing}
\end{equation}
\end{lemma}
\begin{proof}[Proof of \lref{lem:basis-design}]
The projective $2$-design condition gives $K^{-1}\sum_{j,x}P_{j,x}^{\otimes2}=2P_{[2]}/(d+1)$. Here $\SWAP$ exchanges the two factors of $\caH\otimes\caH$. Using $2P_{[2]}=\bbone+\SWAP$, multiply both sides of the moment identity on the right by $\bbone\otimes X$ and take the partial trace over the second factor to obtain \eref{eq:supp-design-dephasing}. Conversely, the resulting partial traces for all $X$ determine the second moment, so the dephasing average also implies the projective $2$-design condition.
\end{proof}

For each $s\ne0$, let $\scrM_s:=\{\{x,x\oplus s\}:x\in\bbF_2^n\}$ denote the set of unordered label pairs. Each $\scrM_s$ is a perfect matching: every label belongs to exactly one pair, called an edge.

\begin{lemma}[Pair identities]\label{lem:pair}
Fix an orthonormal basis $\caB_j$ and let $\phi_\xi$ be the projector onto the pair state in \eref{eq:pair-states}, with $\xi=(j,s,\tau,x,a)$. Set $\Gamma_\xi=\phi_\xi-\Delta_j(\phi_\xi)$. The sums range over $s\in\bbF_2^n\setminus\{0\}$, $\tau,a\in\{0,1\}$, and one representative $x$ of each pair $\{x,x\oplus s\}$ for the given $s$. For any $X\in\caL(\caH)$,
\begin{equation}
\sum_{s\ne0,\tau,x,a} \tr(X\phi_\xi)\Gamma_\xi =X-\Delta_j(X),
\qquad
\sum_{s\ne0,\tau,x,a} \tr(X\phi_\xi)\phi_\xi =X+(d-3)\Delta_j(X)+\tr(X)\bbone.
\label{eq:fixed-basis-pair-identities}
\end{equation}
For a state $\rho$ and a Hermitian operator $Y$,
\begin{equation}
\sum_{s\ne0,\tau,x,a}\tr(\rho\phi_\xi)[\tr(Y\Gamma_\xi)]^2
=\tr\left[\rho\left(\Delta_j(Y^2)-\Delta_j(Y)^2\right)\right].
\label{eq:pair-score-second-moment}
\end{equation}
\end{lemma}

\begin{proof}[Proof of \lref{lem:pair}]
In a fixed basis $\caB_j$, write $\ket{x}=\ket{\psi_{j,x}}$ and $X_{xy}=\bra{x}X\ket{y}$. For an edge $\{x,y\}$, set $B=P_{j,x}+P_{j,y}$ and $X_{\mathrm{off}}=X_{xy}\ketbra{x}{y}+X_{yx}\ketbra{y}{x}$. With $\alpha\in\{1,-1,\rmi,-\rmi\}$, the projector on $(\ket{x}+\alpha\ket{y})/\sqrt{2}$ is $\phi_\alpha=B/2+\Gamma_\alpha$, where $\Gamma_\alpha=(\bar\alpha\ketbra{x}{y}+\alpha\ketbra{y}{x})/2$. The sums of $\alpha$ and $\alpha^2$ vanish, while $\sum_\alpha|\alpha|^2=4$. Thus
\begin{equation}
\sum_\alpha\tr(X\phi_\alpha)\Gamma_\alpha = X_{\mathrm{off}},
\qquad
\sum_\alpha\tr(X\phi_\alpha)\phi_\alpha = X_{\mathrm{off}}+(X_{xx}+X_{yy})B.
\label{eq:edge-identities}
\end{equation}
Each unordered pair occurs once, in the matching $\scrM_{x\oplus y}$. Summing $X_{\mathrm{off}}$ gives $X-\Delta_j(X)$. The extra diagonal term at $x$ is $\sum_{y\ne x}(X_{xx}+X_{yy})=(d-2)X_{xx}+\tr(X)$, giving the second identity in \eref{eq:fixed-basis-pair-identities}.

For \eref{eq:pair-score-second-moment}, the squared scores are the squares of the real and imaginary parts of $Y_{xy}$ and are independent of $a$. For each $\tau$, the two Born terms sum to $\rho_{xx}+\rho_{yy}$. Summing over $\tau$ thus gives $(\rho_{xx}+\rho_{yy})|Y_{xy}|^2$ per pair. Summing over pairs gives $\sum_x\rho_{xx}\sum_{y\ne x}|Y_{xy}|^2$. Using $\sum_{y\ne x}|Y_{xy}|^2=(Y^2)_{xx}-Y_{xx}^2$ proves \eref{eq:pair-score-second-moment}.
\end{proof}

\subsection{Unbiased shadow reconstruction}

\begin{lemma}[Pair-state design]\label{lem:pair-design}
If the basis ensemble $\caA$ is an exact projective $2$-design, then the uniformly weighted ensemble of pair-state projectors $\{\phi_\xi\}_\xi$ is also an exact projective $2$-design, satisfying
\begin{equation}
\frac{1}{dK_{\rmp}}\sum_\xi\phi_\xi^{\otimes2}
=\frac{\bbone+\SWAP}{d(d+1)}
=\frac{P_{[2]}}{D_{[2]}}.
\label{eq:pair-design-second-moment}
\end{equation}
\end{lemma}

\begin{proof}
Summing the second identity in \eref{eq:fixed-basis-pair-identities} over $j$, dividing by $K_{\rmp}$, and using \eref{eq:supp-design-dephasing} gives \eref{eq:complete-physical-channel}.
Multiplying both sides of \eref{eq:pair-design-second-moment} by $\bbone\otimes X$ from the right and tracing over the second factor, we obtain $\caT(X)/d$ in both cases by \eref{eq:complete-physical-channel}. Since this holds for every $X$, the identity follows.
\end{proof}

\begin{proof}[Proof of unbiasedness in \thref{thm:linear}]
With $E_\xi=\phi_\xi/K_{\rmp}$ and $K_{\rmp}=2K(d-1)$, the first identity in \eref{eq:fixed-basis-pair-identities} gives $\caC(X)=K_{\rmp}^{-1}\sum_j[X-\Delta_j(X)]$. Using the average dephasing identity in \eref{eq:supp-design-dephasing}, we obtain \eref{eq:C-def}. By \eref{eq:pair-reconstruction-inverse} and $\sum_\xi E_\xi=\bbone$,
\begin{equation}
\sum_\xi\tr(E_\xi X)\hat\rho_{\rmp,\xi}
=\frac{\tr(X)}{d}\bbone+\frac{2(d^2-1)}d\caC(X)=X,
\label{eq:pair-unbiasedness}
\end{equation}
where the last equality follows from \eref{eq:C-def}. Taking $X=\rho$ proves unbiasedness for every state.
\end{proof}

\subsection{Single-shot variance bound}\label{app:variance}
We strengthen the variance bound in \thref{thm:linear} by showing that every Hermitian observable $O$ satisfies
\begin{equation}
\max_{\rho\in\caD(\caH)}\Var_\rho[\hat o_{\rmp,\xi}(O)]
\le C_d\|O\|_2^2,
\qquad C_d=3-\frac1d-\frac2{d^2}.
\label{eq:supp-linear-bound}
\end{equation}
\begin{lemma}[Spectral variance bound]\label{lem:spectral-variance}
For Hermitian $T$ on $d\ge2$ dimensions, any state $\rho$, and $0\le c\le2$,
\begin{equation}
c\tr(\rho T^2)-[\tr(\rho T)]^2\le\frac c2\|T\|_2^2.
\label{eq:spectral-variance}
\end{equation}
\end{lemma}
\begin{proof}[Proof of \lref{lem:spectral-variance}]
Write $A\preceq B$ when $B-A$ is positive semidefinite. Let $u,v$ be the largest and smallest eigenvalues of $T$, and put $\mu=\tr(\rho T)$. Since $T^2\preceq(u+v)T-uv\bbone$,
\begin{equation}
2\tr(\rho T^2)-\mu^2
\le u^2+v^2-(\mu-u-v)^2\le\|T\|_2^2.
\label{eq:spectral-endpoint-bound}
\end{equation}
Multiply by $c/2$ and subtract $(1-c/2)\mu^2\ge0$.
\end{proof}

\begin{lemma}[Second moment of the pair estimator]\label{lem:pair-second-moment}
Suppose the basis ensemble $\caA$ is an exact projective $2$-design. For a traceless Hermitian observable $O$, define
\begin{equation}
c_d=2(1-d^{-2}),\qquad
S(O)=\frac{d+1}{K}\sum_j\Delta_j(O)^2.
\end{equation}
For every state $\rho$, the pair estimator satisfies
\begin{equation}
\E_\rho[\hat o_{\rmp,\xi}(O)^2]
=c_d\bigl[\|O\|_2^2+\tr(\rho O^2)-\tr(\rho S(O))\bigr]
\le c_d\|O\|_2^2+\frac{2(d-1)}d\tr(\rho O^2).
\label{eq:pair-second-moment}
\end{equation}
\end{lemma}

\begin{proof}
Let $\alpha=2(d^2-1)/d$. Since $\hat o_{\rmp,\xi}(O)=\alpha\tr(O\Gamma_\xi)$, \eref{eq:pair-score-second-moment} gives
\begin{equation}
\E_\rho[\hat o_{\rmp,\xi}(O)^2]
=\frac{\alpha^2}{2K(d-1)}\tr\left[\rho\sum_j
\left(\Delta_j(O^2)-\Delta_j(O)^2\right)\right].
\label{eq:design-linear-second}
\end{equation}
Applying the average dephasing identity in \eref{eq:supp-design-dephasing} to $O^2$ gives the equality in \eref{eq:pair-second-moment}. Since $O$ is traceless, the same identity gives $K^{-1}\sum_j\Delta_j(O)=O/(d+1)$. Hence
\begin{equation}
S(O)-\frac{O^2}{d+1}
=\frac{d+1}K\sum_j\left(\Delta_j(O)-\frac O{d+1}\right)^2\succeq0,
\label{eq:dephasing-square-bound}
\end{equation}
which proves the inequality in \eref{eq:pair-second-moment}.
\end{proof}

\begin{proof}[Proof of the variance bound in \thref{thm:linear}]
For any Hermitian $O$, put $O_0=O-\tr(O)\bbone/d$. Since $\tr(\hat\rho_{\rmp,\xi})=1$ for every outcome by \eref{eq:complete-D}, the estimates for $O$ and $O_0$ differ by the constant $\tr(O)/d$. They therefore have the same variance, and $\|O_0\|_2\le\|O\|_2$. It suffices to prove \eref{eq:supp-linear-bound} for traceless $O$.

By unbiasedness and \lref{lem:pair-second-moment},
\begin{equation}
\Var_\rho[\hat o_{\rmp,\xi}(O)]
\le c_d\|O\|_2^2+\frac{2(d-1)}d\tr(\rho O^2)
-[\tr(\rho O)]^2.
\end{equation}
Applying \lref{lem:spectral-variance} with $T=O$ and $c=2(d-1)/d$ gives \eref{eq:supp-linear-bound}, since $C_d=c_d+(d-1)/d$.
\end{proof}

\paragraph{Sharpness of the variance and shadow-norm bounds.} For the same pair reconstruction, the worst-case second moment over all states $\rho$ and traceless Hermitian observables $O$ with \mbox{$\|O\|_2=1$} obeys
\begin{equation}
\frac{4(d^2-1)}{d(d+2)}
\le \max_{\rho,O}\E_\rho[\hat o_{\rmp,\xi}(O)^2]
\le\frac{4(d-1)}d.
\label{eq:pair-shadow-norm}
\end{equation}
Under the same normalization, the worst-case single-shot variance obeys
\begin{equation}
\frac{(d-1)(3d+2)}{d(d+2)}
\le \max_{\rho,O}\Var_\rho[\hat o_{\rmp,\xi}(O)]
\le C_d.
\label{eq:pair-variance-sharpness}
\end{equation}
Thus the worst-case constants $3$ and $4$ for the variance and the squared shadow norm, respectively, are both asymptotically sharp.

\begin{proof}[Proof of \eqsref{eq:pair-shadow-norm}{eq:pair-variance-sharpness}]
Put $\mu=\tr(\rho O)$ and let $S(O)$ be as in \lref{lem:pair-second-moment}. For a traceless Hermitian $O$ with \mbox{$\|O\|_2=1$}, each eigenvalue $\lambda$ satisfies $\lambda^2\le(d-1)(1-\lambda^2)$ by Cauchy--Schwarz applied to the other $d-1$ eigenvalues, whose sum is $-\lambda$. Thus $\tr(\rho O^2)\le(d-1)/d$. Combining this estimate with the inequality in \eref{eq:pair-second-moment} proves the upper bound in \eref{eq:pair-shadow-norm}.

For the lower bound, let $P$ be a Haar-random pure-state projector, choose $\rho=P$ and $O=(P-\bbone/d)/\sqrt{1-1/d}$, and set $p_{j,x}=\tr(PP_{j,x})$. Then $\tr(\rho O^2)=(d-1)/d$. The Haar moments give $\E_P\sum_x p_{j,x}^2=2/(d+1)$ and $\E_P\sum_x p_{j,x}^3=6/[(d+1)(d+2)]$ in every basis, by contracting the symmetric-projector moments with tensor powers of $P_{j,x}$. Consequently,
\begin{equation}
\E_P\tr[PS(O)]
=\frac{d+1}{K(1-1/d)}
\sum_{j,x}\E_P\bigl[p_{j,x}(p_{j,x}-1/d)^2\bigr]
=\frac{3d-2}{d(d+2)}.
\end{equation}
Averaging the equality in \eref{eq:pair-second-moment} over $P$ now gives $4(d^2-1)/[d(d+2)]$, which cannot exceed the worst-case second moment. Since $\mu^2=(d-1)/d$ for every such $P$, subtracting this quantity from the averaged second moment yields the variance lower bound in \eref{eq:pair-variance-sharpness}. The upper bound follows from \eref{eq:supp-linear-bound}.
\end{proof}

When the basis circuits are polynomial-size Clifford circuits, $P_{j,x}$, $P_{j,x\oplus s}$, and $\phi_\xi$ are stabilizer projectors. For a stabilizer-state fidelity, \eref{eq:complete-D} therefore requires only three stabilizer overlaps per outcome, each computable in polynomial time~\cite{Aaronson2004Stabilizer}.

\subsection{Variance under basis reuse}
\label{app:thrifty}
\begin{lemma}[Average of orthogonal projections]\label{lem:projection-average}
For the dephasing maps $\Delta_j$ in \eref{eq:supp-design-dephasing} and traceless Hermitian $X,Y$,
\begin{equation}
\frac1K\sum_j\left\{\tr[X\Delta_j(Y)]\right\}^2
\le\frac{\|X\|_2^2\|Y\|_2^2+[\tr(XY)]^2}{2(d+1)}.
\label{eq:thrifty-real-bound}
\end{equation}
\end{lemma}
\begin{proof}[Proof of \lref{lem:projection-average}]
The case $X=0$ or $Y=0$ is immediate. Otherwise put $u=X/\|X\|_2+Y/\|Y\|_2$ and $v=X/\|X\|_2-Y/\|Y\|_2$. Self-adjointness of $\Delta_j$ gives
\begin{equation}
\tr[X\Delta_j(Y)]
=\frac{\|X\|_2\|Y\|_2}{4}
\bigl(\langle u,\Delta_j(u)\rangle_{\mathrm{HS}}
-\langle v,\Delta_j(v)\rangle_{\mathrm{HS}}\bigr).
\end{equation}
For $w=u,v$, the orthogonal projection $\Delta_j$ gives $0\le\langle w,\Delta_j(w)\rangle_{\mathrm{HS}}\le\|w\|_2^2$. Squaring the difference above, dropping the nonpositive cross term, and using these bounds gives
\begin{equation}
\frac1K\sum_j
\left(\langle u,\Delta_j(u)\rangle_{\mathrm{HS}}
-\langle v,\Delta_j(v)\rangle_{\mathrm{HS}}\right)^2
\le\frac{\|u\|_2^4+\|v\|_2^4}{d+1},
\end{equation}
where \eref{eq:supp-design-dephasing} evaluates the averaged quadratic forms. Substituting $u,v$ proves the bound.
\end{proof}

\begin{proof}[Proof of \pref{prop:thrifty}]
By symmetry, consider the first block and write $V_1=\Var_\rho(o_{1,1})$ and $V_{\mathrm{basis}}=\Var_{J_1}(\E_\rho[o_{1,1}\mid J_1])$. Conditional independence within each block gives covariance $V_{\mathrm{basis}}$ for distinct shots, and blocks are independent. Therefore
\begin{equation}
\Var_\rho(\bar o_{N_B,N_R})
=\frac{V_1+(N_R-1)V_{\mathrm{basis}}}{N_BN_R}.
\label{eq:thrifty-variance-decomposition}
\end{equation}
We have $V_1\le C_d\|O\|_2^2$ by \eref{eq:supp-linear-bound}.

Put $\rho_0=\rho-\bbone/d$, $\mu=\tr(O\rho)$, and $q_j=\tr[O\Delta_j(\rho)]=\tr[\rho_0\Delta_j(O)]$. The first identity in \eref{eq:fixed-basis-pair-identities} and the uniform choice among $2(d-1)$ pair settings give $\E_\rho[o_{1,1}\mid J_1=j]=(d+1)(\mu-q_j)/d$. By \eref{eq:supp-design-dephasing}, the mean of $q_j$ is $\mu/(d+1)$. Thus the block estimator is unbiased and
\begin{equation}
V_{\mathrm{basis}}=\frac{(d+1)^2}{d^2K}\sum_jq_j^2-\frac{\mu^2}{d^2}.
\label{eq:thrifty-exact-covariance}
\end{equation}
Apply \lref{lem:projection-average} to $\rho_0,O$ and use $\mu^2\le\|\rho_0\|_2^2\|O\|_2^2$ to obtain
\begin{equation}
V_{\mathrm{basis}}
\le\frac{(d+1)\|\rho_0\|_2^2\|O\|_2^2+(d-1)\mu^2}{2d^2}
\le\frac{\tr(\rho^2)-1/d}{d}\|O\|_2^2
\le\frac{d-1}{d^2}\|O\|_2^2.
\end{equation}
Combining the single-shot bound with \eref{eq:thrifty-variance-decomposition} gives the purity-dependent bound
\begin{equation}
\Var_\rho(\bar o_{N_B,N_R})
\le\frac{C_d+(N_R-1)[\tr(\rho^2)-1/d]/d}{N_BN_R}\|O\|_2^2.
\label{eq:thrifty-purity-bound}
\end{equation}
Using $C_d\le3$ and $\tr(\rho^2)\le1$ proves \eref{eq:thrifty-bound}.

For a complete set of MUBs ($K=d+1$), the basis-reuse variance coefficient $(d-1)/d^2$ is attained by $\rho=P$ and $O=(P-\bbone/d)/\sqrt{1-1/d}$, where $P$ projects onto a vector in the MUB $\caB_{j_0}$. Only $q_{j_0}$ is nonzero, and \eref{eq:thrifty-exact-covariance} gives $V_{\mathrm{basis}}=(d-1)/d^2$.
\end{proof}

\section{Shadow variance benchmarks and measurement resources}
\label{app:variance-comparisons}
We derive the variance bounds in \tref{tab:shadow-comparison}, establish lower bounds on the number of measurement settings and the worst-case variance, and analyze canonical reconstruction for the MUB--pair POVM.

\subsection{Variance of global Clifford and direct MUB shadows}
\label{app:baseline-variance}

\begin{lemma}[Canonical shadow variance bounds]\label{lem:standard-shadow-variance}
Let $\mu$ be a probability measure on rank-one projectors in dimension $d\ge2$ that forms an exact projective $2$-design. For the POVM $d\,\phi\,\rmd\mu(\phi)$, let $V_\rho(O)$ denote the single-shot variance with canonical reconstruction $(d+1)\phi-\bbone$. For every state $\rho$ and traceless Hermitian $O$,
\begin{equation}\label{eq:standard-shadow-variance}
 V_\rho(O)\le(d+1)\|O\|_2^2.
\end{equation}
If $\mu$ is also an exact projective $3$-design, then
\begin{equation}\label{eq:minimax-haar-variance}
 V_\rho(O)=\frac{d+1}{d+2}\bigl[\|O\|_2^2+2\tr(\rho O^2)\bigr]
 -[\tr(\rho O)]^2
 \le\frac{2(d+1)}{d+2}\|O\|_2^2.
\end{equation}
Equality in the bound holds for $O=(\proj{\alpha}-\proj{\beta})/\sqrt{2}$ and $\rho=(\proj{\alpha}+\proj{\beta})/2$ with orthonormal $\ket{\alpha},\ket{\beta}$.
\end{lemma}
\begin{proof}[Proof of \lref{lem:standard-shadow-variance}]
On input $\rho$, the outcome distribution is $d\tr(\rho\phi)\,\rmd\mu(\phi)$. The score is $(d+1)\tr(O\phi)$, with mean $\tr(\rho O)$ by the second-moment identity. Since $\tr(\rho\phi)\le1$ and
\begin{equation}
 \int\tr(O\phi)^2\,\rmd\mu(\phi)=\frac{\|O\|_2^2}{d(d+1)},
\end{equation}
the second moment of the score is at most $(d+1)\|O\|_2^2$. This proves \eref{eq:standard-shadow-variance}.

For a $3$-design, the third moment is $P_{[3]}/D_{[3]}$. Expanding $P_{[3]}$ as the average of the six permutation operators gives the variance formula in \eref{eq:minimax-haar-variance}. Applying \lref{lem:spectral-variance} with $T=O$ and $c=2(d+1)/(d+2)$ gives the bound. For the stated $\rho$ and $O$, $\tr(\rho O)=0$ and $\tr(\rho O^2)=1/2$, so the bound is attained.
\end{proof}

The global Clifford state ensemble is an exact projective $3$-design~\cite{KuengGross2015StabilizerDesign,Webb2016CliffordDesign,Zhu2017CliffordDesign}, while a complete MUB ensemble is an exact projective $2$-design~\cite{Klappenecker2005MUBDesigns}. Their canonical variances therefore satisfy the respective bounds in \lref{lem:standard-shadow-variance}.

For a rank-one MUB projector $P$, take $\rho=P$ and $O=(P-\bbone/d)/\sqrt{1-1/d}$. The score equals $(d+1)\sqrt{1-1/d}$ when the basis containing $P$ is drawn, with probability $1/(d+1)$. Mutual unbiasedness gives score zero in every other basis. Hence the variance is $d-1$. Since the reconstruction has trace one, shifting and rescaling $O$ back to $P$ gives variance $(1-1/d)(d-1)$ for the rank-one observable.

\subsection{Measurement-setting lower bound}\label{app:lower}

\begin{proposition}[Outcome and setting lower bound]\label{prop:lower}
Let $\{E_i=q_i\phi_i\}_{i=1}^M$ be a finite rank-one POVM with $q_i>0$ and rank-one projectors $\phi_i$. Let $\{\hat\rho_i\}$ be a fixed Hermitian reconstruction, independent of the state and observable, satisfying $\sum_i\tr(E_iX)\hat\rho_i=X$ for every Hermitian $X$. Let $b$ denote the observed outcome, with $\Pr_\rho(b=i)=\tr(E_i\rho)$. The worst-case variance over states $\rho$ and traceless Hermitian $O$ with \mbox{$\|O\|_2=1$} satisfies
\begin{equation}
\max_{\rho,O}\Var_\rho[\tr(O\hat\rho_b)]
\ge\frac{(d-1)(d+1)^2}{M}-\frac{d-1}{d}.
\label{eq:general-lower}
\end{equation}
Dimension-independent worst-case variance therefore requires $M=\Omega(d^3)$ outcomes. With fixed Hermitian unbiased reconstruction and dimension-independent worst-case variance, a protocol using ancilla-free orthonormal-basis measurements requires $\Omega(d^2)$ distinct measurement settings.
\end{proposition}

\begin{proof}[Proof of \pref{prop:lower}]
Let $X_0=X-\tr(X)\bbone/d$ denote the traceless part. On the traceless Hermitian operator space, the unbiased-reconstruction condition gives $\sum_iq_i|\hat\rho_{i,0}\rangle\rangle\langle\langle\phi_{i,0}|=\caI_0$, where the outer product is taken in the Hilbert--Schmidt inner product and $\caI_0$ is the identity on that space. Taking the superoperator trace gives $\sum_i q_i c_i=d^2-1$ with $c_i=\tr(\phi_{i,0}\hat\rho_{i,0})$. POVM normalization gives $\sum_i q_i=d$.

For each $i$, choose $\rho_i=\phi_i$ and $O_i=\sqrt{d/(d-1)}\lsp\phi_{i,0}$, so $\|O_i\|_2=1$. The outcome $i$ alone contributes $q_i d c_i^2/(d-1)$ to the second moment, and the squared mean is $(d-1)/d$. Averaging these lower bounds over $i$ and applying weighted Cauchy--Schwarz~\cite[cf.][Proposition~2]{Yang2026Settings} gives
\begin{equation}
\max_{\rho,O}\Var_\rho[\tr(O\hat\rho_b)]
\ge\frac{d}{M(d-1)}\sum_i q_i c_i^2-\frac{d-1}{d}
\ge\frac{(d-1)(d+1)^2}{M}-\frac{d-1}{d}.
\end{equation}

For the setting bound, suppose the protocol uses $K_{\mathrm{dist}}$ distinct orthonormal bases.  If one basis appears under several random labels, average the reconstruction operators conditional on the basis and outcome.  This preserves unbiasedness and cannot increase the variance.  The resulting protocol has $dK_{\mathrm{dist}}$ labeled outcomes, so \eref{eq:general-lower} implies $K_{\mathrm{dist}}=\Omega(d^2)$ whenever the worst-case variance is $\caO(1)$.
\end{proof}

\subsection{Sharp variance benchmark}\label{app:variance-benchmark}
\begin{lemma}[Optimal variance for rank-one POVMs]\label{lem:variance-lower}
Consider a rank-one POVM on a Hilbert space of dimension $d\ge2$, with a fixed Hermitian unbiased reconstruction $\hat\rho_b$ for each outcome $b$. Its worst-case variance satisfies
\begin{equation}
\sup_{\rho\in\caD(\caH)}
\sup_{\substack{O\in\caL_0^{\rmH}(\caH)\\ \|O\|_2=1}}
\Var_\rho[\tr(\hat\rho_bO)]\ge\frac{2(d+1)}{d+2}.
\label{eq:sharp-minimax-benchmark}
\end{equation}
The Haar covariant POVM with element $d\,\phi\,\rmd\mu_{\rmH}(\phi)$ attains this bound with reconstruction $(d+1)\phi-\bbone$. Here $\mu_{\rmH}$ is normalized Haar measure on pure-state projectors. Thus the bound is the exact minimax value over rank-one POVMs with fixed Hermitian unbiased reconstruction and no restriction on the number of outcomes.
\end{lemma}
\begin{proof}[Proof of \lref{lem:variance-lower}]
Write $E_i=q_i\phi_i$, with $\sum_i q_i=d$ (use integrals for continuous outcomes). Rotate the POVM and reconstruction by a Haar unitary $U$. All conditional means equal $\tr(\rho O)$, so the joint variance is the Haar average of the original variances at $U^\dagger\rho U,U^\dagger OU$, no larger than the original worst case.

Average the rotated reconstructions conditional on $\phi=U\phi_iU^\dagger$. The weights $q_i/d$ and the conditional distribution of $U$ are independent of $\rho$, since the Born factor $\tr(\rho\phi)$ is common. Conditional averaging preserves a fixed unbiased reconstruction and cannot increase variance; the POVM becomes $d\,\phi\,\rmd\mu_{\rmH}(\phi)$.

Covariance implies $\hat\rho(\phi)=A\phi+B\bbone$, because unitaries fixing $\phi$ act arbitrarily on its orthogonal complement. By the Haar second moment, its mean is $A(\rho+\bbone)/(d+1)+B\bbone$, so unbiasedness gives $A=d+1$ and $B=-1$.

The Haar measure is an exact projective $3$-design, so its canonical reconstruction attains the sharp worst-case bound in \lref{lem:standard-shadow-variance}. Neither averaging step increases the worst-case variance, proving \eref{eq:sharp-minimax-benchmark}.
\end{proof}

\subsection{Canonical MUB--pair shadow variance}
\label{app:canonical-variance}
\begin{proposition}[Canonical variance on the complete MUB--pair POVM]
\label{prop:canonical-variance}
For the complete MUB--pair POVM with canonical reconstruction $\hat\rho_\xi^{\mathrm{can}}=(d+1)\phi_\xi-\bbone$, set $Z_O=\tr(O\hat\rho_\xi^{\mathrm{can}})$. For every state $\rho$ and traceless Hermitian $O$, $\Var_\rho(Z_O)\le(d+1)\|O\|_2^2$. For a MUB-vector projector $P$, put $O_0=P-\bbone/d$ and $\widetilde O=O_0/\|O_0\|_2$. Then
\begin{equation}
\Var_P(Z_{O_0})=\frac{d^2-5d+10}{4d},\qquad
\Var_P(Z_{\widetilde O})=\frac{d^2-5d+10}{4(d-1)}.
\end{equation}
Thus the worst-case variance over states and traceless Hermitian observables with $\|O\|_2=1$ is $\Theta(d)$.
\end{proposition}
\begin{proof}[Proof of \pref{prop:canonical-variance}]
By \lref{lem:pair-design}, the pair-state ensemble is an exact projective $2$-design. Hence the $2$-design bound in \lref{lem:standard-shadow-variance} applies.

Let $P=P_{1,z}$, $p_\xi=\tr(P\phi_\xi)$, and $\overline{p^k}=(dK_{\rmp})^{-1}\sum_\xi p_\xi^k$. Then $Z_{O_0}=(d+1)(p_\xi-1/d)$ with probability $p_\xi/K_{\rmp}$. Normalization and \eref{eq:pair-design-second-moment} give $\overline p=1/d$ and $\overline{p^2}=2/[d(d+1)]$. In $\caB_1$, $4(d-1)$ of $2d(d-1)$ labels have $p_\xi=1/2$ and the rest zero, giving third moment $1/(4d)$. In other bases, mutual unbiasedness gives $p_\xi=[1+\Rea(\alpha\eta)]/d$, where $|\eta|=1$ depends on the edge and $\alpha\in\{1,-1,\rmi,-\rmi\}$. The first and third moments of $\Rea(\alpha\eta)$ vanish and the second is $1/2$, giving third moment $5/(2d^3)$. Averaging over bases yields $\overline{p^3}=(d+10)/[4d^2(d+1)]$. Consequently,
\begin{equation}
\E_P[Z_{O_0}^2]
=d(d+1)^2\left(\overline{p^3}-\frac2d\overline{p^2}
+\frac1{d^2}\overline p\right)
=\frac{(d+1)(d^2-2d+4)}{4d^2}.
\end{equation}
Subtract the squared mean $[\tr(PO_0)]^2=\bigl[(d-1)/d\bigr]^2$ and use $\|O_0\|_2^2=(d-1)/d$ to obtain the two variances.
\end{proof}
\end{document}